\documentclass[11pt,a4paper,oneside]{amsart}
\usepackage{amssymb,amsmath,mathrsfs,amsthm,amsrefs,graphicx,color}
\usepackage{leftidx}

\theoremstyle{plain}
\newtheorem{theorem}{Theorem}[section]
\newtheorem{definition}[theorem]{Definition}
\newtheorem{lemma}[theorem]{Lemma}

\newtheorem{proposition}[theorem]{Proposition}

\theoremstyle{remark}
\newtheorem{remark}[theorem]{Remark}

\allowdisplaybreaks[4]
\usepackage{hyperref}

\numberwithin{equation}{section}

\newcommand{\C}{\mathbb{C}}
\newcommand{\R}{\mathbb{R}}
\newcommand{\Z}{\mathbb{Z}}

\renewcommand{\Im}{\operatorname{Im}}
\renewcommand{\Re}{\operatorname{Re}}

\def\({\left(}
\def\){\right)}
\def\<{\left\langle}
\def\>{\right\rangle}
\def\le{\leqslant}
\def\ge{\geqslant}

\def \B{\boldsymbol{B(H)}}
\def \v{\varphi}

\def \a{\alpha}

\newcommand{\eps}{\varepsilon}

\DeclareMathOperator{\rank}{rank}

\DeclareMathOperator{\tr}{tr}
\DeclareMathOperator{\Span}{Span}

\newcommand{\todayd}{\the\year/\the\month/\the\day}

\theoremstyle{definition}

\newcommand{\ol}{\overline}

\makeatletter
\@namedef{subjclassname@2020}{\textup{2020} Mathematics Subject Classification}
\makeatother

\begin{document}
\title[Standard Form of Cubic NLS Systems with the 4th Conserved Quantity]{
On standard forms of 2-coupled 1d cubic NLS systems that possess fourth conserved quantity\\ and their Lax formulation}

\author[S. Masaki]{Satoshi MASAKI}
\address{Department of mathematics, 
Hokkaido University, Sapporo Hokkaido, 060-0810, Japan}
\email{masaki@math.sci.hokudai.ac.jp}

\begin{abstract}
In this paper, we classify two-coupled systems of semilinear 1D cubic NLS equations that possess a fourth conserved quantity, which is the same order as the square of the $\dot{H}^{3/2}$-norm under the scaling of the system. This conserved quantity follows mass, momentum, and energy in terms of scaling and differentiation order.
Among the systems with this fourth conserved quantity, we show that if it possesses a conserved energy with a non-degenerate quadratic part, it can be transformed into one of twelve standard forms.
All twelve standard systems are integrable in the sense that they admit a Lax formulation.
We explicitly specify a Lax pair for each of the twelve standard forms
by realizing it as a matrix-valued cubic NLS equation.
On the other hand, if all the conserved energy has a degenerate quadratic part then it is possible to isolate a single cubic NLS equation from the system, which results in a fourth conserved quantity reflecting only part of the dynamics of the system.
\end{abstract}

\maketitle

\section{Introduction}
In this paper, we consider a system of two coupled cubic nonlinear Schr\"odinger equations 
\begin{equation}\label{E:sys}
	\left\{
	\begin{aligned}
	&i \partial_t u_1 + \partial_x^2 u_1 = F_1(u_1,u_2), \\
	&i \partial_t u_2 + \partial_x^2 u_2 = F_2(u_1,u_2), 
	\end{aligned}
	\right. 
\end{equation}
where $(t,x) \in \R^{1+1}$ and
$F_j$ is a gauge-invariant cubic nonlinearity with real coefficients, given by
\begin{equation}\label{E:Fj}
\begin{aligned}
	&F_1(u_1,u_2) = \lambda_1 |u_1|^2 u_1
	+ \lambda_2 |u_1|^2 u_2 + \lambda_3 u_1^2 \ol{u_2}
	+ \lambda_2 |u_2|^2 u_1 + \lambda_3 u_2^2 \ol{u_1}
	+ \lambda_6 |u_2|^2 u_2,\\
	&F_2(u_1,u_2) = \lambda_7 |u_1|^2 u_1
	+ \lambda_8 |u_1|^2 u_2 + \lambda_9 u_1^2 \ol{u_2}
	+ \lambda_{10} |u_2|^2 u_1 + \lambda_{11} u_2^2 \ol{u_1}
	+ \lambda_{12} |u_2|^2 u_2
\end{aligned}
\end{equation}
with $\Lambda =(\lambda_1,\dots,\lambda_{12}) \in \R^{12}$. 

It is well known that the single cubic NLS equation 
\begin{equation}\label{E:singleNLS}
	i \partial_t u + \partial_x^2 u = 2 \alpha |u|^2 u, \quad (t,x) \in \R^{1+1},
\end{equation}
where $\alpha \in \{-1,1\}$, is completely integrable \cite{Zakharov1972} (see also \cite{AKNS}). In particular, it possesses infinitely many conserved quantities, one of which is the fourth conserved quantity, following mass, momentum, and energy, given by 
\[
	\Im \int \left(-\ol{u} \partial_x^3 u + \frac32 \alpha \ol{u}^2 \partial_x u^2\right)dx.
\]
We remark that the equation is invariant under the scaling ${ u}(t,x) \mapsto {u}_N(t,x):=N u(N^2t,Nx)$, where $N > 0$. 
One characterization of 
the fourth conserved quantity is that it has the same scaling order as the square of the $\dot{H}^{3/2}$-norm.

A vector generalization of the cubic NLS equation, often referred to as the Manakov system, is also known to be integrable \cite{Manakov} (see also \cite{Zakharov1974}). This system is a special case of \eqref{E:sys} (see \eqref{E:M} and \eqref{E:HM} below). A matrix generalization has also been introduced as a model of spinor Bose-Einstein condensates \cite{IMW,IMW2}. For a more detailed account of these models and their generalizations, we refer readers to \cite{AgraBook,FTBook,Tsuchida2013,Pr} and references therein.

The system \eqref{E:sys} can be regarded as a generalization of nonlocal NLS equations. Indeed, suppose that $u$ is a solution of
\begin{equation*}
	i \partial_t u + \partial_x^2 u =
	F_1 (u ,u^\dagger),
\end{equation*}
where $u^\dagger (t,x)=u(t,-x)$ and $F_1$ has the same form as in \eqref{E:Fj}.
Then, the pair
$(u_1,u_2)=(u,u^\dagger)$ forms a special solution of \eqref{E:sys} with $F_2(z_1,z_2):=F_1(z_2,z_1)$.
Recently, nonlocal NLS equations have attracted attention following the discovery of an integrable model \cite{AM2013} (see \cite{AM2017} for other integrable nonlocal models).

The NLS system \eqref{E:sys} exhibits a wide variety of asymptotic behaviors due to the richness of its nonlinear structure. While the phase correction phenomenon is well known in the case of the single cubic NLS equation \cite{Oz} (see also \cite{HN,IT,KP,Mu}), the presence of multiple components in the system leads to more diverse in asymptotic behavior. In particular, depending on the structure of the nonlinearity, the global-in-time existence of solutions is not always guaranteed. These aspects have motivated extensive studies on the system’s long-time behavior \cite{KS,KMSU,KN,LS,LS2,M3,M4,MSU2,MSU3,NST,U}.

At the same time, integrable equations allow specialized analytical methods, such as the inverse scattering method. 
See a topical review \cite{Pr}, which offers a comprehensive survey of both classical results and new directions in inverse scattering transform for scalar, vector, and square matrix NLS systems.
On the other hand, recent advances in well-posedness theory have made use of Lax formulation to derive conservation laws equivalent to norms weaker than $L^2$ \cite{HGKV}. Given these perspectives, identifying which systems represented by \eqref{E:sys} are integrable remains a fundamental problem in the study of nonlinear dispersive equations.
While partial attempts have been made to explore its integrability \cite{Zakharov1982,Kajinaga_1998,park1999,wang2010}, a complete understanding has not yet been achieved.
In this paper, we provide an answer to this problem by looking at the validity of the conservation of the fourth quantity (see Remark \ref{R:answer}).

Our analysis splits into two parts. 
In the first part, we classify systems of the form \eqref{E:sys} that admit a fourth conserved quantity.  
This classification consists of two steps.  
First, we explicitly describe the conditions on the coefficients, i.e., on $\Lambda\in \R^{12}$ under which the fourth conserved  quantity hold (Theorem  \ref{T:Kcond}).  
Second, using these conditions, we provide a complete list of standard forms—representative elements of equivalence classes—of systems that admit a fourth conserved quantity (Theorems \ref{T:main1} and \ref{T:main2}).  
We note that \eqref{E:sys} remains invariant under real linear transformations of the unknown functions.  
It will turn out that there are specific 12 standard forms and a number of exceptional standard forms that have an isolated single cubic NLS equation.
In the second part, we show the integrability of the 12 forms by providing a Lax formulation (Theorem \ref{T:main3}). 
\smallskip

We explain the first part in more detail.
It is known that the first three conservation laws
hold even for a single NLS equation that is not an integrable system, that is, an equation with generalized dimension and power of the nonlinear term.
On the other hand, the fourth conservation law is generally expected not to hold, but the conditions under which it holds are not well understood.
For systems, even the validity of the first three conservation laws is not obvious.
The necessary and sufficient conditions for these three conservation laws to hold in \eqref{E:sys} were obtained in \cite{MSU2}.
In this paper, we provide the necessary and sufficient conditions for the fourth conservation law to hold (Theorem \ref{T:Kcond}).
As a consequence, at least for \eqref{E:sys}, we find that the validity of a higher-order conservation law requires that of a lower-order one. Moreover, while momentum conservation and energy conservation are equivalent, there exist essential differences between the other conservation laws, particularly between mass and momentum as well as between energy and the fourth conservation law. 
See Remark \ref{R:KEPM} for details.

One difference between the present study and previous studies on the integrability of \eqref{E:sys} is that we use the classification, which effectively handles the large number of possible cases arising from the generalization of the nonlinearity and helps provide a comprehensive understanding of the whole picture.
As mentioned above, if a system of the form \eqref{E:sys} possesses a fourth conserved quantity, then mass and energy are also conserved. The classification of systems that possess at least one conserved mass-like quantity has already been carried out in \cite{MSU2, M} (see also \cite{M3}), and the classification of systems that possess coercive energy is given in \cite{M2}.
By testing the necessary and sufficient condition for the conservation of the fourth quantity against standard forms that have conserved energy, we obtain the classification of system that possess a fourth conserved quantity.

It turns out that, ultimately, for \eqref{E:sys}, the systems that possess the fourth conservation law are integrable, except for certain exceptional cases.
In particular, if a closed single cubic NLS equation \eqref{E:singleNLS} is embedded within the system, the presence of such a structure allows a ``partial'' fourth conserved quantity to exist.
For instance, if
$$F_1=2\alpha |u_1|^2 u_1,$$
where $\alpha\in\{-1,1\}$,
then, the first equation of the system is an isolated single cubic NLS equation \eqref{E:singleNLS} and hence,
regardless of the choice of $F_2$, the system \eqref{E:sys} possesses the fourth conserved quantity
\[
	\Im \int \left(-\ol{u_1} \partial_x^3 u_{1} +\frac32 \alpha \ol{u_1}^2 \partial_x u_1^2\right)dx.
\]
However, this quantity only captures partial dynamics of the system, as it is independent of the second component.
Similarly, if the second equation is a closed equation with respect to $u_2$, a similar partial fourth conserved quantity exists, which is another exceptional case.
Moreover, even when such a structure is not explicitly visible, the system may still contain an internal closed structure that leads to a partial fourth conserved quantity.
We find that 
this exceptional case is characterized as the degeneracy of the quadratic form of the conserved energy functionals.

Our main classification result is as follows.
Suppose that $\Lambda \neq 0$.
If a system
admits a conserved energy with non-degenerate quadratic part and
a nontrivial fourth conserved quantity then it can be transformed into either one of the following (Theorem \ref{T:main1}):
\begin{itemize}
\item Manakov system
\begin{equation}\label{E:M}\tag{M}
	\left\{
	\begin{aligned}
	&i \partial_t u_1 + \partial_x^2 u_1 = 2\alpha(|u_1|^2+|u_2|^2)u_1, \\
	&i \partial_t u_2 + \partial_x^2 u_2 = 2\alpha (|u_1|^2+|u_2|^2)u_2,
	\end{aligned}
	\right.
\end{equation}
where $\alpha \in \{-1,1\}$.
It is defocusing if
$\alpha=1$, and focusing if $\alpha=-1$.
\item Hyperbolic-type Manakov system
\begin{equation}\label{E:HM}\tag{HM}
	\left\{
	\begin{aligned}
	&i \partial_t u_1 + \partial_x^2 u_1 = 2(|u_1|^2-|u_2|^2)u_1, \\
	&i \partial_t u_2 + \partial_x^2 u_2 = 2(|u_1|^2-|u_2|^2)u_2.
	\end{aligned}
	\right.
\end{equation}
\item Decoupled system
\begin{equation}\label{E:D}\tag{D}
	\left\{
	\begin{aligned}
	&i \partial_t u_1 + \partial_x^2 u_1 = 2\sigma_1 |u_1|^2u_1, \\
	&i \partial_t u_2 + \partial_x^2 u_2 = 2\sigma_2 |u_2|^2u_2, 
	\end{aligned}
	\right.
\end{equation}
where $(\sigma_1,\sigma_2) =(1,1),(-1,-1),(1,0),(-1,0),(1,-1)$.
\item Semi-decoupled systems 
\begin{equation}\label{E:SD}\tag{SD}
	\left\{
	\begin{aligned}
	&i \partial_t u_1 + \partial_x^2 u_1 = 2\sigma_1 |u_1|^2u_1, \\
	&i \partial_t u_2 + \partial_x^2 u_2 = 2\sigma_2 |u_1|^2u_1 + 2\sigma_1(2|u_1|^2u_2 + u_1^2\ol{u_2}), 
	\end{aligned}
	\right.
\end{equation}
where $(\sigma_1,\sigma_2) =(1,0),(-1,0),(0,1)$.
\item Singly-hyperbolic system
\begin{equation}\label{E:SH}\tag{SH}
	\left\{
	\begin{aligned}
	&i \partial_t u_1 + \partial_x^2 u_1 = 2u_1^2 \ol{u_2}, \\
	&i \partial_t u_2 + \partial_x^2 u_2 = 2u_2^2 \ol{u_1}.
	\end{aligned}
	\right.
\end{equation}
\end{itemize}
The term ``hyperbolic'' comes from the classification in \cite{M}, which indicates that the sign of the quadratic part of the conserved quantity is $(1, -1)$. 
We note that \eqref{E:M} represents a group of two systems, while \eqref{E:D} and \eqref{E:SD} represent groups of five and three, respectively, so there are $2+1+5+3+1=12$ systems in total. However, in this paper, we treat \eqref{E:M}, \eqref{E:D}, and \eqref{E:SD} as three distinct groups for the following reasons: first, listing all twelve systems individually would be lengthy, and second, at least within the scope of this paper, no essential differences are observed among the systems within each group.
We also provide a list of standard forms for systems that possess a fourth conserved quantity but whose conserved energy functionals all have a degenerate quadratic part (Theorem \ref{T:main2}).
This class of systems admits a closed single equation, and the form is chosen to isolate the closed equation.
\medskip

The second part of the paper is to investigate the integrability of the 12 standard forms listed above.
We show that they are written as a matrix-valued NLS equation, which gives us a Lax pair in a unified way.
To this end, we first
 recall the matrix-valued NLS equation (see \cite{MP1982,Tsuchida2013} and references therein).
Let $\ell , m \ge1$ and
let $Q$ and $R$ be
 $\ell\times m$ and $m\times \ell$ matrices with complex entries, respectively.
We refer the following equation
\begin{equation}\label{E:QRsys}
	\left\{
	\begin{aligned}
	&i \partial_t Q + \partial_x^2 Q = 2QRQ, \\
	&i \partial_t R - \partial_x^2 R = -2RQR
	\end{aligned}
	\right.
\end{equation}
to as a matrix-valued NLS equation.
We say a NLS system \eqref{E:sys} has a
 matrix formulation if there exists a bijection 
$(u_1,u_2)\mapsto
(Q,R)$ such that
$(Q,R)$ solves \eqref{E:QRsys} if and only if
 $(u_1,u_2)$  is a solution to \eqref{E:sys}.
As is well-known, the
matrix-valued NLS has the following Lax pair:
\begin{equation}\label{E:Lax}
	\left\{
	\begin{aligned}
	&\partial_x
	\begin{bmatrix}
	\Psi_1 \\ \Psi_2
	\end{bmatrix} = 
	{\bf U}
	\begin{bmatrix}
	\Psi_1 \\ \Psi_2
	\end{bmatrix}, 
	&&{\bf U}:= \begin{bmatrix}
	-i \zeta I_\ell & Q \\ R & i \zeta I_m
	\end{bmatrix},
	\\
	&
	\partial_t
	\begin{bmatrix}
	\Psi_1 \\ \Psi_2
	\end{bmatrix} = 
	{\bf V}
	\begin{bmatrix}
	\Psi_1 \\ \Psi_2
	\end{bmatrix}, &&
	{\bf V} := \begin{bmatrix}
	-2i \zeta^2 I_\ell - iQR &2\zeta Q+i Q_x \\ 2\zeta R - i R_x & 2i \zeta^2 I_m + i RQ
	\end{bmatrix},
	\end{aligned} 
	\right.
\end{equation}
where $(t,x)\in \R^{1+1}$,
 $(\Psi_1,\Psi_2)=(\Psi_1,\Psi_2)(t,x)$ is a $\C^\ell\times \C^m$-valued unknown, 
$\zeta\in \C$ is a constant referred to as a spectral parameter, and, for $d\ge1$,
$I_d$ stands for the $d\times d$ identity matrix.
One sees that \eqref{E:QRsys} is realized as a zero curvature
condition
\[
	{\bf U}_t - {\bf V}_x
	+ [ {\bf U},{\bf V}] =0,
\]
which is a compatibility condition of the overdetermined problem \eqref{E:Lax}.
We will give a matrix formulation for each standard forms (see Theorem \ref{T:main3}).
As a result, each standard form has one Lax representation.
As far as we know, the Lax representation for \eqref{E:SD} did not appear explicitly in the literature while those for other systems are previously known.

It is known that the matrix-valued NLS equation \eqref{E:QRsys} possesses infinitely many conserved quantity \cite{tsuchida1998}.
The fourth conserved quantity is as follows.
\begin{equation}\label{E:matrix4}
	\int_\R \tr (-Q \partial_x^3 R + 3(\partial_xQ)RQR) dx.
\end{equation}
Hence, a naive expectation is that if the system \eqref{E:sys} has a matrix formulation then
it posses a fourth conserved quantity.
However, it is not clear
since some information may be lost by the trace operation.
We obtain a partial result on this direction (see Theorem \ref{T:main4}).

We briefly summarize the properties of each standard form in Section \ref{S:summary}.
Our results provide several findings regarding matrix-valued NLS equations.
Here, we present one significant example.
The Hamiltonian structure of the matrix-valued NLS equation \eqref{E:QRsys} was previously believed to be established in \cite{MP1982} (see also \cite{Ozer1998,tsuchida1998}).
Recall that the third conserved quantity is as follows:
\begin{equation}\label{E:matrix3}
	\int_\R \tr (-Q \partial_x^2 R + QRQR) dx.
\end{equation}
A natural expectation is that \eqref{E:QRsys} is Hamiltonian with respect to this quantity.
However, our results show that this is not always the case, at least in the standard way.
In fact, the matrix formulation of \eqref{E:SD} serves as a ``counterexample'' (see Theorem \ref{T:counter}).

\subsection{The necessary and sufficient conditions for first four conservation laws}

We make notations. $\ltrans{M}$ denotes a transpose of a matrix $M$.
For a positive integer $d$, 
$GL_d(\R)\subset M_d(\R)$ is the standard general linear group of size $d$.
We freely identify a $1\times d$-matrix $a=\{a_{j}\}_{1 \le j \le d}$ with a $d$-tuple $(a_1,a_2,\dots ,a_d) \in \R^d$.

To begin with, we define the first four conserved quantities.
Given $\vec{a} =\ltrans{(a_1,a_2,a_3)}\in \R^3$, the first two quantities are defined as  
\[
	\mathcal{M}(\vec{a})(u_1,u_2) := \int_{\R} \begin{bmatrix}
	\ol{u_1} & \ol{u_2}
	\end{bmatrix}
	\begin{bmatrix}
	a_1 & a_2 \\ a_2 & a_3
	\end{bmatrix}
	\begin{bmatrix}
	{u_1} \\ {u_2}
	\end{bmatrix} dx
\]
and  
\[
	\mathcal{P}(\vec{a})(u_1,u_2) := \Im \int_{\R} \begin{bmatrix}
	\ol{u_1} & \ol{u_2}
	\end{bmatrix}
	\begin{bmatrix}
	a_1 & a_2 \\ a_2 & a_3
	\end{bmatrix}
	\begin{bmatrix}
	\partial_x {u_1} \\ \partial_x {u_2}
	\end{bmatrix} dx.
\]
They are mass and momentum, respectively.
Next, introducing an additional parameter  
${\bf e}=\{e_{j}\}_{j=1}^6 \in\R^{6}$, we define energy by
\[
	\mathcal{E}(\vec{a},{\bf e})(u_1,u_2) := - \int_{\R} \begin{bmatrix}
	\ol{u_1} & \ol{u_2}
	\end{bmatrix}
	\begin{bmatrix}
	a_1 & a_2 \\ a_2 & a_3
	\end{bmatrix}
	\begin{bmatrix}
	\partial_x^2 {u_1} \\ \partial_x^2 {u_2}
	\end{bmatrix} dx + \sum_{j=1}^6 e_{j} \mathcal{V}_j(u_1,u_2),
\]
where
\begin{align*}
	\mathcal{V}_1(u_1,u_2) &= \frac12 \int_\R |u_1|^4 dx, &
	\mathcal{V}_2(u_1,u_2) &= 2\Re \int_\R  u_1^2 \ol{u_1}\ol{u_2} dx, \\
	\mathcal{V}_3(u_1,u_2) &= 2 \int_\R  |u_1|^2 |u_2|^2 dx,&
	\mathcal{V}_4(u_1,u_2) &= \Re \int_\R  \ol{u_1}^2 {u_2}^2 dx, \\
	\mathcal{V}_5(u_1,u_2) &= 2\Re \int_\R  u_2^2 \ol{u_2}\ol{u_1} dx, &
	\mathcal{V}_6(u_1,u_2) &= \frac12 \int_\R |u_2|^4 dx.
\end{align*}
Similarly, introducing  
${\bf k}=\{k_{j_1,j_2,j_3,j_4}\}_{j_1,j_2,j_3,j_4 \in \{1,2\}} \in\R^{2^4}$, we define  the fourth conserved quantity by
\begin{equation}\label{E:defK}
\begin{aligned}
	\mathcal{K}(\vec{a},{\bf k})(u_1,u_2) :={}& - \Im \int_{\R} \begin{bmatrix}
	\ol{u_1} & \ol{u_2}
	\end{bmatrix}
	\begin{bmatrix}
	a_1 & a_2 \\ a_2 & a_3
	\end{bmatrix}
	\begin{bmatrix}
	\partial_x^3 {u_1} \\ \partial_x^3 {u_2}
	\end{bmatrix} dx \\
	&+ \sum_{j_1,j_2,j_3,j_4} k_{j_1,j_2,j_3,j_4} \Im \int_{\R} \ol{u_{j_1}} \ol{u_{j_2}} u_{j_3} \partial_x u_{j_4} dx.
\end{aligned}
\end{equation}
We emphasize that $\vec{a}$ represents the quadratic part of these quantities. It is sometimes convenient to express this structure as a vector.
Let us make the notion of the conservation law.
We denote the standard Sobolev space by $H^s = H^s(\R)$ for $s\ge 0$.
We let $H^\infty = \cap_{s\ge 0} H^s$.
Since the nonlinearity \eqref{E:Fj} is polynomial,
the local well-posedness in $H^\infty$ holds in a standard way (see, e.g., \cite{CazBook}).
We introduce the following notation.

\begin{definition}
Let $\Lambda = (\lambda_1,\dots, \lambda_{12}) \in \R^{12}$ and $\vec{a} =(a_1,a_2,a_3)\in \R^3$.
\begin{itemize}
\item We say
$\mathfrak{M}(\Lambda,\vec{a})$ (resp. $\mathfrak{P}(\Lambda,\vec{a})$)
holds if
$\mathcal{M}(\vec{a})({\bf u}(t))$ (resp. $\mathcal{P}(\vec{a})({\bf u}(t))$)
is independent of time for every solution ${\bf u(t)}\in C^\infty_t (I;(H^\infty_x)^2)$ of \eqref{E:sys}.
\item
We say $\mathfrak{E}(\Lambda,\vec{a})$ (resp, $\mathfrak{K}(\Lambda,\vec{a})$)
holds if
there exists ${\bf e} \in \R^{6}$
(resp. ${\bf k} \in \R^{2^4}$) such that,
for every solution ${\bf u(t)}\in C^\infty_t (I;(H^\infty_x)^2)$ of \eqref{E:sys},
$\mathcal{E}(\vec{a},{\bf e})({\bf u}(t))$ (resp. $\mathcal{K}(\vec{a},{\bf k})({\bf u}(t))$)
is independent of time.
\end{itemize}
\end{definition}
Here, we do not exclude the case $\vec{a}={\bf 0}$.
We remark that $\mathfrak{M}(\Lambda, {\bf 0})$, $\mathfrak{P}(\Lambda, {\bf 0})$, $\mathfrak{E}(\Lambda, {\bf 0})$, and $\mathfrak{K}(\Lambda, {\bf 0})$ are true
for all $\Lambda \in \R^{12}$ since the corresponding quantities become trivial ones (with the choices ${\bf e}={\bf 0}$ and ${\bf k}={\bf 0}$).

Let us recall the necessary and sufficient conditions for $\mathfrak{M}(\vec{a}, \Lambda)$,
 $\mathfrak{P}(\vec{a}, \Lambda)$,
 and
 $\mathfrak{E}(\vec{a}, \Lambda)$, which are introduced in \cite{MSU2}.
We introduce the following matrix-vector representation of \eqref{E:sys}:
\begin{equation}\label{E:defA}
  {A} =A(\Lambda):=
  \begin{bmatrix}
    \lambda_2 - \lambda_3 & -\lambda_1 + \lambda_8 - \lambda_9    & - \lambda_7                  \\
    \lambda_5             & -\lambda_3 +\lambda_{11}              & -\lambda_9                   \\
    \lambda_6             & -\lambda_4 + \lambda_5 + \lambda_{12} & -\lambda_{10} + \lambda_{11}
  \end{bmatrix}
\end{equation}
and
\begin{equation}\label{E:defV}
  {V}
=V(\Lambda):=
  \begin{bmatrix}
    \lambda_8-2\lambda_9                                      \\
    \frac12(-\lambda_2+2\lambda_3-\lambda_{10}+2\lambda_{11}) \\
    \lambda_4-2\lambda_5
  \end{bmatrix}.
\end{equation}
We remark that
$\Lambda \mapsto ({A},{V})$ is a linear bijection and hence that one can identify $\Lambda\in \R^{12}$ and
$({A},{V})$ through this bijection.
It is known that the matrix ${A}$ describes the mass conservation of the system.
\begin{theorem}[Mass conservation \cite{MSU2}]\label{T:Mcond}
Let $\Lambda \in \R^{12}$ and $\vec{a}=\ltrans{(a_1,a_2,a_3)} \in \R^3$.
$\mathfrak{M}(\vec{a},\Lambda)$ holds if and only if $\vec{a} \in \ker {A}(\Lambda)$, i.e.,
\begin{equation}\label{E:Mcond}
		{A}(\Lambda) \begin{bmatrix} a_1 \\ a_2 \\ a_3 \end{bmatrix} = \begin{bmatrix} 0 \\ 0 \\ 0 \end{bmatrix}.
\end{equation}
\end{theorem}
To state the necessary and sufficient condition for the second and the third conserved quantities,
we introduce one more matrix:
\begin{equation}\label{E:defB}
	\begin{aligned}
	{B}=B(\Lambda)&:= \begin{bmatrix}
	\tr {A}(\Lambda) - 2V_2 &
	2V_1 & 0 \\
	-V_3 &  \tr {A}(\Lambda) & V_1 \\
0&-2V_3
&\tr {A}(\Lambda) + 2V_2
	\end{bmatrix}\\
	&= \begin{bmatrix}
	2(\lambda_2-2\lambda_3 )&2(\lambda_8-2\lambda_9) & 0\\
	-(\lambda_4-2\lambda_5)&\lambda_2-2\lambda_3 - \lambda_{10} + 2\lambda_{11}
&\lambda_8-2\lambda_9\\
	0&-2(\lambda_4-2\lambda_5) &-2(\lambda_{10}-2\lambda_{11} )
	\end{bmatrix},
	\end{aligned}
\end{equation}
where
$V_j$ be the $j$-th component of ${V}(\Lambda)$.
We further introduce
\[
	W=W(\Lambda):= \ker {A}(\Lambda) \cap \ker {B}(\Lambda) \subset \R^3,
\]
which is a linear subspace of $\R^3$.
Note that $(A,B)=(0,0)$ is equivalent to $\Lambda=0$, which shows
$
	\dim W(\Lambda) \le 2
$
for all $\Lambda \neq0$.

\begin{theorem}[Momentum and Energy conservation \cite{MSU2}]\label{T:PEcond}
Let $\Lambda \in \R^{12}$ and $\vec{a}=\ltrans{(a_1,a_2,a_3)} \in \R^3$. The following four statements are equivalent:
\begin{enumerate}
\item
$\mathfrak{P}(\Lambda, \vec{a})$;
\item
$\mathfrak{E}(\Lambda, \vec{a})$;
\item $\vec{a} \in W(\Lambda)$, i.e., \eqref{E:Mcond} and
\begin{equation}\label{E:PEcond}
	{B}(\Lambda) \begin{bmatrix} a_1 \\ a_2 \\ a_3 \end{bmatrix} = \begin{bmatrix} 0 \\ 0 \\ 0
\end{bmatrix}
\end{equation}
hold;
\item The 
equation
\begin{equation}\label{E:etaeq}
	\begin{bmatrix}a_1 & a_2 \\ a_2 & a_3 \end{bmatrix} \begin{bmatrix}
\lambda_1 & \lambda_2 &
\lambda_3 & \lambda_4 &\lambda_5 & \lambda_6 \\
\lambda_7 & \lambda_8 &
\lambda_9 & \lambda_{10} &\lambda_{11} & \lambda_{12} \\
\end{bmatrix}=
\begin{bmatrix}
\eta_1 & 2\eta_2 &
\eta_2 & 2\eta_3 &\eta_4 & \eta_5 \\
\eta_2 & 2\eta_3 &
\eta_4 & 2\eta_5 &\eta_5 & \eta_6 \\
\end{bmatrix}
\end{equation}
for $(\eta_1,\dots,\eta_6)\in \R^6$ has a unique solution.
\end{enumerate}
If the condition is fulfilled then, the
conserved quantity $\mathcal{E}(\vec{a},{\bf e})$ takes the following unique form
\begin{equation}\label{E:Eform}
	\mathcal{E}(\Lambda,\vec{a}):=-\int_{\R} \begin{bmatrix}
	\ol{u_1} & \ol{u_2}
	\end{bmatrix}
	\begin{bmatrix}
	a_1 & a_2 \\ a_2 & a_3
	\end{bmatrix}
	\begin{bmatrix}
	\partial_x^2 {u_1} \\ \partial_x^2 {u_2}
	\end{bmatrix} dx + \sum_{j=1}^6 \eta_j \mathcal{V}_j(u_1,u_2),
\end{equation}
where $(\eta_1,\dots,\eta_6) \in \R^6$ is the solution of \eqref{E:etaeq}.
\end{theorem}
\begin{remark}\label{R:Estructure}
\begin{enumerate}
\item
Note that the energy $\mathcal{E} (\Lambda, \vec{a})$ depends not only on $\vec{a}$ but also on the coefficient $\Lambda \in \R^{12}$ via the solution $(\eta_1,\dots,\eta_6)\in \R^6$ of \eqref{E:etaeq}.
\item A consequence of this theorem is that
$
	\{\vec{a} \in \R^3 \ |\ \mathfrak{E}(\Lambda, \vec{a}) \} = W(\Lambda).
$
Hence, the existence of nontrivial conserved energy is equivalent to $\dim W(\Lambda) \ge 1$.
\item Since $W(\Lambda) \ni \vec{a} \mapsto (\eta_1,\dots,\eta_6)\in \R^6$ is linear, the map
\[
	W(\Lambda) \ni \vec{a} \mapsto
	\mathcal{E}(\Lambda,\vec{a}) \in ((H^\infty)^2 \to \R)
\]
is also linear.
One observes that this map is a bijection 
(an inverse map is given, for instance, by $\mathcal{E}(\Lambda,\vec{a})\mapsto \mathcal{E}(\vec{a},{\bf 0})\mapsto \vec{a}$)
and hence that
the set of the energy functionals $\{ \mathcal{E}(\Lambda,\vec{a})\ |\ \vec{a} \in W(\Lambda) \}$
is isomorphic to $W(\Lambda)$.
\item
We remark $\dim W(\Lambda)= 2$ may happen.
As for the aforementioned standard forms, \eqref{E:D} and \eqref{E:SD} possess this property. 
For such $\Lambda$, the set of energy functionals $\{ \mathcal{E}(\Lambda,\vec{a})\ |\ \vec{a} \in W(\Lambda) \}$
 forms a two dimensional linear subspace
 of $((H^\infty)^2 \to \R)$.
\end{enumerate}
\end{remark}
We now state our first main result, a necessary and sufficient condition  for the existence of the fourth conserved quantity.
\begin{theorem}\label{T:Kcond}
Let $\Lambda \in \R^{12}$ and $\vec{a} \in \R^3$.
$\mathfrak{K}(\Lambda, \vec{a})$ holds if and only if \eqref{E:Mcond}, \eqref{E:PEcond}, and
\begin{equation}\label{E:Kcond}
{\footnotesize
		\begin{bmatrix}
	\lambda_2&
	-2\lambda_1+\lambda_8&
	-3\lambda_7&
	\lambda_7&
	0&
	0\\
	\lambda_3&
	-\lambda_1 + \lambda_9&
	-\lambda_7&
	0&
	0&
	0\\
	\lambda_4&
	-\lambda_2+\lambda_{10}&
	-\lambda_1-\lambda_8-\lambda_9&
	\lambda_1+\lambda_9&
	0&
	0\\
	\lambda_5&
	\lambda_2-3\lambda_3+\lambda_{11}&
	-3\lambda_9&
	\lambda_8&
	0&
	0\\
	\lambda_6&
	-\lambda_5+\lambda_{12}&
	-\lambda_3-\lambda_{10}&
	\lambda_3+\lambda_{10}-\lambda_{11}&
	0&
	0\\
	0&
	\lambda_3&
	\lambda_9&
	-\lambda_1&
	-\lambda_7&
	0\\
	0&
	\lambda_4&
	-\lambda_2+\lambda_3+\lambda_{10}-\lambda_{11}&
	-\lambda_3+\lambda_{11}&
	-\lambda_8&
	0\\
	0&
	\lambda_5&
	0&
	-\lambda_3+\lambda_{11}&
	-\lambda_9&
	0\\
	0&
	\lambda_6&
	-\lambda_5&
	\lambda_{12}&
	-\lambda_{11}&
	0\\
	0&
	0&
	-\lambda_2-\lambda_{11}&
	\lambda_2-\lambda_3+\lambda_{11}&
	\lambda_1-\lambda_9&
	\lambda_7\\
	0&
	0&
	-\lambda_4-\lambda_5-\lambda_{12}&
	\lambda_5+\lambda_{12}&
	\lambda_2-\lambda_{10}&
	\lambda_8\\
	0&
	0&
	-3\lambda_5&
	\lambda_4&
	\lambda_3+\lambda_{10}-3\lambda_{11}&
	\lambda_9\\
	0&
	0&
	-3\lambda_6&
	\lambda_6&
	\lambda_4-2\lambda_{12}&
	\lambda_{10}\\
	0&
	0&
	-\lambda_6&
	0&
	\lambda_5-\lambda_{12}&
	\lambda_{11}\\
	\end{bmatrix}
\begin{bmatrix}
\eta_1 \\
\eta_2 \\
\eta_3 \\
\eta_4 \\
\eta_5 \\
\eta_6
\end{bmatrix}
=
\begin{bmatrix}
0\\0\\0\\0\\0\\0\\0\\0\\0\\0\\0\\0\\0\\0
\end{bmatrix}
}
\end{equation}
hold,
where $(\eta_1,\dots,\eta_6) \in \R^6$ is the solution to \eqref{E:etaeq}.
If the condition is satisfied then the conserved quantity $\mathcal{K}(\vec{a},{\bf k})$ takes the following unique form
\begin{equation}\label{E:Kform}
	\mathcal{K}(\Lambda,\vec{a}):=- \Im \int_{\R} \begin{bmatrix}
	\ol{u_1} & \ol{u_2}
	\end{bmatrix}
	\begin{bmatrix}
	a_1 & a_2 \\ a_2 & a_3
	\end{bmatrix}
	\begin{bmatrix}
	\partial_x^3 {u_1} \\ \partial_x^3 {u_2}
	\end{bmatrix} dx +
	\sum_{j=1}^6 \eta_j \mathcal{L}_j(u_1,u_2),
\end{equation}
where
\begin{align*}
	&\mathcal{L}_1(u_1,u_2):=\frac34 \Im\int_{\R} \ol{u_1}^2 \partial_x u_1^2 dx, &
	&\mathcal{L}_2(u_1,u_2):=3 \Im \int_{\R} \ol{u_1} \ol{u_2} \partial_x u_1^2 dx,\\
	&\mathcal{L}_3(u_1,u_2):= \frac32
	\Im \int_{\R} \ol{ u_1 u_2 } \partial_x (u_1u_2)dx,&
	&\mathcal{L}_4(u_1,u_2):= \frac34
	\Im \int_{\R} (\ol{ u_1 }^2 \partial_x (u_2^2) + \ol{ u_2 }^2 \partial_x (u_1^2)) dx,\\
	&\mathcal{L}_5(u_1,u_2):=3 \Im \int_{\R}  \ol{u_1}\ol{u_2} \partial_x u_2^2 dx ,&
	&\mathcal{L}_6(u_1,u_2):=\frac34 \Im \int_{\R} \ol{u_2}^2 \partial_x u_2^2 dx.
\end{align*}
\end{theorem}
\begin{remark}
Since $W(\Lambda) \ni \vec{a} \mapsto (\eta_1,\dots,\eta_6)\in\R^6$ is linear,
the map
\[
	W(\Lambda) \supset \{ \vec{a} \in \R^3 \ |\ 
	\mathfrak{K}(\Lambda,\vec{a}) \} \ni \vec{a}
	\mapsto\mathcal{K}(\Lambda,\vec{a}) \in ((H^\infty)^2 \to \R)	
\]
is also linear.
By a similar argument as in Remark \ref{R:Estructure} (3), the map is a bijection.
\end{remark}

\begin{remark}\label{R:KEPM}
Combining the Theorems \ref{T:Mcond}, \ref{T:PEcond}, and \ref{T:Kcond}, one sees that  
\begin{equation}\label{E:KEPM}
	\mathfrak{K}(\Lambda,\vec{a})
	\Rightarrow 
	\mathfrak{E}(\Lambda,\vec{a})
	\Leftrightarrow
	\mathfrak{P}(\Lambda,\vec{a})
	\Rightarrow
	\mathfrak{M}(\Lambda,\vec{a})
\end{equation}
for any $\Lambda \in \R^{12}$ and $\vec{a} \in \R^3$.  
Namely, the existence of a higher conserved quantity implies the existence of lower ones, with the same choice of $\vec{a}$.  
\end{remark}

\subsection{Non-degeneracy of conserved quantities and the Hamiltonian structure}

Before stating the classification results,
we give a handy criterion for the existence of the Hamiltonian structure with respect to the energy functional \eqref{E:Eform}.
Given $\Lambda \in \R^{12}$,
we can investigate the Hamiltonian structure of the corresponding system by looking at $W(\Lambda)$.
In our study, ``the exceptional case'' can be 
characterized in terms of $W(\Lambda)$.

We let
\begin{align*}
	\mathcal{P}_+ &= \{ (a_1,a_2,a_3)\in\R^3\ |\ a_1a_3 - a_2^2>0 \}, \\
	\mathcal{P}_0 &= \{ (a_1,a_2,a_3)\in\R^3\ |\ a_1a_3 - a_2^2=0 \}, \\
	\mathcal{P}_- &= \{ (a_1,a_2,a_3)\in\R^3\ |\ a_1a_3 - a_2^2<0 \}.
\end{align*}
We remark that if $\vec{a}$ belongs to $\mathcal{P}_+$ (resp. $\mathcal{P}_-$)
then the quadratic parts of the functionals $\mathcal{M}(\vec{a})$, $\mathcal{P}(\vec{a})$, $\mathcal{E}(\Lambda,\vec{a})$, and $\mathcal{K}(\Lambda, \vec{a})$
are sign-definite (resp. have sign $(1,-1)$).
Similarly, if $\vec{a} \in \mathcal{P}_0$ then
the quadratic parts of these quantities are degenerate. Based on these observation, we define as follows.
\begin{definition}
Let $\vec{a} \in \R^3$ be a nonzero vector.
We say quantities $\mathcal{M}(\vec{a})$, $\mathcal{P}(\vec{a})$, $\mathcal{E}(\Lambda,\vec{a})$, and $\mathcal{K}(\Lambda, \vec{a})$ are \emph{non-degenerate} (resp. \emph{degenerate}) if $\vec{a} \in \mathcal{P}_+\cup \mathcal{P}_-$ (resp, if $\vec{a} \in \mathcal{P}_0$).
\end{definition}
Note that $\mathcal{P}_0$ is a linear subspace. Further, $\mathcal{P}_+ \cup \mathcal{P}_0$ is a union of two closed conic sets,
and $\mathcal{P}_+$ are $\mathcal{P}_0$ its interior and boundary, respectively.
For a functional $\mathcal{T}: (H^\infty)^2 \ni (u_1,u_2) \mapsto \mathcal{T}(u_1,u_2)\in \C$, we let $\frac{\partial }{\partial u_j}\mathcal{T}$ and $\frac{\partial }{\partial \ol{u_j}}\mathcal{T}$ be Fr\'echet derivative of $\mathcal{T}$ with respect to $u_j$ and $\ol{u_j}$, respectively.
We emphasize that we distinguish $u_j$ and its complex conjugate $\ol{u_j}$.

If $W(\Lambda) \cap (\mathcal{P}_+ \cup \mathcal{P}_-)\neq \emptyset$, which means the existence of a non-degenerate conserved energy (or equivalently a non-degenerate conserved momentum),
then the system \eqref{E:sys} is Hamiltonian with respect to an energy functional of the form \eqref{E:Eform}.

\begin{theorem}[Hamiltonian structure]\label{T:Hamiltonian}
Let $\Lambda \in \R^{12}$.
Suppose that  $W \cap (\mathcal{P}_+ \cup \mathcal{P}_-)\neq \emptyset$.
For any $\vec{a} =\ltrans{(a_1,a_2,a_3)} \in W(\Lambda)\cap(\mathcal{P}_+ \cup \mathcal{P}_-)$, $\mathfrak{E} (\Lambda,\vec{a})$ holds and
 \eqref{E:sys} is written as
\begin{equation}\label{E:Hformsys}
	i\partial_t \begin{bmatrix}
	u_1\\
	u_2
	\end{bmatrix}
	= \begin{bmatrix}
	a_1 & a_2 \\
	a_2 & a_3
	\end{bmatrix}^{-1} \begin{bmatrix}
	\frac{\partial  }{\partial \overline{u_1}} \\
	\frac{\partial }{\partial \overline{u_2}}
	\end{bmatrix}
	\mathcal{E}(\Lambda,\vec{a})(u_1,u_2).
\end{equation}
Furthermore, if we introduce
real variables $(p_1,p_2,q_1,q_2)$
in the following manner then \eqref{E:sys} reads as 
\begin{align}\label{E:Hamiltonian}
	\dot{p_1} &= \frac{\partial}{\partial q_1}\mathcal{E}(\Lambda,\vec{a}), &
	\dot{p_2} &= \frac{\partial}{\partial q_2}\mathcal{E}(\Lambda,\vec{a}), & 
	\dot{q_1} &= -\frac{\partial}{\partial p_1}\mathcal{E}(\Lambda,\vec{a}), & 
	\dot{q_2} &= -\frac{\partial}{\partial p_2}\mathcal{E}(\Lambda,\vec{a}):
\end{align}
\begin{enumerate}
\item
In the case $\vec{a}\in \mathcal{P}_+$ and $a_1>0$, 
we introduce $(p_1,p_2,q_1,q_2)$ via
\[
	\begin{bmatrix}
	p_1 + i q_1 \\
	p_2 + i q_2 
	\end{bmatrix}
	= \sqrt2 M \begin{bmatrix} u_1 \\ u_2 \end{bmatrix}
\]
with an arbitrary matrix $M \in GL^2$ such that
\[
	\ltrans{M}^{-1} \begin{bmatrix}
	a_1 & a_2 \\ a_2 & a_3 
	\end{bmatrix}
	M^{-1} = \begin{bmatrix}
	1 & 0 \\ 0 & 1 
	\end{bmatrix}.
\]
\item
In the case $\vec{a}\in \mathcal{P}_+$ and $a_1<0$, 
we introduce $(p_1,p_2,q_1,q_2)$ via
\[
	\begin{bmatrix}
	q_1 + i p_1 \\
	q_2 + i p_2 
	\end{bmatrix}
	= \sqrt2 M \begin{bmatrix} u_1 \\ u_2 \end{bmatrix}
\]
with an arbitrary matrix $M \in GL^2$ such that
\[
	\ltrans{M}^{-1} \begin{bmatrix}
	a_1 & a_2 \\ a_2 & a_3 
	\end{bmatrix}
	M^{-1} = \begin{bmatrix}
	-1 & 0 \\ 0 & -1 
	\end{bmatrix}.
\]
\item
In the case $\vec{a}\in \mathcal{P}_-$, 
we introduce $(p_1,p_2,q_1,q_2)$ via
\[
	\begin{bmatrix}
	p_1 + i q_2 \\
	p_2 + i q_1 
	\end{bmatrix}
	= \sqrt2 M \begin{bmatrix} u_1 \\ u_2 \end{bmatrix}
\]
with an arbitrary matrix $M \in GL^2$ such that
\[
	\ltrans{M}^{-1} \begin{bmatrix}
	a_1 & a_2 \\ a_2 & a_3 
	\end{bmatrix}
	M^{-1} = \begin{bmatrix}
	0 & 1 \\ 1 & 0 
	\end{bmatrix}.
\]
\end{enumerate}
\end{theorem}

It is likely that, in the other case, \eqref{E:sys} is not Hamiltonian with respect to any energy functional of the form \eqref{E:Eform}, at least in a standard way.
Note that if we assume that the assumption of the theorem fails, then there are two possible scenarios; (a) $W(\Lambda)=\{0\}$ or (b) $W(\Lambda) \cap (\mathcal{P}_0\setminus\{0\})\neq \emptyset$.
In the first case, there is no nontrivial energy functional (Theorem \ref{T:PEcond}).
It will turn out that, in the second case, one can isolate a single cubic NLS equation and the energy corresponds to the single equation is the only energy functional of the form \eqref{E:Eform} (see Theorem \ref{T:main2}, below).

In the theorem, the choice of $M \in GL_2(\R)$ is not specified. However, one easily finds such a matrix by means of the standardization of the quadratic form, or more simply, via a square completion. For instance, one choice of a matrix is given in the proof of the theorem.

\subsection{Standard forms for systems which possess the fourth conserved quantity}

Our main classification results are as follows.
We first consider the Hamiltonian case, i.e., the case where the assumption of Theorem \ref{T:Hamiltonian} is satisfied.

\begin{theorem}\label{T:main1}
Let $\Lambda \in \R^{12}$ with $\Lambda \neq0$.
Suppose that $W \cap (\mathcal{P}_+ \cup \mathcal{P}_-)\neq \emptyset$ and that
$\mathfrak{K}(\Lambda,\vec{a})$ holds for some $\vec{a} \neq0$.
Then, 
there exists $M \in GL_2(\R)$ such that
if we introduce change of variables
\[
	\begin{bmatrix} v_1 \\ v_2 \end{bmatrix} =
	M
	\begin{bmatrix} u_1 \\ u_2 \end{bmatrix},
\]
where $(u_1,u_2)$ is a solution to \eqref{E:sys} with coefficient $\Lambda$, then the system for $(v_1,v_2)$ is either 
 \eqref{E:M}, 
\eqref{E:HM}, \eqref{E:D}, \eqref{E:SD}, \eqref{E:SH}, 
\begin{equation}\label{E:E}\tag{E}
	\left\{
	\begin{aligned}
	&i \partial_t u_1 + \partial_x^2 u_1 = 2\sigma( |u_1|^2u_1 + 2|u_2|^2 u_1 - u_2^2 \ol{u_1}), \\
	&i \partial_t u_2 + \partial_x^2 u_2 = 2\sigma( 2|u_1|^2u_2 - u_1^2\ol{u_2} + |u_2|^2u_2),
	\end{aligned}
	\right.
\end{equation}
where $\sigma \in \{-1,1\}$, or 
the Doubly-hyperbolic system
\begin{equation}\label{E:DH}\tag{DH}
	\left\{
	\begin{aligned}
	&i \partial_t u_1 + \partial_x^2 u_1 = 2|u_1|^2u_1 -2(2|u_2|^2u_1 +u_2^2 \ol{u_1}), \\
	&i \partial_t u_2 + \partial_x^2 u_2 = 2(2|u_1|^2u_2 + u_1^2\ol{u_2})-2|u_2|^2u_2.
	\end{aligned}
	\right.
\end{equation}
\end{theorem}
\begin{remark}\label{R:main1scond}
We see from \eqref{E:KEPM} and Theorem \ref{T:Hamiltonian} that
if $\mathfrak{K}(\Lambda,\vec{a})$ holds for some $\vec{a} \in \mathcal{P}_+ \cup \mathcal{P}_-$ then the assumption of Theorem \ref{T:main1} is fulfilled.
\end{remark}

The additional systems \eqref{E:E} and \eqref{E:DH} appear in this theorem. This is simply because the range of the change of variables is restricted to $M \in GL_2(\R)$ in the theorem. Under real change of variables, they cannot be reduced to any of the previously listed systems. However, if we extend the range of the change of variables to the complex domain, we can reduce them.
Indeed, if $(u_1,u_2)$ is a solution to \eqref{E:E} then the pair
\[
v_1 = iu_1 + u_2, \quad v_2 = iu_1 - u_2.
\]
solves \eqref{E:D}. This reduction is discussed in \cite{Kajinaga_1998,park1999}.
Similarly, \eqref{E:DH} is reduced to \eqref{E:SH}. Indeed, if $(u_1,u_2)$ solves  \eqref{E:DH} then the pair
\begin{equation}\label{E:DHtoSH}
v_1 = u_1 + iu_2, \quad v_2 = u_1 - iu_2
\end{equation}
solves \eqref{E:SH}.
The remaining twelve systems are mutually inequivalent even under complex linear changes of variables.
\begin{theorem}\label{T:inequivalence}
The twelve standard forms listed in \eqref{E:M}, \eqref{E:HM}, \eqref{E:D}, \eqref{E:SD}, and \eqref{E:SH} are pairwise inequivalent under invertible complex linear changes of the component variables. More precisely, if a change of variables
\[
\begin{bmatrix} v_1 \\ v_2 \end{bmatrix}
=
M
\begin{bmatrix} u_1 \\ u_2 \end{bmatrix},
\qquad M\in GL_2(\C),
\]
transforms one of these standard forms into another, then the two standard forms coincide.
\end{theorem}

We next consider the case where the assumption of Theorem \ref{T:Hamiltonian} fails.

\begin{theorem}\label{T:main2}
Let $\Lambda \in \R^{12}$ with $\Lambda \neq0$.
Suppose that $W \cap (\mathcal{P}_+ \cup \mathcal{P}_-)= \emptyset$
 and
$\mathfrak{K}(\Lambda,\vec{a})$ holds for some $\vec{a} \neq0$.
Then, there exists ${M} \in GL_2(\R)$ such that
if we introduce change of variables
\[
	\begin{bmatrix} v_1 \\ v_2 \end{bmatrix} =
	{M} 
	\begin{bmatrix} u_1 \\ u_2 \end{bmatrix},
\]
where $(u_1,u_2)$ is a solution to \eqref{E:sys} with coefficient $\Lambda$, then the system for $(v_1,v_2)$, of which unknown is again denoted by $(u_1,u_2)$, is 
\begin{equation}\label{E:P1}
	\left\{
	\begin{aligned}
	&i \partial_t u_1 + \partial_x^2 u_1 = 2\alpha |u_1|^2u_1, \\
	&i \partial_t u_2 + \partial_x^2 u_2 = F_2(u_1,u_2),
	\end{aligned}
	\right.
\end{equation}
where $\alpha \in \{-1,0,1\}$ and $F_2$ satisfies one of the following:
\begin{itemize}
\item
	$F_2 = \lambda_9 u_1^2 \ol{u_2}$
with $\lambda_9\neq0$;
\item
$F_2 = \lambda_8 |u_1|^2 u_2
	+ \lambda_9 u_1^2 \ol{u_2}$,
with $\lambda_8\neq0$ such that
$(\lambda_8,\lambda_9) \neq (2\kappa,\kappa)$;
\item
	$F_2= \lambda_7 |u_1|^2 u_1
	+ \lambda_9 u_1^2 \ol{u_2}
	+ 2\sigma u_2^2 \ol{u_1}$
with $\sigma\in\{-1,1\}$;
\item 
$
	F_2=\lambda_7 |u_1|^2 u_1
	+ \lambda_8 |u_1|^2 u_2 + \lambda_9 u_1^2 \ol{u_2}
	+ \lambda_{10} |u_2|^2 u_1 + \lambda_{11} u_2^2 \ol{u_1}
	+ \lambda_{12} |u_2|^2 u_2
$
with
\[
	[\lambda_{12} \in \{-2,2\}, \quad \lambda_{10}=0], \qquad \text{or} \qquad
	[\lambda_{12}=\lambda_{8}=0, \quad \lambda_{10} \in \{-2,2\}],
\]
and
\[
	\lambda_8-2\lambda_9 \neq0, \quad 
	-\lambda_{10}+2\lambda_{11}
	\neq0,
	 \quad \text{ or }\quad
	\begin{bmatrix}
	-\kappa+\lambda_8-\lambda_9 \\ 
	\lambda_{11} \\
	\lambda_{12}
	\end{bmatrix}
	\times
	\begin{bmatrix}
	- \lambda_7 \\ -\lambda_9 \\ -\lambda_{10}+\lambda_{11}
	\end{bmatrix}
	\neq
	0.
\]
\end{itemize}
The transformed system satisfies $W=\Span\{\ltrans{(1,0,0)}\}$. In particular,
\[
	\int_\R \left(|\partial_x u_{1}|^2 +\alpha |u_1|^4\right)dx \quad\text{and}\quad
	\Im \int_\R \left(-\ol{u_1} \partial_x^3 u_{1} +\frac32 \alpha \ol{u_1}^2 \partial_x u_1^2\right)dx.
\]
and their constant multiples
are only conserved energy \eqref{E:Eform} and fourth conserved quantity \eqref{E:Kform} of the transformed system, respectively.
\end{theorem}
We note that the coefficients of \eqref{E:P1} are subject to several restrictions.
Some of these are necessary merely for the failure of the assumption of Theorem \ref{T:Hamiltonian}. If these conditions are not met, the system satisfies the assumptions of Theorem \ref{T:main1}.

\begin{remark}
In fact, in the theorem, the existence of a nontrivial fourth conserved quantity does not play any role beyond ensuring that $W \neq \{0\}$.
The same conclusion as in the theorem holds under $W \neq \{0\}$ and $W \cap (\mathcal{P}_+ \cup \mathcal{P}_-)= \emptyset$.
See the proof for details.
\end{remark}

\subsection{Lax formulation of the 12 standard forms}

We now summarize the matrix formulation of the standard forms.
Note that those for \eqref{E:SD} seem new and the others are known.
\begin{theorem}\label{T:main3}
\eqref{E:M}, 
\eqref{E:HM}, \eqref{E:D}, \eqref{E:SD}, and \eqref{E:SH} enjoy matrix formulation in the following matrices, where $Q^\dagger$ denotes the complex transpose of $Q$:
\begin{itemize}
\item \eqref{E:M} has a matrix formulation with
\[
	Q = \begin{bmatrix}
	u_1  \\ u_2 
	\end{bmatrix}, \quad
	R = \alpha Q^\dagger=
	\begin{bmatrix}
	\alpha \ol{u_1} & \alpha \ol{ u_2} 
	\end{bmatrix},
\]
where $\alpha\in \{-1,1\}$ is the same constant as the equation.
\item \eqref{E:HM}  has a matrix formulation with
\[
	Q = \begin{bmatrix}
	u_1 \\ u_2 
	\end{bmatrix}, \quad
	R = Q^\dagger\begin{bmatrix}
	1& 0 \\ 0 & -1
	\end{bmatrix}=
	\begin{bmatrix}
	\ol{u_1} &  -\ol{u_2} 
	\end{bmatrix}.
\]
\item \eqref{E:D} has a matrix formulation with
\[
	Q = \begin{bmatrix}
	u_1 & 0 \\0 &  u_2 
	\end{bmatrix}, \quad
	R = Q^\dagger \begin{bmatrix}
	\alpha_1 & 0 \\
	0 & \alpha_2
	\end{bmatrix}
	=\begin{bmatrix}
	\alpha_1 \ol{u_1} & 0\\0&\alpha_2 \ol{ u_2} 
	\end{bmatrix},
\]
where $\alpha_1,\alpha_2 \in \{-1,0,1\}$ are the same constants in the system.
\item \eqref{E:SD} has a matrix formulation with
\[
	Q = \begin{bmatrix}
	u_2 &  u_1 \\ u_1 & 0
	\end{bmatrix}, \quad
	R = \begin{bmatrix}
	0 & 1 \\ 1 & 0 
	\end{bmatrix}	Q^\dagger \begin{bmatrix}
	0 & \sigma_1 \\ \sigma_1 & \sigma_2
	\end{bmatrix}=
	\begin{bmatrix}
	0 & \sigma_1 \ol{u_1} \\ \sigma_1 \ol{u_1} & \sigma_1 \ol{u_2} + \sigma_2 \ol{u_1}
	\end{bmatrix},
\]
where $\sigma_1,\sigma_2 \in \{-1,0,1\}$ are the same constants as in the system.
\item \eqref{E:SH}  has a matrix formulation with
\[
	Q = \begin{bmatrix}
	0 &  u_1 \\ u_2 & 0
	\end{bmatrix}, \quad
	R = \begin{bmatrix}
	0 & 1 \\ 1 & 0 
	\end{bmatrix} Q^\dagger \begin{bmatrix}
	0 & 1 \\ 1 & 0 
	\end{bmatrix}=
	\begin{bmatrix}
	0 & \ol{ u_1} \\ \ol{u_2} & 0
	\end{bmatrix}.
\]
\end{itemize}
\end{theorem}

One expects that if a system \eqref{E:sys} has a matrix formulation then it has a fourth conserved quantity and hence satisfies the assumption of Theorem \ref{T:main1} or Theorem \ref{T:main2}.
We have a partial answer.

\begin{theorem}\label{T:main4}
Pick $\Lambda \in \R^{12}$.
Suppose that the system \eqref{E:sys} with coefficient $\Lambda$ has the matrix formulation \eqref{E:QRsys}.
Suppose that 
\begin{enumerate}
\item every element of $Q$ is a linear combination of $u_1$ and $u_2$ with real coefficients;
\item every element of $R$ is a linear combination of $\overline{u_1}$ and $\overline{u_2}$ with real coefficients;
\item
$\Re \tr (QR)$ is a nontrivial quadratic form of $(u_1,u_2,\ol{u_1},\ol{u_2})$.
\end{enumerate}
Then, 
there exists a nontrivial $\vec{a} \in \R^3$
such that $\mathfrak{K}(\Lambda, \vec{a})$ holds, and hence the system satisfies the assumption of Theorem \ref{T:main1} or \ref{T:main2}.
Further, if $\Re \tr (QR)$ is non-degenerate quadratic form then
assumption of Theorem \ref{T:main1} is satisfied.
\end{theorem}
We note that all the matrix formulations of the standard forms given in Theorem \ref{T:main3} satisfy the assumption of the theorem.

\begin{remark}\label{R:answer}
By combining this theorem with Theorems \ref{T:main1}, \ref{T:main2}, and \ref{T:main3}, we obtain the following trichotomy for the integrability of the system \eqref{E:sys}:
For a given system of the form \eqref{E:sys}, exactly one of the following holds:
\begin{enumerate}
\renewcommand{\labelenumi}{(\alph{enumi})}
\item  
The system possesses a nontrivial fourth conserved quantity and a conserved energy with a non-degenerate quadratic part.
In this case, it is integrable and can be reduced to one of the 12 standard forms (Theorems \ref{T:main1} and \ref{T:main3}).
\item  
The system possesses a nontrivial fourth conserved quantity, however, all the conserved energy have a degenerate quadratic part.
In this case, One can isolate a single cubic NLS equation and all the conserved energy of the system is the energy functional of the isolated single NLS equation (Theorem \ref{T:main2}).
\item  
The system does not admit a nontrivial fourth conserved quantity.
In this case, it does not satisfy the assumptions of Theorem \ref{T:main4}, i.e., it either lacks a matrix formulation of the form \eqref{E:QRsys}, or, if such a formulation exists, no choice of formulation satisfies all three properties stated in the assumptions of Theorem \ref{T:main4}.
\end{enumerate}
In the last two cases, it is likely that the system is not integrable.
However, it is generally hard to prove non-integrability.
At the very least, even if such a structure exists, it is not a standard one in the sense that it must be consistent with the degeneracy of conserved energy functional in case (b) or the nonexistence of a nontrivial fourth conserved quantity in case (c).
\end{remark}
\medskip

The rest of the paper is organized as follows.  
Before proving the theorems, we summarize the conserved quantities and related properties of each standard form in Section \ref{S:summary}.  
In Section \ref{S:review}, we recall the criteria for the mass, momentum, and energy conservation and restate Theorems \ref{T:Mcond} and \ref{T:PEcond}.  
We prove Theorem \ref{T:Kcond} in Sections \ref{S:Kcondpf1}, \ref{S:4}, and \ref{S:6}.  
Section \ref{S:fin} is dedicated to proving Theorems \ref{T:main1}, \ref{T:inequivalence}, and \ref{T:main2}.  
Finally, we establish Theorem \ref{T:main4} in Section \ref{S:inverse}.  
We omit a detailed proof of Theorem \ref{T:main3} since it is checked easily.

\section{Properties of the 12 standard forms}\label{S:summary}

In this section, we summarize the properties of the standard forms.
We also consider \eqref{E:DH} since it has a characteristic property.
Table \ref{tab:example} provides a summary of 
$\dim \ker A$, $\dim W$, and the possible types of energy.
Here, the possible types of energy refer to the sets $\mathcal{P} \in \{\mathcal{P}_+, \mathcal{P}_0, \mathcal{P}_-\}$ that satisfy the condition $W \cap (\mathcal{P} \setminus \{0\}) \neq \emptyset$.
We now proceed to verify the values and properties summarized in Table \ref{tab:example} by examining each case in detail.
\begin{table}[htbp]
    \centering
    \renewcommand{\arraystretch}{1.2}     \begin{tabular}{|c||c|c|c|}
        \hline
        System & $\dim \ker A$ & $\dim W$ & Possible energy type \\  
        \hline
        \eqref{E:M} & 3 & 1 & $\mathcal{P}_+$   \\  
        \hline
        \eqref{E:HM} & 3 & 1 & $\mathcal{P}_-$   \\  
        \hline
        \eqref{E:D} & 2 & 2 & $\mathcal{P}_+$, $\mathcal{P}_0$, $\mathcal{P}_-$   \\  
        \hline
        \eqref{E:SD} & 2 & 2 & $\mathcal{P}_0$, $\mathcal{P}_-$   \\  
        \hline
        \eqref{E:SH} & 1 & 1 & $\mathcal{P}_-$   \\  
        \hline
        \eqref{E:DH} & 2 & 2 & $\mathcal{P}_-$   \\  
        \hline
    \end{tabular}
    \vspace{5pt} 
    \caption{Dimensions of $\ker A$ and $W$, along with the possible types of energy for each standard form.}
    \label{tab:example}
\end{table}

As seen in Theorem \ref{T:Mcond}, we have
\[
	 \ker A(\Lambda) = \{ \vec{a} \in \R^3 \ |\ \mathfrak{M}(\Lambda, \vec{a}) \} .
\]
Hence, $\dim \ker A$ represents the number of linearly independent conserved mass quantities.
Similarly, by Theorem \ref{T:PEcond}, we obtain
\[
	W(\Lambda) = \{ \vec{a} \in \R^3 \ |\ \mathfrak{E}(\Lambda, \vec{a}) \} .
\]
Thus, $\dim W$ corresponds to the number of linearly independent energy quantities.
For the standard forms, it can be verified that
\begin{equation}\label{E:WK}
W(\Lambda)=\{ \vec{a} \in \R^3 \ |\ \mathfrak{K}(\Lambda, \vec{a}) \}
\end{equation}
holds as well.
Hence,
this number also equals the number of linearly independent fourth conserved quantities.
Note that this is nontrivial only when $\dim W=2$ since we already know that 
the inclusion ``$\supset$'' is always true (Remark \ref{R:KEPM}) and that
the right hand side is a linear space with at least one nontrivial element.

We note that these values and properties are invariant under a real change of variables. 
Additionally, we observe that \eqref{E:P1} satisfies
\[
	\dim \ker A \le 3, \qquad
	\dim W = 1,
\]
and the possible energy type is $\mathcal{P}_0$.
Thus, if it is known a priori that a system \eqref{E:sys} possesses a nontrivial fourth conserved quantity, then the group of systems to
which
the corresponding standard form belongs can be uniquely determined by examining these dimensions and the possible types of energy.

\subsection{Manakov system \eqref{E:M}}

The system is derived in \cite{Manakov} as an asymptotic model governing the propagation
of the electric field in a waveguide (see also \cite{Menyuk1,Menyuk2}).
The integrability of the system is well known.
The soliton solutions are extensively studied (see \cite{Pr,M2,Tsuchida2013} and references therein).

Define
\[
	\Lambda_{\text{M}}:=
	(2\alpha,0,0,2\alpha,0,0,0,2\alpha,0,0,0,2\alpha) \in \R^{12},
\]
where $\alpha\in\{-1,1\}$.
The matrix-vector representation is as follows:
\[
	A(\Lambda_{\text{M}})= O, \quad V(\Lambda_{\text{M}})= \begin{bmatrix} 2\alpha \\ 0 \\ 2\alpha \end{bmatrix}.
\]
From the perspective of the conserved quantities, one characteristic property of this system is that
$$\{ \vec{a} \in \R^3 \ |\ \mathfrak{M}(\Lambda_{\text{M}}, \vec{a}) \} = \ker A(\Lambda_{\text{M}})= \R^3,$$
i.e., $\mathcal{M}(\vec{a})$ is conserved for any choice of $\vec{a}\in \R^3$.
This is better than the decoupling system \eqref{E:D}.
Since
\[
	B(\Lambda_{\text{M}})= \begin{bmatrix}
	0 & 4\alpha & 0 \\
	-2 \alpha & 0 & 2\alpha \\
	0 & -4 \alpha & 0
	\end{bmatrix},
\]
we have
\[
	W(\Lambda_{\text{M}})= \Span \{ \ltrans{(1,0,1)} \}.
\]
Hence, the possible energy type is $\mathcal{P}_+$. In particular,
$\mathfrak{P} (\Lambda_{\text{M}}, \ltrans{(1,0,1)})$
and $\mathfrak{E} (\Lambda_{\text{M}}, \ltrans{(1,0,1)})$ hold. 
With this choice $\vec{a}=\ltrans{(1,0,1)} \in \mathcal{P}_+$, the solution to \eqref{E:etaeq} is 
$(\eta_1,\eta_2,\eta_3,\eta_4,\eta_5)=(2\alpha,0,\alpha,0,0,2\alpha)$ and hence
the energy given by \eqref{E:Eform} takes the form
\[
	\mathcal{E}(\Lambda_{\text{M}},\ltrans{(1,0,1)}) =
	\int_{\R} (
	|\partial_x {u_1}|^2 +| \partial_x {u_2}|^2 ) dx + \alpha \int (|u_1|^2 + |u_2|^2)^2dx ,
\]
Further,
\eqref{E:M} is Hamiltonian with respect to this energy.
The fourth conserved quantity is \begin{align*}
	\mathcal{K}(\Lambda_{\text{M}},\ltrans{(1,0,1)})&=- \Im \int_{\R}
	 (\ol{u_1}\partial_x^3 {u_1} + \ol{u_2}\partial_x^3 {u_2}) dx\\
	 &\quad +
	\frac{3\alpha}2 \Im\int_{\R} (\ol{u_1}^2 \partial_x u_1^2+ \ol{u_1u_2} \partial_x (u_1u_2) +\ol{u_2}^2 \partial_x u_2^2) dx.
\end{align*}

\subsection{Hyperbolic-type Manakov \eqref{E:HM}}

This model is introduced in \cite{LF1978} (see also \cite{Makhankov1981,MP1982}).
Define
\[
	\Lambda_{\text{HM}} := 
	(2,0,0,-2,0,0,  0,2,0,  0,0,-2)
\]
The matrix-vector representation is
\[
	A(\Lambda_{\text{HM}})= O, \quad V(\Lambda_{\text{HM}})= \begin{bmatrix} 2 \\ 0 \\ -2 \end{bmatrix}.
\]
This system also satisfies
$\{ \vec{a} \in \R^3 \ |\ \mathfrak{M}(\Lambda_{\text{HM}}, \vec{a}) \} =\ker A(\Lambda_{\text{HM}}) = \R^3$,
which is shared with \eqref{E:M}.
Further, since
\[
	B(\Lambda_{\text{HM}})= \begin{bmatrix}
	0 & 4 & 0 \\
	2 & 0 & 2 \\
	0 & 4 & 0
	\end{bmatrix},
\]
one sees that
\[
	W(\Lambda_{\text{HM}})= \Span \{ \ltrans{(1,0,-1)} \}.
\]
The possible energy type is $\mathcal{P}_-$ and hence
the system \eqref{E:HM} is hyperbolic type.
In particular, $\mathfrak{P} (\Lambda_{\text{HM}}, \ltrans{(1,0,-1)})$
and $\mathfrak{E} (\Lambda_{\text{HM}}, \ltrans{(1,0,-1)})$ hold. 
Fix $\vec{a}=\ltrans{(1,0,-1)} \in \mathcal{P}_-$. The solution to \eqref{E:etaeq} is 
$(\eta_1,\eta_2,\eta_3,\eta_4,\eta_5,\eta_6)=(2,0,-1,0,0,0,2)$ and hence
the energy given by \eqref{E:Eform} takes the form
\[
	\mathcal{E}(\Lambda_{\text{HM}},\ltrans{(1,0,-1)}) =
	\int_{\R} (
	|\partial_x {u_1}|^2 -| \partial_x {u_2}|^2 ) dx +  \int (|u_1|^2 - |u_2|^2)^2dx .
\]
Further, \eqref{E:HM} is Hamiltonian with respect to this energy.
The fourth conserved quantity is given by
\begin{align*}
	\mathcal{K}(\Lambda_{\text{HM}},\ltrans{(1,0,-1)})&=- \Im \int_{\R}
	 (\ol{u_1}\partial_x^3 {u_1} - \ol{u_2}\partial_x^3 {u_2}) dx\\
	 &\quad +
	\frac{3}2 \Im\int_{\R} (\ol{u_1}^2 \partial_x u_1^2- \ol{u_1u_2} \partial_x (u_1u_2) +\ol{u_2}^2 \partial_x u_2^2) dx.
\end{align*}
Here, we choose the standard form so that
the similarity of this system with \eqref{E:M} is clear.
As a result, we have $W(\Lambda_{\text{HM}})= \Span \{ \ltrans{(1,0,-1)} \}.$ The standard forms for other two hyperbolic systems \eqref{E:SD} and \eqref{E:SH}
are chosen so that $W(\Lambda) \cap (\mathcal{P}_- \cup \{0\})= \Span \{ \ltrans{(0,1,0)} \}$.
To transform \eqref{E:HM} into a form satisfying this property, it suffices to choose
\[
	\begin{bmatrix} v_1 \\ v_2 \end{bmatrix}
	= \begin{bmatrix}
	\frac1{\sqrt2} & \frac1{\sqrt2} \\
	-\frac1{\sqrt2} & \frac1{\sqrt2}
	\end{bmatrix}
	\begin{bmatrix} u_1 \\ u_2 \end{bmatrix}.
\]
Then, the system for $(v_1,v_2)$ turns into
\begin{equation}\label{E:HMp}\tag{HM'}
	\left\{
	\begin{aligned}
	&i \partial_t v_1 + \partial_x^2 v_1 = 2(\ol{v_1}v_2 + v_1 \ol{v_2})v_1, \\
	&i \partial_t v_2 + \partial_x^2 v_2 = 2(\ol{v_1}v_2 + v_1 \ol{v_2})v_2.
	\end{aligned}
	\right.
\end{equation}

\subsection{Decoupled system \eqref{E:D}}

As mentioned above, the system \eqref{E:E} appearing in Theorem \ref{T:main1} has a physical background \cite{Kajinaga_1998,park1999} (see also \cite{nakkeeran2001}).
Although the study of this system is completely reduced to the single cubic NLS equation \eqref{E:singleNLS}, the system must be taken into account when we discuss general theory of systems, as seen in Theorem \ref{T:main1}.

Define
\[
	\Lambda_{\text{D}}
	:= (2\sigma_1,0,0,0,0,0, 0,0,0, 0,0, 2\sigma_2).
\]
The matrix-vector representation is
\[
	A(\Lambda_{\text{D}})= \begin{bmatrix}
	0 & -2\sigma_1 & 0 \\
	0 & 0 & 0 \\
	0 & 2 \sigma_2 & 0 
	\end{bmatrix}, \quad V(\Lambda_{\text{D}})= O.
\]
Hence, we have $\dim \ker A(\Lambda_{\text{D}})=2$ and further
\[
	\{ \vec{a} \in \R^3 \ |\ \mathfrak{M}(\Lambda_{\text{D}}, \vec{a}) \} =\ker A(\Lambda_{\text{D}})=  \Span \{ (1,0,0), (0,0,1)\}.
\]
This merely implies that both $\|u_1\|_{L^2}^2$ and $\| u_2 \|_{L^2}^2$ are conserved.
We point out that, as for the mass conservation law, the Manakov systems have better property than the decoupled system.

Further, since
\[
	B(\Lambda_{\text{D}})= O,
\]
we have
\[
	W(\Lambda_{\text{D}})= \Span \{ \ltrans{(1,0,0)} ,\ltrans{(0,0,1)} \}.
\]
Notice that $\dim W(\Lambda_{\text{D}})=2$, in particular.
Again, this reflects the fact that $u_1$ and $u_2$ are solutions to 1D cubic NLS equation (or linear Schrodinger equation) and hence 
their momentum and energy are conserved individually.
Indeed,
if we choose $\vec{a}=\ltrans{(1,0,0)}$ then the solution to \eqref{E:etaeq} is 
$(\eta_1,\eta_2,\eta_3,\eta_4,\eta_5,\eta_6)=(2\sigma_1,0,0,0,0,0)$ and hence
the energy given by \eqref{E:Eform} takes the form
\[
	\mathcal{E}_{\text{D},1}:= \mathcal{E}(\Lambda_{\text{D}},\ltrans{(1,0,0)}) =
	\int_{\R} 
	|\partial_x {u_1}|^2  dx + \sigma_1 \int |u_1|^4 dx .
\]
Similarly, the choice $\vec{a}=\ltrans{(0,0,1)}$
gives us the conservation of
\[
	\mathcal{E}_{\text{D},2}:= \mathcal{E}(\Lambda_{\text{D}},\ltrans{(0,0,1)}) = 
	\int_{\R} 
	|\partial_x {u_2}|^2  dx + {\sigma_2} \int |u_2|^4 dx .
\]
The conservation of these energy functionals are obvious also from the 
fact that $u_1$ and $u_2$ are solutions to the single cubic NLS equation.
For general vector $\vec{a} \in W(\Lambda_{\text{D}})$, the energy functional
$\mathcal{E}(\Lambda_{\text{D}},\vec{a})$ is a linear combination of $\mathcal{E}_{\text{D},1}$ and $\mathcal{E}_{\text{D},2}$.
Note that $W(\Lambda_{\text{D}})$ has intersections of $\mathcal{P}_+$, $\mathcal{P}_0$, and $\mathcal{P}_-$.
In particular, the choice choose $\ltrans{(1,0,1)}\in W(\Lambda_{\text{D}}) \cap \mathcal{P}_+$ gives us
\[
	\mathcal{E}(\Lambda_{\text{D}},\ltrans{(1,0,1)}) =
	\mathcal{E}_{\text{D},1} + \mathcal{E}_{\text{D},2} =
	\int_{\R} 
	(|\partial_x {u_1}|^2 + |\partial_x {u_2}|^2 ) dx +  \int ( \sigma_1 |u_1|^4 + \sigma_2 |u_2|^4) dx .
\]
The system \eqref{E:D} can be regarded as a
Hamiltonian equation with respect to this energy.
The fourth conserved quantity is also linear combination of
\[
	\mathcal{K}_{\text{D},1}:=\mathcal{K}(\Lambda_{\text{D}},\ltrans{(1,0,0)})=- \Im \int_{\R}
	 \ol{u_1}\partial_x^3 {u_1} dx +
	\frac{3 \sigma_1}2 \Im\int_{\R} \ol{u_1}^2 \partial_x u_1^2dx
\]
and
\[
	\mathcal{K}_{\text{D},2}:=\mathcal{K}(\Lambda_{\text{D}},\ltrans{(0,0,1)})=- \Im \int_{\R}
	  \ol{u_2}\partial_x^3 {u_2} dx +
	\frac{3\sigma_2}2 \Im\int_{\R} \ol{u_2}^2 \partial_x u_2^2 dx.
\]
They are the fourth conserved quantities of the single cubic NLS equation for each component.
In particular, \eqref{E:WK} is true.

\subsection{Semi-decoupled system \eqref{E:SD}}

It is not known whether \eqref{E:SD} has a physical background. However, it shows an importance in the theoretical point of view. Indeed, it turns out that the matrix formulation of this system given in Theorem \ref{T:main3} is a remarkable example showing the failure of a Hamiltonian structure of the matrix-valued NLS equation \eqref{E:QRsys}.
The asymptotic behavior of small solutions for the cases $(\sigma_1,\sigma_2)=(1,0),(-1,0),(0,1)$
is studied in \cite{MSU2}. It is shown there that a type of resonance phenomenon occurs, and as a result, the decay of the second component is worse than that of the free Schr\"{o}dinger equation.
In particular, the logarithmic growth of $\|u_2\|_{L^2}$ is found.
See \cite{MSU1} for a similar study on the Klein-Gordon system.

Define
\[
	\Lambda_{\text{SD}}:=
	(2\sigma_1,0,0,0,0,0,
	2\sigma_2, 4\sigma_1, 2\sigma_1,0,0,0).
\]
The matrix-vector representation is
\[
	A(\Lambda_{\text{SD}})= \begin{bmatrix}
	0 & 0 & -\sigma_2\\
	0 & 0 & -\sigma_1\\
	0 & 0 & 0
	\end{bmatrix}, \quad V(\Lambda_{\text{SD}})= O.
\]
This system satisfies
\[
	 \ker A(\Lambda_{\text{SD}})=\Span \{\ltrans{(1,0,0)},\ltrans{(0,1,0)}\}.
\]
Further, since $B(\Lambda_{\text{SD}})= O$, one has
\[
	W(\Lambda_{\text{SD}})= \ker A(\Lambda_{\text{SD}})= \Span \{\ltrans{(1,0,0)},\ltrans{(0,1,0)}\}.
\]
In particular, we note that $\dim \ker A(\Lambda_{\text{SD}})=\dim W(\Lambda_{\text{SD}})=2$.
The energy fanctionals form a two dimensional linear space.

This reflects the fact that there are two structures in \eqref{E:SD}.
The first structure is that
the first equation of the system is a closed single equation.
The conserved quantities given by the choice
$\vec{a}=\ltrans{(1,0,0)}$ are related with this structure. 
Under the choice
$\vec{a}=\ltrans{(1,0,0)}$,
we have $(\eta_1,\eta_2,\eta_3,\eta_4,\eta_5,\eta_6)=(2\sigma_1,0,0,0,0,0)$.
Hence,
\[
	\mathcal{M}_{\text{SD},1}:=
	\mathcal{M} ( \ltrans{(1,0,0)} ) = \|u_1\|_{L^2}^2, \quad
	\mathcal{P}_{\text{SD},1}:=
	\mathcal{P} ( \ltrans{(1,0,0)} ) = \Im \int_\R \ol{u_1} \partial_x u_1 dx, 
\]
\[
	\mathcal{E}_{\text{SD},1}:= \mathcal{E} (\Lambda_{\text{SD}} , \ltrans{(1,0,0)} ) =
		\int_{\R} 
	|\partial_x {u_1}|^2  dx + \sigma_1 \int |u_1|^4 dx ,
\]
and
\[
	\mathcal{K}_{\text{SD},1}:= \mathcal{K} (\Lambda_{\text{SD}} , \ltrans{(1,0,0)} ) =
- \Im \int_{\R}
	 \ol{u_1}\partial_x^3 {u_1} dx +
	\frac{3 \sigma_1}2 \Im\int_{\R} \ol{u_1}^2 \partial_x u_1^2 dx.
\]
These conserved quantities are those given by the first equation of the system.

Note that the first structure is common to \eqref{E:P1}.
What is special about \eqref{E:SD} compared with these systems is that the existence of an alternative Hamiltonian structure.
The conserved quantities given by the choice
$\vec{a}=\ltrans{(0,1,0)}$ are related with this structure.
Under the choice
$\vec{a}=\ltrans{(0,1,0)}$, we have
$(\eta_1,\eta_2,\eta_3,\eta_4,\eta_5,\eta_6)=(2\sigma_2,2\sigma_1,0,0,0,0)$.
Hence, the first four quantities  are
\[
	\mathcal{M}_{\text{SD},2}:=
	\mathcal{M} ( \ltrans{(0,1,0)} ) = 2 \Re \int_\R \ol{u_1} u_2 dx, \quad
	\mathcal{P}_{\text{SD},2}:=
	\mathcal{P} ( \ltrans{(0,1,0)} ) = 2 \Im \int_\R \ol{u_1} \partial_x u_2 dx, 
\]
\[
	\mathcal{E}_{\text{SD},2}:= \mathcal{E} (\Lambda_{\text{SD}} , \ltrans{(0,1,0)} ) =
		2\Re \int_{\R} \ol{\partial_x u_1} \partial_x u_2  dx +  \int_\R (\sigma_2 |u_1|^4 +
		4\sigma_1 \Re (\ol{u_1}\ol{u_2}u_1^2) )dx ,
\]
and
\[
	\mathcal{K}_{\text{SD},2}:= \mathcal{K} (\Lambda_{\text{SD}} , \ltrans{(0,1,0)} ) =
- \Im \int_{\R}
	 (\ol{u_1}\partial_x^3 {u_2}+\ol{u_2}\partial_x^3 {u_1} ) dx +
	\frac{3 }2 \Im\int_{\R} (\sigma_2 \ol{u_1}^2 \partial_x u_1^2  + 4\sigma_1 \ol{u_1}\ol{u_2} \partial_x u_1^2) dx.
\]
Since $\ltrans{(0,1,0)} \in \mathcal{P}_-$, the system
\eqref{E:SD} is Hamiltonian with respect to $\mathcal{E}_{\text{SD},2}$ (see Theorem \ref{T:Hamiltonian}).
We note that the first equation of the system, which is a closed cubic NLS equation, is written as $$i \partial_t u_1 = \frac{\partial}{\partial \ol{u_2}}\mathcal{E}_{\text{SD},2}.$$
More generally,  for any $c\in \R$, \eqref{E:SD} is  Hamiltonian with respect to $\mathcal{E}_{\text{SD},2} + c \mathcal{E}_{\text{SD},1}$ since $\ltrans{(c,1,0)} \in \mathcal{P}_-$.
One sees that the possible energy types are $\mathcal{P}_0$ and $\mathcal{P}_-$ and that \eqref{E:WK} holds.

We remark that the conserved quantity \eqref{E:matrix3} of the matrix formulation of \eqref{E:SD} provided in Theorem \ref{T:main3} is not  $\mathcal{E}_{\text{SD},2}$ but $\mathcal{E}_{\text{SD},1}$.
It seems impossible to reconstruct the second equation of \eqref{E:SD} from $\mathcal{E}_{\text{SD},1}$, as this quantity does not contain any information about $u_2$.
However, the failure of the Hamiltonian structure is generally difficult to prove.
Thus, we summarize as follows:
\begin{theorem}\label{T:counter}
There exists a matrix-valued NLS equation \eqref{E:QRsys} such that the corresponding
third conserved quantity \eqref{E:matrix3} has a degenerate quadratic part.
\end{theorem}

Similarly, although the matrix formulation establishes the existence of infinitely many conserved quantities
\cite{tsuchida1998}, they are merely the conserved quantities of the single cubic NLS equation, as their quadratic part is given by $\tr Q \partial_x^k R$.
It remains unclear whether there exist fifth or higher-order conserved quantities with a non-degenerate quadratic part.

\subsection{Singly-hyperbolic system \eqref{E:SH}}

It is known that the system \eqref{E:SH} appears in connection with another integrable equation, the derivative NLS equation
\begin{equation}\label{E:DNLS}\tag{DNLS}
i \partial_t \psi + \partial_x^2 \psi = 2i\delta \partial_x(|\psi|^2 \psi),
\end{equation}
where $\delta \in { \pm 1 }$.
Hayashi \cite{H} pointed out that the pair
\begin{equation}\label{E:DNLStoSH}
	u_1 := - i \delta E^2 \psi, \quad u_2 := E \partial_x (E\psi),\quad E:= e^{-i\delta\int_{-\infty}^x |\psi(y)|^2 dy}
\end{equation}
solves \eqref{E:SH} (see also \cite{HO,Kundu}).
In this context, however, the integrability of \eqref{E:SH} itself was not addressed. We shall return to this relation in Remark \ref{R:DNLS} below.

On the other hand, the system \eqref{E:SH} can also be viewed as a generalization of the integrable nonlocal NLS equation
\[
	i \partial_t u(t,x) + \partial_x^2 u(t,x) = 2 \sigma u(t,x)^2 \ol{u(t,-x)},
\]
where $\sigma \in \{-1,1\}$. Indeed, in \cite{AM2013}, the equation is derived from \eqref{E:SH} by imposing the symmetry
\[
	u_2(t,x) \equiv \sigma u_1(t,-x).
\]
In this framework, the integrability of \eqref{E:SH} was established. Further, the Lax formulation of the nonlocal equation is obtained from that of \eqref{E:SH} via the above correspondence.
In fact, the Lax pair for \eqref{E:SH} given \cite{AM2013} is simpler than that in Theorem \ref{T:main3}: $Q=\begin{bmatrix} u_1 \end{bmatrix}$ and $R=\begin{bmatrix} \overline{u_2} \end{bmatrix}$.
This system admits admits the following explicit solution
\[
	u_1(t,x) = u_2(t,-x) = 2(\alpha+\beta)(e^{-4i\alpha^2 t} e^{2\alpha x} + e^{-4i\beta^2 t} e^{-2\beta x})^{-1},
\]
where $\alpha,\beta>0$ (see \cite{G2017}). This solution blows up at $t=\pm \frac{\pi}{4|\alpha^2-\beta^2|}$ if $\alpha\neq \beta$.
For the physical background of the nonlocal system and further developments, see \cite{AM2017} and references therein.
The asymptotic profile of (small) solutions of \eqref{E:SH} is conjectured in \cite{OU2019}.

Define
\[
	\Lambda_{\text{SH}}:=
	(0,0,2,0,0,0,0,0,0,0,2,0).
\]
One has 
\[
	A(\Lambda_{\text{SH}})= \begin{bmatrix}
	-2 & 0 & 0\\
	0 & 0 & 0\\
	0 & 0 & 2
	\end{bmatrix}, \quad V(\Lambda_{\text{SH}})= \begin{bmatrix}0 \\ 4 \\0 \end{bmatrix}.
\]
This system also satisfies
\[
	\ker A(\Lambda_{\text{SH}}) = \Span \{\ltrans{(0,1,0)}\}.
\]
Hence, the first two conserved quantities are
\[
	\mathcal{M}_{\text{SH}}:=
	\mathcal{M} ( \ltrans{(0,1,0)} ) = 2 \Re \int_\R \ol{u_1} u_2 dx, \quad
	\mathcal{P}_{\text{SH}}:=
	\mathcal{P} ( \ltrans{(0,1,0)} ) = 2 \Im \int_\R \ol{u_1} \partial_x u_2 dx, 
\]
Further, since 
\[
	B(\Lambda_{\text{SH}})= \begin{bmatrix}
	-8 & 0 & 0\\
	0 & 0 & 0\\
	0 & 0 & 8
	\end{bmatrix},
\]
one has
\[
	W(\Lambda_{\text{SH}})= \Span \{\ltrans{(0,1,0)}\}.
\]
Note that $\dim \ker A(\Lambda_{\text{SH}})=\dim W(\Lambda_{\text{SH}})=1$ and that the possible energy type is $\mathcal{P}_-$.
The solution to \eqref{E:etaeq} corresponding to the choice $\vec{a}=\ltrans{(0,1,0)}$ is $(\eta_1,\eta_2,\eta_3,\eta_4,\eta_5,\eta_6)=(0,0,0,2,0,0)$.
Hence,
the energy takes the form
\[
	\mathcal{E}_{\text{SH}}:=
	\mathcal{E} (\Lambda_{\text{SH}},\ltrans{(0,1,0)})
	= 2\Re \int_{\R} \ol{\partial_x u_1} \partial_x u_2  dx + 2 \Re \int_\R \ol{u_1}^2 u_2^2 dx.
\]
Further, \eqref{E:SH} is Hamiltonian with respect to this energy functional.
The fourth conserved quantity takes the form
\[
	\mathcal{K}_{\text{SH}}:=
	\mathcal{K} (\Lambda_{\text{SH}} , \ltrans{(0,1,0)} ) =
- \Im \int_{\R}
	 (\ol{u_1}\partial_x^3 {u_2}+\ol{u_2}\partial_x^3 {u_1} ) dx +
	\frac{3 }2 \Im\int_{\R} (\ol{u_1}^2 \partial_x u_2^2 + \ol{u_2}^2 \partial_x u_1^2) dx.
\]

The properties that $\dim W = 1$ and the possible energy type is $\mathcal{P}_-$ are common to \eqref{E:HM}.  
However, the hyperbolic-type Manakov system has more conserved mass: $\ker A(\Lambda_{\text{HM}}) = 3$, while $\ker A(\Lambda_{\text{SH}}) = 1$.  
As a result, the global existence of a solution to \eqref{E:SH} does not follow, at least not directly, from the conservation laws.  

\begin{remark}\label{R:DNLS}
We return to the relation with DNLS.  
The equation \eqref{E:DNLS} can be interpreted as a subclass of solutions to \eqref{E:SH} that satisfy
\begin{equation}\label{E:SHDNLS}
	u_2 = i \delta \partial_x u_1 - |u_1|^2 u_1
\end{equation}
(see \cite{HO}).  
The equation \eqref{E:DNLS} is an integrable system with infinitely many conservation laws, which are related to those of \eqref{E:SH}.  
In fact, the first four conserved quantities take the form
\begin{align*}
	\mathcal{M}_{\text{DNLS}} &:= \int_\R |\psi|^2 dx,&
	\mathcal{P}_{\text{DNLS}} &:= \int_\R (\Im( \overline{\psi} \partial_x \psi ) - \delta |\psi|^4)  dx,
\end{align*}
\[
	\mathcal{E}_{\text{DNLS}} := \int_\R (-\overline{\psi} \partial_x^2 \psi - 3\delta \Im (|\psi|^2 \overline{\psi} \partial_x  \psi) +2 |\psi|^6 )dx,
\]
and
\[
	\mathcal{K}_{\text{DNLS}} :=  \int_\R (- \Im  (\overline{\psi} \partial_x^3\psi) 
	-8 \delta |\psi|^2 |\psi_x|^2 - 2 \delta \Re( \overline{\psi}^2 \psi_x^2) + 10 \Im
	(|\psi|^4 \overline{\psi}\psi_x) - 5 \delta |\psi|^8 ) dx,
\]
and they are related with the conserved quantities of \eqref{E:SH}
through
\[
	\mathcal{P}_{\text{DNLS}}(\psi)
	= -\tfrac{\delta}2 \mathcal{M}_{\text{SH}} (-i\delta E^2\psi , E\partial_x (E\psi) ),
\]
\[
	\mathcal{E}_{\text{DNLS}}(\psi)
	= -\tfrac{\delta}2 \mathcal{P}_{\text{SH}} (-i\delta E^2\psi , E\partial_x (E\psi) ),
\]
and
\[
	\mathcal{K}_{\text{DNLS}}(\psi)
	= -\tfrac{\delta}2\mathcal{E}_{\text{SH}} (-i\delta E^2\psi , E\partial_x (E\psi) ),
\]
where $E$ is as in \eqref{E:DNLStoSH}.
Moreover,
\[
	\mathcal{M}_{\text{DNLS}} = \mathcal{M}(\ltrans(1,0,0))(-i\delta E^2\psi , E\partial_x (E\psi) ).
\]
Although the quantity $\mathcal{M}(\ltrans(1,0,0))(u_1,u_2)$
is not conserved for general solutions $(u_1,u_2)$ of \eqref{E:SH}, it is conserved for those solutions of \eqref{E:SH} that arise as the image of solutions to \eqref{E:DNLS} under \eqref{E:DNLStoSH}, namely, those satisfying \eqref{E:SHDNLS}.
\end{remark}

\subsection{Doubly-hyperbolic system \eqref{E:DH}}

The system is not included in the list of standard forms because, as mentioned above, it can be transformed into \eqref{E:SH} by a complex change of variables \eqref{E:DHtoSH}. Nevertheless, this formulation makes certain properties of \eqref{E:SH} that are not readily apparent in its original form more transparent. We therefore consider it here.
The physical background and interest of \eqref{E:DH} is discussed in \cite{zhang2007} (see also \cite{wang2013}).
The integrabiblity of the system and one- and two-soliton solutions are also studied there.
An ODE system related with \eqref{E:DH} is studied in \cite[Theorem 1.16]{MSU1}.

Define
\[
	\Lambda_{\text{DH}}:=
	(2,0,0, -4,-2,0, 0,4,2, 0,0,-2).
\]
One has 
\[
	A(\Lambda_{\text{DH}})= \begin{bmatrix}
	0 & 0 & 0\\
	-2 & 0 & -2\\
	0 & 0 & 0
	\end{bmatrix}, \quad V(\Lambda_{\text{DH}})= O.
\]
Further,
\[
	\{ \vec{a} \in \R^3 \ |\ \mathfrak{M}(\Lambda_{\text{DH}}, \vec{a}) \} = \Span \{\ltrans{(0,1,0)}, \ltrans{(1,0,-1)}\}.
\]
Further, since $B(\Lambda_{\text{DH}})= O$,
one has
\[
	W(\Lambda_{\text{DH}})= \Span \{\ltrans{(0,1,0)}, \ltrans{(1,0,-1)}\}.
\]
In particular, we have $\dim W(\Lambda_{\text{DH}})=2$.
One can see that the possible energy type is $\mathcal{P}_-$, which distinguishes it from \eqref{E:D} and \eqref{E:SD}.

The system also have two distinct structures.
Unlike \eqref{E:SD}, the 
both are Hamiltonian structure with respect to 
different hyperbolic-type energy functionals.
The first one is related with the choice $\vec{a}=\ltrans{(1,0,-1)}$.
With this choice, one has $(\eta_1,\eta_2,\eta_3,\eta_4,\eta_5,\eta_6)=(2,0,-2,-2,0,2)$. Hence, the first four quantities are
\[
	\mathcal{M}_{\text{DH},1}:=
	\mathcal{M} ( \ltrans{(1,0,-1)} ) = \|u_1\|_{L^2}^2 - \|u_2\|_{L^2}^2, \quad
	\mathcal{P}_{\text{DH},1}:=
	\mathcal{P} ( \ltrans{(1,0,-1)} ) = \Im \int_\R (\ol{u_1} \partial_x u_1- \ol{u_2} \partial_x u_2) dx, 
\]
\[
	\mathcal{E}_{\text{DH},1}:=
	\mathcal{E} (\Lambda_{\text{DH}},\ltrans{(1,0,-1)}) =  \int_{\R} (|\partial_x u_1|^2-| \partial_x u_2|^2)  dx +  \Re \int_\R  (|u_1^2 - u_2^2 |^2-4|u_1|^2|u_2|^2 )dx,
\]
and
\begin{align*}
	\mathcal{K}_{\text{DH},1}:=\mathcal{K}(\Lambda_{\text{DH}},\ltrans{(1,0,-1)})&=- \Im \int_{\R}
	 (\ol{u_1}\partial_x^3 {u_1} - \ol{u_2}\partial_x^3 {u_2}) dx\\
	 &\quad +
	\frac{3}2 \Im\int_{\R} ((\ol{u_1}^2-\ol{u_2}^2) \partial_x (u_1^2-u_2^2)- 2\ol{u_1u_2} \partial_x (u_1u_2) ) dx.
\end{align*}
By means of Theorem \ref{T:Hamiltonian}, \eqref{E:DH} is  Hamiltonian with respect to $\mathcal{E}_{\text{DH},1}$. 
This structure is pointed out in \cite{zhang2007}.
This series of quantities corresponds to those for \eqref{E:SH} via \eqref{E:DHtoSH}.

The characteristic property of this system is that there is another Hamiltonian structure.
The second structure is related with the choice $\vec{a}=\ltrans{(0,1,0)}$.
With this choice, the solution of \eqref{E:etaeq} becomes $(\eta_1,\eta_2,\eta_3,\eta_4,\eta_5,\eta_6)=(0,2,0,0,-2,0)$.
Furthermore, \eqref{E:Kcond} is satisfied.
Hence, the first four quantities are
\[
	\mathcal{M}_{\text{DH},2}:=
	\mathcal{M} ( \ltrans{(0,1,0)} ) = 2 \Re \int_\R \ol{u_1} u_2 dx, \quad
	\mathcal{P}_{\text{DH},2}:=
	\mathcal{P} ( \ltrans{(0,1,0)} ) = 2 \Im \int_\R \ol{u_1} \partial_x u_2 dx, 
\]
\[
	\mathcal{E}_{\text{DH},2}:=
	\mathcal{E} (\Lambda_{\text{DH}},\ltrans{(0,1,0)}) = 2\Re \int_{\R} \ol{\partial_x u_1} \partial_x u_2  dx + 4 \Re \int_\R  \ol{u_1}\ol{u_2}(u_1^2 - u_2^2   )dx,
\]
and
\[
	\mathcal{K}_{\text{DH},2}:= \mathcal{K} (\Lambda_{\text{DH}} , \ltrans{(0,1,0)} ) =
- \Im \int_{\R}
	 (\ol{u_1}\partial_x^3 {u_2}+\ol{u_2}\partial_x^3 {u_1} ) dx +
	6 \Im\int_{\R}  \ol{u_1}\ol{u_2}\partial_x (u_1^2- u_2^2) dx.
\]
We emphasize that
\eqref{E:DH} is also Hamiltonian with respect to $\mathcal{E}_{\text{DH},2}$.
Rigorously speaking, it is more accurate to describe \eqref{E:DH} as having a ``two-dimensional'' Hamiltonian structure.
In fact, the system is Hamiltonian with respect to any nonzero
energy functional corresponding to $\vec{a} \in W(\Lambda_{\text{DH}})$.
It appears that this structure has not been previously recognized.

To the best of our knowledge, the matrix formulation that yields the third conserved quantity $c_1 \mathcal{E}_{\text{SD},1} + c_2 \mathcal{E}_{\text{SD},2}$, where $c_2 \neq 0$, is not known. Consequently, as in the case of \eqref{E:SD}, it remains unclear whether there exist fifth or higher-order conserved quantities whose quadratic part differs from $\| \partial_x^{k/2} u_1 \|_{L^2}^2 - \| \partial_x^{k/2} u_2 \|_{L^2}^2$.


Under the change of variables \eqref{E:DHtoSH}, the above two families of conserved quantities correspond to those for conserved quantities for \eqref{E:SH}.
Further, the latter ones take different forms from those considered in this paper.
More precisely, the conservation of $\mathcal{M}_{\text{DH},2}$ yields the conservation of
\[
	\widetilde{\mathcal{M}}_{\text{SH}}:=- \Im \int \overline{u_1}u_2 \, dx
\]
for solutions $(u_1,u_2)$ to \eqref{E:SH}.
Note that this conservation law can also be seen from the conservation of $\int QR \, dx$ when the equation is written in matrix form.

Similarly, the conservation of $\mathcal{P}_{\text{DH},2}$, $\mathcal{E}_{\text{DH},2}$, and $\mathcal{K}_{\text{DH},2}$ yields, respectively, the conservation of
\[
	\widetilde{\mathcal{P}}_{\text{SH}}:= \Re \int \overline{u_1}\partial_x u_2 \, dx,
\]
\[
	\widetilde{\mathcal{E}}_{\text{SH}}:= -\Im \int \overline{\partial_x u_1} \partial_x u_2 \, dx
	- \Im \int \overline{u_1}^2 u_2^2 \, dx,
\]
and
\[
	\widetilde{\mathcal{K}}_{\text{SH}}:= -\frac12 \Re \int (\overline{u_1} \partial_x^3 u_2 -\overline{u_2} \partial_x^3 u_1) \, dx
	+ \frac34 \Re \int (\overline{u_1}^2 \partial_x u_2^2 - \overline{u_2}^2 \partial_x u_1^2  ) \, dx
\]
for solutions $(u_1,u_2)$ to \eqref{E:SH}.
These quantities do not appear among the usual trace-type conserved quantities such as \eqref{E:matrix4} and \eqref{E:matrix3} associated with the matrix formulation of \eqref{E:SH} given in Theorem \ref{T:main3}.
In particular, since \eqref{E:DH} is a Hamiltonian system with Hamiltonian $\mathcal{E}_{\text{DH},2}$, the corresponding conservation law implies that \eqref{E:SH} is a Hamiltonian system with the third conserved quantity $\widetilde{\mathcal{E}}_{\text{SH}}$ as its Hamiltonian.

\section{Review on criteria for the first three conservation laws}\label{S:review}

In this section, we review the proofs for Theorems \ref{T:Mcond} and \ref{T:PEcond}.
These have already been discussed in \cite{MSU2}.
There are three reasons for presenting them again here.
The first is simply for completeness.
The second is to reinforce the discussion on necessity, which was omitted there.
The third is that the explicit form of \eqref{E:Eform} for the energy representation was not provided.
In the sequel, $\dot{u}$ will denote the time derivative of a function $u$.

\subsection{Conservation of mass}

Let us begin with the mass conservation law.
We introduce one identity.
The matrix $A$ is introduced in \cite{MSU2} via this identity.
\begin{lemma}
Let $\Lambda \in \R^{12}$ and let $(F_1,F_2)$ be as in \eqref{E:Fj}.
It holds for any $\vec{a} \in \R^3$ and $(u_1,u_2) \in \C^2$
that
\begin{equation}\label{E:Aidentity}
	\Im \(\begin{bmatrix}
	\ol{u_1} & \ol{u_2}
	\end{bmatrix}
	\begin{bmatrix}
	a_1 & a_2 \\ a_2 & a_3
	\end{bmatrix}
	\begin{bmatrix}
	F_1(u_1,u_2) \\ 
	F_2(u_1,u_2)
	\end{bmatrix}
	\)
	= \Im (\overline{u_1}u_2)
	 \(\begin{bmatrix}
	\ol{u_1} & \ol{u_2}
	\end{bmatrix}
	\begin{bmatrix}
	(A \vec{a})_1 & (A \vec{a})_2 \\ (A \vec{a})_2 & (A \vec{a})_3
	\end{bmatrix}
	\begin{bmatrix}
	u_1 \\ 
	u_2
	\end{bmatrix}\),
\end{equation}
where $(A \vec{a})_j$ is the $j$-th component of ${A} \vec{a}$.
\end{lemma}
\begin{proof}
Due to direct computation.
\end{proof}

We are ready to prove Theorem \ref{T:Mcond}.
\begin{proof}[Proof of Theorem \ref{T:Mcond}]
Let ${\bf u}(t) = (u_1,u_2) \in C^\infty(I;(H^\infty)^2)$ be a solution to \eqref{E:sys} with the parameter $\Lambda \in \R^{12}$.
For a vector $\vec{a}= \ltrans{(a_1,a_2,a_3)} \in \R^3$,
one sees from integration by parts and \eqref{E:Aidentity} that
\begin{equation}\label{E:Mcondpf1}
\begin{aligned}
	\frac{d}{dt} \mathcal{M} (\vec{a})({\bf u}(t))
	&= \int_\R 2\Re \(
	\begin{bmatrix}
	\ol{u_1} & \ol{u_2}
	\end{bmatrix}
	\begin{bmatrix}
	a_1 & a_2 \\ a_2 & a_3
	\end{bmatrix}
	\begin{bmatrix}
	\dot{u_1} \\ 
	\dot{u_2}
	\end{bmatrix}\)
	dx \\
	&=\int_\R 2\Im (\overline{u_1}u_2)
	 \(\begin{bmatrix}
	\ol{u_1} & \ol{u_2}
	\end{bmatrix}
	\begin{bmatrix}
	({A} \vec{a})_1 & ({A} \vec{a})_2 \\ ({A} \vec{a})_2 & ({A} \vec{a})_3
	\end{bmatrix}
	\begin{bmatrix}
	u_1 \\ 
	u_2
	\end{bmatrix}\)dx
\end{aligned}
\end{equation}
for any $t\in I$.
It is obvious that
if 
\eqref{E:Mcond} holds
then the right $\mathcal{M}(\vec{a})({\bf u}(t))$ is constant.

To prove the necessity of \eqref{E:Mcond},
suppose that $\mathcal{M}(\vec{a})({\bf u}(t))$ is independent of $t$ for any solution 
${\bf u}(t) = (u_1,u_2) \in C^\infty(I;(H^\infty)^2)$.
For $r>0$ and $\theta \in \R/2\pi \Z$, we let ${\bf u}_{r,\theta} (t)$ be a solution such that ${\bf u}_{r,\theta} (0)
= (e^{-x^2}, r e^{i\theta} e^{-x^2})\in (H^\infty)^2$.
Then, since $\mathcal{M}(\vec{a})({\bf u}_{r,\theta}(t))$ is constant around $t=0$, one sees from \eqref{E:Mcondpf1} that
\[
	0 = \left.\frac{d}{dt} \mathcal{M}(\vec{a})({\bf u}_{r,\theta})\right|_{t=0}
	= 2 r \sin \theta (({A} \vec{a})_1 + 2r \cos \theta ({A} \vec{a})_2 + r^2 ({A} \vec{a})_3) \int_\R e^{-4x^2} dx.
\]
Since $r>0$ and $\theta \in \R/2\pi \Z$ are arbitrary, we need
$({A} \vec{a})_1=({A} \vec{a})_2=({A} \vec{a})_3=0$, i.e., $A\vec{a}=0$.
\end{proof}
\subsection{Conservation of momentum and energy}

Let us proceed to the proof of Theorem \ref{T:PEcond}.
\begin{lemma}\label{L:PE}
The equation \eqref{E:etaeq} has a solution $(\eta_1,\eta_2,\eta_3,\eta_4,\eta_5,\eta_6)\in \R^{6}$ if and only if $\vec{a}\in W$.
If the condition is satisfied then, for any $(u_1,u_2)\in C^\infty (\R; (H^\infty)^2)$, one has
\begin{equation}\label{E:PElem1}
\begin{aligned}
	2\Re \int_\R
	\begin{bmatrix}
	\ol{\partial u_1} & \ol{\partial u_2}
	\end{bmatrix}
	\begin{bmatrix}
	a_1 & a_2 \\ a_2 & a_3
	\end{bmatrix}
	\begin{bmatrix}
	F_1(u_1,u_2) \\ F_2(u_1,u_2)
	\end{bmatrix}
	dx
	={}& \eta_1 \int_\R \partial (\tfrac12 |u_1|^4) dx +
	2\eta_2 \int_\R \partial \Re (u_1^2 \ol{u_1} \ol{u_2})dx \\
	&+2\eta_3 \int_\R \partial (|u_1|^2|u_2|^2)dx + \eta_4 \int_\R \partial (\Re (\ol{u_1}^2 u_2^2))dx \\
	&+ 2\eta_5 \int_\R \partial \Re (u_2^2 \ol{u_2} \ol{u_1})dx
	+ \eta_6\int_\R \partial (\tfrac12 |u_2|^4) dx,
\end{aligned}
\end{equation}
where $\partial$ is $\partial_t$ or $\partial_x$.
\end{lemma}
\begin{proof}
The solvability of \eqref{E:etaeq} is the validity of the following four:
\begin{subequations}\label{E:PEpf1}
\begin{equation}\label{E:PEpf11}
	a_1\lambda_2 +a_2 \lambda_8 =2( a_2\lambda_1 + a_3\lambda_7) = 2(a_1\lambda_3 +a_2 \lambda_9) (=2\eta_2),
\end{equation}
\begin{equation}\label{E:PEpf12}
	a_1 \lambda_4 + a_2 \lambda_{10} = a_2\lambda_2 +a_3 \lambda_8(=2\eta_3),
\end{equation}
\begin{equation}\label{E:PEpf13}
	a_1 \lambda_5 + a_2 \lambda_{11} = a_2\lambda_3 +a_3 \lambda_9(=\eta_4),
\end{equation}
and
\begin{equation}\label{E:PEpf14}
	a_2\lambda_4 + a_3\lambda_{10}  = 2(a_2\lambda_5 + a_3 \lambda_{11} ) = 2(a_1 \lambda_6 + a_2 \lambda_{12}) (=2\eta_5).
\end{equation}
\end{subequations}
These conditions are summarized in a matrix form as follows:
\[
	\begin{bmatrix}
	\lambda_2 - 2\lambda_3 &
	\lambda_8 - 2\lambda_9 & 0 \\
	-\lambda_3 & \lambda_1 - \lambda_9 & \lambda_7 \\
	\lambda_4 & - \lambda_2 + \lambda_{10} & -\lambda_8 \\
	\lambda_5 & - \lambda_3 + \lambda_{11} & -\lambda_9 \\
0&\lambda_4-2\lambda_5&\lambda_{10}-2\lambda_{11}\\
- \lambda_6 & \lambda_5-\lambda_{12} & \lambda_{11}
	\end{bmatrix}
	\begin{bmatrix}
	a_1 \\ a_2 \\ a_2
	\end{bmatrix}
	=0.
\]
By the matrix reduction, one has
\[
	\begin{bmatrix}
	\lambda_2 - 2\lambda_3 &
	\lambda_8 - 2\lambda_9 & 0 \\
	-\lambda_3 & \lambda_1 - \lambda_9 & \lambda_7 \\
	\lambda_4 & - \lambda_2 + \lambda_{10} & -\lambda_8 \\
	\lambda_5 & - \lambda_3 + \lambda_{11} & -\lambda_9 \\
0&\lambda_4-2\lambda_5&\lambda_{10}-2\lambda_{11}\\
- \lambda_6 & \lambda_5-\lambda_{12} & \lambda_{11}
	\end{bmatrix}
	\to
	\begin{bmatrix}
	A\\B
	\end{bmatrix}
\]
and hence
the condition is nothing but $\vec{a} \in W$.

Let us proceed to the latter half. Suppose that $\vec{a} \in W$.
By definition \eqref{E:Fj}, the left hand side of \eqref{E:PElem1} is equal to
\[
	\Re \int_\R
	\begin{bmatrix}
	\ol{\partial u_1} & \ol{\partial u_2}
	\end{bmatrix}
	\begin{bmatrix}
	a_1 & a_2 \\ a_2 & a_3
	\end{bmatrix}
	\begin{bmatrix}
\lambda_1 & \lambda_2 &
\lambda_3 & \lambda_4 &\lambda_5 & \lambda_6 \\
\lambda_7 & \lambda_8 &
\lambda_9 & \lambda_{10} &\lambda_{11} & \lambda_{12} \\
\end{bmatrix}
{\bf F}({\bf u})
	dx,
\]
where
\[
	{\bf F}({\bf u})= \ltrans{\begin{bmatrix}
	|u_1|^2 u_1 & |u_1|^2 u_2 & u_1^2 \ol{u_2} & |u_2|^2 u_1 & u_2^2\ol{u_1} & |u_2|^2 u_2
	\end{bmatrix}}.
\]
By utilizing \eqref{E:etaeq}, we obtain the desired result.
\end{proof}

\begin{proof}[Proof of Theorem \ref{T:PEcond}]
The equivalence between the third and the fourth assertions is proved in the previous lemma.
We split the rest of the proof into two steps.
Let ${\bf u}(t) = (u_1,u_2) \in C^\infty(I;(H^\infty)^2)$ be a solution to \eqref{E:sys} with the parameter $\Lambda \in \R^{12}$.
\smallskip

\noindent
{\bf Step 1}.
We prove the equivalence between $\mathfrak{P}(\Lambda,\vec{a})$
and $\vec{a} \in W$.
For a vector $\vec{a}= \ltrans{(a_1,a_2,a_3)} \in \R^3$, by integration parts, one has
\begin{align*}
	\frac{d}{dt} \mathcal{P} (\vec{a})({\bf u}(t))
	=& -2\Im \int_\R
	\begin{bmatrix}
	\ol{\partial_x u_1} & \ol{\partial_x u_2}
	\end{bmatrix}
	\begin{bmatrix}
	a_1 & a_2 \\ a_2 & a_3
	\end{bmatrix}
	\begin{bmatrix}
	\dot{u_1} \\ \dot{u_2}
	\end{bmatrix}
	dx\\
	=&2\Re \int_\R
	\begin{bmatrix}
	\ol{\partial_x u_1} & \ol{\partial_x u_2}
	\end{bmatrix}
	\begin{bmatrix}
	a_1 & a_2 \\ a_2 & a_3
	\end{bmatrix}
	\begin{bmatrix}
	F_1(u_1,u_2) \\ F_2(u_1,u_2)
	\end{bmatrix}
	dx.
\end{align*}

Suppose that $\vec{a} \in W$.
Then, by means of \eqref{E:PElem1},
one obtains $\frac{d}{dt} \mathcal{P} (\vec{a})({\bf u}(t))=0$ for all $t\in I$.
Hence, $\mathfrak{P}(\Lambda,\vec{a})$ holds.

On the other hand, suppose $\mathfrak{P}(\Lambda,\vec{a})$ holds. 
Pick $(\phi_1,\phi_2) \in (H^\infty)^2$
and, for $z\in \C$, let ${\bf u}_{z}(t)$ be solution to \eqref{E:sys} such that ${\bf u}_{z}(0)=(\phi_1,z \phi_2)$.
Then, by applying integration by parts if necessary, we see that
\begin{align*}
	0=\left.\frac{d}{dt} \mathcal{P} (\vec{a})({\bf u}_z)\right|_{t=0}
	={}& \Re \overline{z} \int_\R (\zeta_1 (\partial_x \phi_1^2) \ol{\phi_1} \ol{\phi_2} + \zeta_2 \phi_1^2 \ol{\partial_x \phi_1} \ol{\phi_2} )dx \\
	&+\zeta_3 |z|^2 \int_\R  |\phi_1|^2 \partial_x |\phi_2|^2dx + 
	\zeta_4 \Re {z}^2 \int_\R ( \overline{\phi_1}^2 \partial_x \phi_2^2)dx \\
	&+ \Re |z|^2z \int_\R (\zeta_5 (\partial_x \phi_2^2) \ol{\phi_2} \ol{\phi_1} + \zeta_6 \phi_2^2 \ol{\partial_x \phi_2} \ol{\phi_1} )dx,
\end{align*}
where $\zeta_1,\dots,\zeta_6 \in \R$
are given by $\vec{a}$ and $\Lambda$.
Note that $(\zeta_1,\zeta_2)=(0,0)$
if and only if \eqref{E:PEpf11} holds.
Similarly, $\zeta_3=0$, $\zeta_4=0$, and $(\zeta_5,\zeta_6)=(0,0)$
are equivalent to \eqref{E:PEpf12},
\eqref{E:PEpf13}, and \eqref{E:PEpf14}, respectively.
Since $z \in \C$ is arbitrary, we need
\begin{align*}
	\int_\R (\zeta_1 (\partial_x \phi_1^2) \ol{\phi_1} \ol{\phi_2} + \zeta_2 \phi_1^2 \ol{\partial_x \phi_1} \ol{\phi_2} )dx&=0, &
	\zeta_3  \int_\R  |\phi_1|^2 \partial_x |\phi_2|^2dx&=0, \\
	\zeta_4 \int_\R ( \overline{\phi_1}^2 \partial_x \phi_2^2)dx &=0, &
	\int_\R (\zeta_5 (\partial_x \phi_2^2) \ol{\phi_2} \ol{\phi_1} + \zeta_6 \phi_2^2 \ol{\partial_x \phi_2} \ol{\phi_1} )dx&=0.
\end{align*}
By choosing $(\phi_1,\phi_2)=(e^{-x^2}, (1+x)e^{-x^2})$, we see that $\zeta_3=\zeta_4=0$.
Further, the choice
$(\phi_1,\phi_2)=(e^{(-1+i)x^2},xe^{(-1+i)x^2})$
gives us
$2(-1+i)\zeta_1+(-1-i)\zeta_2=0$.
Since $\zeta_1$ and $\zeta_2$ are real, we have $\zeta_1=\zeta_2=0$.
A similar argument shows $\zeta_5=\zeta_6=0$.
Hence, \eqref{E:PEpf1} holds, i.e.,
$\vec{a} \in W$.
\smallskip

\noindent
{\bf Step 2}.
We prove the equivalence between $\mathfrak{E}(\Lambda,\vec{a})$
and $\vec{a} \in W$.
For a vector $\vec{a}= \ltrans{(a_1,a_2,a_3)} \in \R^3$, by integration parts, one has
\begin{align*}
	\frac{d}{dt} 
	\(-
	\int_{\R}
	\begin{bmatrix}
	\ol{u_1} & \ol{u_2}
	\end{bmatrix}
	\begin{bmatrix}
	a_1 & a_2 \\ a_2 & a_3
	\end{bmatrix}
	\begin{bmatrix}
	\partial_x^2 u_1 \\ \partial_x^2 u_2 
	\end{bmatrix}
	dx\)
	=&- 2\Re \int_\R
	\begin{bmatrix}
	\ol{ \dot{u_1}} & \ol{ \dot{u_2}}
	\end{bmatrix}
	\begin{bmatrix}
	a_1 & a_2 \\ a_2 & a_3
	\end{bmatrix}
	\begin{bmatrix}
	\partial_x^2 {u_1} \\ \partial_x^2 {u_2}
	\end{bmatrix}
	dx\\
	=&-2\Re \int_\R
	\begin{bmatrix}
	\ol{\dot{u_1}} & \ol{\dot{u_2}}
	\end{bmatrix}
	\begin{bmatrix}
	a_1 & a_2 \\ a_2 & a_3
	\end{bmatrix}
	\begin{bmatrix}
	F_1(u_1,u_2) \\ F_2(u_1,u_2)
	\end{bmatrix}
	dx.
\end{align*}

Suppose that $\vec{a} \in W$.
Then, one sees from Lemma \ref{E:PElem1} with $\partial=\partial_t$ that
\[
	-2\Re \int_\R
	\begin{bmatrix}
	\ol{\dot{u_1}} & \ol{\dot{u_2}}
	\end{bmatrix}
	\begin{bmatrix}
	a_1 & a_2 \\ a_2 & a_3
	\end{bmatrix}
	\begin{bmatrix}
	F_1(u_1,u_2) \\ F_2(u_1,u_2)
	\end{bmatrix}
	dx
	=-
	\frac{d}{dt} 
	\sum_{j=1}^6 \eta_j \mathcal{V}_j(t),
\]
where $\mathcal{V}_j$ is the same as \eqref{E:Eform}.
This shows that $\mathcal{E}(\Lambda, {\bf e})$ of the form \eqref{E:Eform}
is conserved and hence that
$\mathfrak{E}(\Lambda,\vec{a})$ holds.

Next suppose that $\mathfrak{E}(\Lambda,\vec{a})$ holds.
There exists ${\bf e}=(e_1,\dots,e_6) \in \R^{6}$ such that $\mathcal{E}(\vec{a},{\bf e})$ is conserved quantity for all solution. 
One sees from the identity
\[
	\frac{d}{dt}
	\sum_{j=1}^6 e_j \mathcal{V}_j({\bf u})= 2 \Re \int_\R
	\begin{bmatrix}
	\ol{ \dot{u_1}} & \ol{ \dot{u_2}}
	\end{bmatrix}
	\begin{bmatrix}
e_1 & 2e_2 &
e_2 & 2e_3 &e_4 & e_5 \\
e_2 & 2e_3 &
e_4 & 2e_5 &e_5 & e_6 \\
\end{bmatrix}
	{\bf F}({\bf u}) dx
\]
and the equation \eqref{E:sys} that
\begin{align*}
	0=\frac{d}{dt} 
	\mathcal{E}(\vec{a},{\bf e})({\bf u})
	={}& 2\Re \int_\R
	\begin{bmatrix}
	\ol{ \dot{u_1}} & \ol{ \dot{u_2}}
	\end{bmatrix}
	\tilde{E}
	{\bf F}({\bf u})
	dx\\
	={}& -2\Im \int_\R
	\begin{bmatrix}
	\ol{ \partial_x^2 u_1} & \ol{\partial_x^2 u_2}
	\end{bmatrix}
	\tilde{E}
	{\bf F}({\bf u})
	dx +
	2\Im \int_\R
	\begin{bmatrix}
	\ol{ F_1}({\bf u}) & \ol{F_2({\bf u})}
	\end{bmatrix}
	\tilde{E}
	{\bf F}({\bf u})
	dx 
\end{align*}
holds for all solutions,
where
\[
	\tilde{E}= \begin{bmatrix}
e_1 & 2e_2 &
e_2 & 2e_3 &e_4 & e_5 \\
e_2 & 2e_3 &
e_4 & 2e_5 &e_5 & e_6 \\
\end{bmatrix}
-
\begin{bmatrix}
	a_1 & a_2 \\ a_2 & a_3
	\end{bmatrix}
	\begin{bmatrix}
\lambda_1 & \lambda_2 &
\lambda_3 & \lambda_4 &\lambda_5 & \lambda_6 \\
\lambda_7 & \lambda_8 &
\lambda_9 & \lambda_{10} &\lambda_{11} & \lambda_{12} \\
\end{bmatrix}
\]
and 
\[
	{\bf F}({\bf u})= \ltrans{\begin{bmatrix}
	|u_1|^2 u_1 & |u_1|^2 u_2 & u_1^2 \ol{u_2} & |u_2|^2 u_1 & u_2^2\ol{u_1} & |u_2|^2 u_2
	\end{bmatrix}}.
\]
We now claim $\tilde{E}=O$.
If this claim is established then it implies that \eqref{E:etaeq} has a solution, and hence $\vec{a}\in W$ as desired.
We further see that $\mathcal{E}(\Lambda.\vec{a})$
given in
\eqref{E:Eform} is the unique choice of $\mathcal{E}(\vec{a},{\bf e})$ under the assumption that $\mathfrak{E}(\Lambda,\vec{a})$ holds.

Let us prove the claim.
Pick $(\phi_1,\phi_2) \in (H^\infty)^2$
and, for $\eps>0$, let ${\bf u}_{\eps}(t)$ be solution to \eqref{E:sys} such that ${\bf u}_{\eps}(0)=\eps(\phi_1,\phi_2)$.
Then,
\begin{align*}
	0&= \left. \frac{d}{dt} 
	\mathcal{E}(\vec{a},{\bf e})({\bf u}_\eps)\right|_{t=0}\\
	&= -2\eps^4 \Im \int_\R
	\begin{bmatrix}
	\ol{ \partial_x^2 \phi_1} & \ol{\partial_x^2 \phi_2}
	\end{bmatrix}
	\tilde{E}
	{\bf F}(\phi_1,\phi_2)
	dx + 2\eps^6
	\Im \int_\R
	\begin{bmatrix}
	\ol{ F_1(\phi_1,\phi_2)} & \ol{F_2(\phi_1,\phi_2)}
	\end{bmatrix}
	\tilde{E}
	{\bf F}(\phi_1,\phi_2)
	dx 
\end{align*}
for any $\eps>0$. Hence, we have
\[
	\Im \int_\R
	\begin{bmatrix}
	\ol{ \partial_x^2 \phi_1} & \ol{\partial_x^2 \phi_2}
	\end{bmatrix}
	\tilde{E}
	{\bf F}(\phi_1,\phi_2)
	dx=0
\]
for any $(\phi_1,\phi_2) \in (H^\infty)^2$.
Let $\tilde{e}_{ij}$ be the $(i,j)$-component of $\tilde{E}$.
Replacing $\phi_2$ with $\eps \phi_2$ and splitting the resulting identity with respect to the order of $\eps$, we obtain
\begin{subequations}\label{E:PEpf2}
\begin{equation}\label{E:PEpf21}
	\tilde{e}_{11} \Im \int_\R \ol{\partial_x^2 \phi_1} |\phi_1|^2 \phi_1 dx = 0,
\end{equation}
\begin{equation}\label{E:PEpf22}
	\Im \int_\R
	(
	\tilde{e}_{12} \ol{\partial_x^2 \phi_1} |\phi_1|^2 \phi_2
	+\tilde{e}_{13} \ol{\partial_x^2 \phi_1} \phi_1^2 \ol{\phi_2}
	+\tilde{e}_{21} \ol{\partial_x^2 \phi_2} |\phi_1|^2 \phi_1
	) dx=0,
\end{equation}
\begin{equation}\label{E:PEpf23}
	\Im \int_\R
	(
	\tilde{e}_{14} \ol{\partial_x^2 \phi_1} |\phi_2|^2 \phi_1
	+\tilde{e}_{15} \ol{\partial_x^2 \phi_1} \phi_2^2 \ol{\phi_1}
	+\tilde{e}_{22} \ol{\partial_x^2 \phi_2} |\phi_1|^2 \phi_2
	+\tilde{e}_{23}\ol{\partial_x^2 \phi_2} \phi_1^2 \ol{\phi_2}) dx=0,
\end{equation}
\begin{equation}\label{E:PEpf24}
	\Im \int_\R
	(
	\tilde{e}_{16} \ol{\partial_x^2 \phi_1} |\phi_2|^2 \phi_2
	+\tilde{e}_{24} \ol{\partial_x^2 \phi_2} |\phi_2|^2 \phi_1
	+\tilde{e}_{25} \ol{\partial_x^2 \phi_2} \phi_2^2 \ol{\phi_1}
	) dx=0,
\end{equation}
and
\begin{equation}\label{E:PEpf25}
	\tilde{e}_{26} \Im \int_\R \ol{\partial_x^2 \phi_2} |\phi_2|^2 \phi_2 dx = 0.
\end{equation}
\end{subequations}
Substitute $(\phi_1,\phi_2)=(e^{(-1+i)x^2},e^{(-1+i)x^2})$
into \eqref{E:PEpf21} and \eqref{E:PEpf25} to obtain $\tilde{e}_{11}=\tilde{e}_{26}=0$.
We next substitute $(\phi_1, \phi_2) = (1, ie^{-x^2})$ into \eqref{E:PEpf22} to obtain $\tilde{e}_{21} = 0$. Note that $1 \notin H^\infty$. However, by letting, for example, $\phi_1 = e^{-\eps x^2} \in H^\infty$ with $\eps > 0$ and taking the limit $\eps \to 0+$ of the corresponding integral, this substitution can be performed.
Then, letting $(\phi_1,\phi_2)
=(e^{(-1+i\theta) x^2},e^{(-1+2i\theta)x^2})$ with $\theta\in \R$ in \eqref{E:PEpf22}, one sees that $\tilde{e}_{12}=\tilde{e}_{13}=0$.
By symmetry, we obtain $\tilde{e}_{16}=\tilde{e}_{24}=\tilde{e}_{25}=0$ from \eqref{E:PEpf24}.
We next put $(\phi_1,\phi_2)=(1,i^{1/2}e^{-x^2}),(i^{1/2}e^{-x^2},1)$ to \eqref{E:PEpf23} with a help of approximation. Then, we see that $\tilde{e}_{15}=\tilde{e}_{23}=0$.
Finally, we substitute $(\phi_1,\phi_2)=(x,e^{(-1+i)x^2}),(e^{(-1+i)x^2},x)$ and obtain $\tilde{e}_{22}=\tilde{e}_{14}=0$.
Thus, we conclude that $\tilde{E}=O$ as desired.
\end{proof}

\subsection{Hamiltonian structure}

In this section, we prove Theorem \ref{T:Hamiltonian}.

\begin{proof}[Proof of Theorem \ref{T:Hamiltonian}]
Let $\Lambda \in \R^{12}$ and $\vec{a}\in \R^3$.
Suppose that $\mathfrak{E}(\Lambda, \vec{a})$ holds for $\vec{a} \in \mathcal{P}_+ \cup \mathcal{P}_-$.
One has
\[
	\frac{\partial}{\partial \ol{u_1}}
	\mathcal{E}(\Lambda,\vec{a})
	= -\begin{bmatrix}a_1 & a_2
	\end{bmatrix}
	\begin{bmatrix}
	\partial_x^2 u_1 \\ \partial_x^2 u_2
	\end{bmatrix}
	+ \begin{bmatrix}
	\eta_1 & 2\eta_2 & \eta_2 & 2\eta_3 & \eta_4 & \eta_5
	\end{bmatrix} {\bf F}(u_1,u_2)
\]
and
\[
\frac{\partial}{\partial \ol{u_2}}
	\mathcal{E}(\Lambda,\vec{a})
	= -\begin{bmatrix}a_2 & a_3
	\end{bmatrix}
	\begin{bmatrix}
	\partial_x^2 u_1 \\ \partial_x^2 u_2
	\end{bmatrix}
	+ \begin{bmatrix}
	\eta_2 & 2\eta_3 & \eta_4 & 2\eta_5 & \eta_5 & \eta_6
	\end{bmatrix} {\bf F}(u_1,u_2),
\]
where
\[
	{\bf F}({\bf u})= \ltrans{\begin{bmatrix}
	|u_1|^2 u_1 & |u_1|^2 u_2 & u_1^2 \ol{u_2} & |u_2|^2 u_1 & u_2^2\ol{u_1} & |u_2|^2 u_2
	\end{bmatrix}}.
\]
Hence, by means of \eqref{E:etaeq}, we have
\[
	\begin{bmatrix}
	a_1 & a_2 \\ a_2 & a_3
	\end{bmatrix}^{-1}
	\begin{bmatrix}
	\frac{\partial}{\partial \ol{u_1}} \\
	\frac{\partial}{\partial \ol{u_2}}
	\end{bmatrix}
	\mathcal{E}(\Lambda,\vec{a})(u_1,u_2) = 
	-\begin{bmatrix}
	\partial_x^2 u_1 \\ \partial_x^2 u_2
	\end{bmatrix}
	+ \begin{bmatrix}
	F_1(u_1,u_2) \\
	F_2(u_1,u_2)
	\end{bmatrix}.
\]
This shows \eqref{E:Hformsys}.

Let us proceed to the reduction to
\eqref{E:Hamiltonian}.
We only consider the case $\vec{a}\in\mathcal{P}_+$ and $a_1>0$.
The other cases are handled in a similar way.
We first remark that the matrix $M$ can be given by standardization of  a quadratic form. For instance, in this case,  the identity
\[
	a_1 |u_1|^2 + 2a_2 \Re \overline{u_1} u_2 + a_3 |u_2|^2
	= |\sqrt{a_1} u_1 + \tfrac{a_2}{\sqrt{a_1}}u_2|^2 + |\sqrt{(a_1a_3-a_2^2)/a_1}u_2|^2,
\]
implies that introduction of the variables
\[
	\begin{bmatrix} v_1 \\ v_2 \end{bmatrix}
	= M
	\begin{bmatrix} u_1 \\ u_2 \end{bmatrix},
\qquad
	M = \begin{bmatrix}
	\sqrt{a_1} & \tfrac{a_2}{\sqrt{a_1}} \\
	0 & \sqrt{(a_1a_3-a_2^2)/a_1}
	\end{bmatrix}
\]
simplifies the quadratic form as follows:
\[
	\begin{bmatrix} \ol{u_1} & \ol{u_2} \end{bmatrix}
	\begin{bmatrix} a_1 & a_2 \\ a_2 & a_3 \end{bmatrix}
	\begin{bmatrix} u_1 \\ u_2 \end{bmatrix}
	= \begin{bmatrix} \ol{v_1} & \ol{v_2} \end{bmatrix}
	\begin{bmatrix} 1 & 0 \\ 0 & 1 \end{bmatrix}
	\begin{bmatrix} v_1 \\ v_2 \end{bmatrix}.
\]
The identity
\[
	\ltrans{M}^{-1} \begin{bmatrix} a_1 & a_2 \\ a_2 & a_3 \end{bmatrix} M^{-1} = \begin{bmatrix} 1 & 0 \\ 0 & 1 \end{bmatrix}
\]
is merely a rephrase of this fact.
Further, by definition of $(p_1,p_2,q_1,q_2)$, one has
\[
	\begin{bmatrix}
	\frac{\partial}{\partial \ol{u_1}} \\
	\frac{\partial}{\partial \ol{u_2}}
	\end{bmatrix}
	= \frac1{\sqrt2} \ltrans{M} \begin{bmatrix} 
	I_2 & i I_2
	\end{bmatrix} 
	\begin{bmatrix}
	\frac{\partial}{\partial p_1} \\
	\frac{\partial}{\partial p_2} \\
	\frac{\partial}{\partial q_1} \\
	\frac{\partial}{\partial q_2}
	\end{bmatrix}.
\]
Hence,
we see from \eqref{E:Hformsys} that
\begin{align*}
	i\partial_t \begin{bmatrix}
	p_1+iq_1\\
	p_2+iq_2
	\end{bmatrix}
	= \sqrt2
	M\(i\partial_t \begin{bmatrix}
	u_1\\
	u_2
	\end{bmatrix}\)
	&=
	M
	\begin{bmatrix}
	a_1 & a_2 \\
	a_2 & a_3
	\end{bmatrix}^{-1} 
	\ltrans{M} \begin{bmatrix} I_2
	& i I_2
	\end{bmatrix} 
	\begin{bmatrix}
	\frac{\partial}{\partial p_1} \\
	\frac{\partial}{\partial p_2} \\
	\frac{\partial}{\partial q_1} \\
	\frac{\partial}{\partial q_2}
	\end{bmatrix}
	\mathcal{E}(\Lambda,\vec{a}) \\
	&=
	\begin{bmatrix} 
	\frac{\partial}{\partial p_1} + i
	\frac{\partial}{\partial q_1}
	\\ 
	\frac{\partial}{\partial p_2} + i
	\frac{\partial}{\partial q_2}
	\end{bmatrix} 
	\mathcal{E}(\Lambda,\vec{a}).
\end{align*}
This reads as \eqref{E:Hamiltonian}.
This completes the proof. 
\end{proof}

\section{Strategy for the proof of Theorem \ref{T:Kcond}}\label{S:Kcondpf1}

In this and next two sections, we prove Theorem \ref{T:Kcond}.
In this section, we give an overview of the proof.

The strategy is very elementary and straightforward.
We first pick arbitrary $\vec{a} \in \R^3$ and ${\bf k}\in \R^{2^4}$ and
calculate the time derivative of
$\mathcal{K}(\vec{a},{\bf k})$.
Then, we derive the condition on $\vec{a}$ and ${\bf k}$ such that the derivative is zero for all solutions.
For $\vec{a} =\ltrans{(a_1,a_2,a_3)}\in \R^3$,
We denote the quadratic part of $\mathcal{K}(\vec{a},{\bf k})$ by
\[
	\mathcal{H}(\vec{a})=\mathcal{H}(\vec{a})({\bf u}):=- \Im \int_{\R} \begin{bmatrix}
	\ol{u_1} & \ol{u_2}
	\end{bmatrix}
	\begin{bmatrix}
	a_1 & a_2 \\ a_2 & a_3
	\end{bmatrix}
	\begin{bmatrix}
	\partial_x^3 {u_1} \\ \partial_x^3 {u_2}
	\end{bmatrix} dx.
\]
Notice that this part is independent of the choice of ${\bf k}$.
We begin with the following lemma.
\begin{lemma}\label{L:L1}
Let $\vec{a}=(a_1,a_2,a_3) \in \R^3$.
Let ${\bf u}(t)=(u_1(t),u_2(t))$ be a solution
to system \eqref{E:sys} with coefficient $\Lambda \in \R^{12}$. Then, it holds that
\begin{equation}\label{E:L1}
	\frac{d}{dt} 
	\mathcal{H}(\vec{a})({\bf u}(t)) =-2
	 \Re \int_\R 
	 \begin{bmatrix} \ol{\partial_x^3 u_1} & \ol{\partial_x^3 u_2} \end{bmatrix}
	  \begin{bmatrix}a_1 & a_2 \\ a_2 & a_3 \end{bmatrix} \begin{bmatrix}F_1 \\ F_2\end{bmatrix}
 dx.
\end{equation}
\end{lemma}
\begin{proof}
One has
\[
	\frac{d}{dt} 
	\mathcal{H}(\vec{a})({\bf u}(t))
	= 2 \Im \int_{\R} 
	\begin{bmatrix}
	\ol{\partial_x^3 {u_1}} & \ol{\partial_x^3 {u_2}}
	\end{bmatrix} 
	\begin{bmatrix}
	a_1 & a_2 \\ a_2 & a_3
	\end{bmatrix}
	\begin{bmatrix}
	{\dot{u_1}} \\ {\dot{u_2}}
	\end{bmatrix}
	dx.
\]
by integration by parts.
By \eqref{E:sys}, the right hand side equals to
\[
	 2 \Re \int \begin{bmatrix}\overline{\partial_x^3{u_1}} & \ol{\partial_x^3{u_2}} \end{bmatrix} \begin{bmatrix}a_1 & a_2 \\ a_2 & a_3 \end{bmatrix} \begin{bmatrix} \partial_x^2 u_1 \\ \partial_x^2 u_2 \end{bmatrix} dx
	-2   \Re \int_\R 
	 \begin{bmatrix} \ol{\partial_x^3 u_1} & \ol{\partial_x^3 u_2} \end{bmatrix}
	  \begin{bmatrix}a_1 & a_2 \\ a_2 & a_3 \end{bmatrix} \begin{bmatrix}F_1 \\ F_2\end{bmatrix}
 dx.
\]
Since 
the first term is zero by integration by parts, we obtain the result.
\end{proof}

Next, we consider the time derivative of the quartic part of $\mathcal{K}(\vec{a},{\bf k})$.
We denote
\[
	\mathcal{G}_{j_1,j_2,j_3,j_4}
	=\mathcal{G}_{j_1,j_2,j_3,j_4}
	({\bf u}) := \Im \int_{\R} \ol{u_{j_1}} \ol{u_{j_2}} u_{j_3} \partial_x u_{j_4} dx.
\]
Note that the functionals $\mathcal{L}_j$ given in \eqref{E:Kform}
are written as follows:
\begin{equation}\label{E:LGrep}
\begin{aligned}
	\mathcal{L}_1 &= \frac32 \mathcal{G}_{1,1,1,1}, &
	\mathcal{L}_2 &= 6 \mathcal{G}_{2,1,1,1}, &
	\mathcal{L}_3 &= \frac32 (\mathcal{G}_{1,2,1,2}+\mathcal{G}_{1,2,2,1}), \\
	\mathcal{L}_4 &= \frac32 (\mathcal{G}_{1,1,2,2}+\mathcal{G}_{2,2,1,1}), &
	\mathcal{L}_5 &= 6 \mathcal{G}_{1,2,2,2}, &
	\mathcal{L}_6 &= \frac32 \mathcal{G}_{2,2,2,2}.
\end{aligned}
\end{equation}
Our goal is to find the condition for the existence of nontrivial $\vec{a}$ and ${\bf k} \in \R^{2^4}$ such that
\[
	-\sum_{j_1,j_2,j_3,j_4 \in \{1,2\}} k_{j_1,j_2,j_3,j_4}
	\dot{\mathcal{G}}_{j_1,j_2,j_3,j_4} 
\]
equals to the right hand side of \eqref{E:L1} for all solutions.
One sees from \eqref{E:sys} that.
\begin{equation}\label{E:dG}
	\dot{\mathcal{G}}_{j_1,j_2,j_3,j_4}
	= \mathcal{Q}_{j_1,j_2,j_3,j_4}^{(1)}+\mathcal{Q}_{j_1,j_2,j_3,j_4}^{(2)}+\mathcal{S}_{j_1,j_2,j_3,j_4}, 
\end{equation}
where
\begin{equation}\label{E:defQ1}
\begin{aligned}
	\mathcal{Q}_{j_1,j_2,j_3,j_4}^{(1)}
	=\mathcal{Q}_{j_1,j_2,j_3,j_4}^{(1)}
	({\bf u}):={}&  - \Re \int_{\R} \ol{\partial_x^2 u_{j_1}} \ol{u_{j_2}} u_{j_3} \partial_x u_{j_4} dx
	- \Re \int_{\R} \ol{u_{j_1}} \ol{\partial_x^2 u_{j_2}} u_{j_3} \partial_x u_{j_4} dx \\
	&+  \Re \int_{\R} \ol{u_{j_1}} \ol{u_{j_2}} \partial_x^2 u_{j_3} \partial_x u_{j_4} dx
\end{aligned}
\end{equation}
and
\begin{equation}\label{E:defQ2}
	\mathcal{Q}_{j_1,j_2,j_3,j_4}^{(2)}
	=\mathcal{Q}_{j_1,j_2,j_3,j_4}^{(2)}
	({\bf u}):=  \Re \int_{\R} \ol{u_{j_1}} \ol{u_{j_2}} u_{j_3} \partial_x^3 u_{j_4} dx 
\end{equation}
are quartic and
\begin{equation}\label{E:defS}
\begin{aligned}
	\mathcal{S}_{j_1,j_2,j_3,j_4}
	=\mathcal{S}_{j_1,j_2,j_3,j_4}({\bf u})
	:= &	 \Re \int_{\R} \ol{F_{j_1}} \ol{u_{j_2}} u_{j_3} \partial_x u_{j_4} dx
	+ \Re \int_{\R} \ol{u_{j_1}} \ol{F_{j_2}} u_{j_3} \partial_x u_{j_4} dx\\
	&- \Re \int_{\R} \ol{u_{j_1}} \ol{u_{j_2}} F_{j_3} \partial_x u_{j_4} dx
	- \Re \int_{\R} \ol{u_{j_1}} \ol{u_{j_2}} u_{j_3} \partial_x F_{j_4} dx 
\end{aligned}
\end{equation}
is sextic.
We split the quartic term into two parts. This is because, as seen in \eqref{E:L1},
$\mathcal{Q}_{j_1,j_2,j_3,j_4}^{(2)}$
appears in the contribution of $\frac{d}{dt} \mathcal{H}(\vec{a})$.

The identity $\frac{d}{dt} {\mathcal{K}}(\vec{a},{\bf k})\equiv 0$ can be separated into two identities: one for the quartic part and one for the sextic part.
This fact can be seen as follows.
Pick ${\bf u}_0=(u_{1,0},u_{2,0}) \in (H^\infty )^2$ and, for each $\eps \ge0$, let ${\bf u}_\eps (t)$ be a solution to \eqref{E:sys} under the condition ${\bf u}_\eps(0)= \eps {\bf u}_0$.
Then, one has
\begin{align*}
	0 = \frac{d}{dt}{\mathcal{K}}(\vec{a},{\bf k})({\bf u}_\eps(t))|_{t=0}
	 = \eps^4 (\text{quartic terms})({\bf u}_0)+ \eps^6 (\text{sextic terms})({\bf u}_0)
\end{align*}
for any $\eps\ge0$. Hence, both the quartic terms and the sextic terms must be zero.
We remark that this must be true for all ${\bf u}_0 \in (H^\infty)^2$.

In Section \ref{S:4},
we consider the cancellation of quartic part and 
 establish the following.
\begin{theorem}\label{T:cancel4}
Let $\Lambda \in \R^{12}$ and $\vec{a}=(a_1,a_2,a_3)$.
There exists ${\bf k} \in \R^{2^4}$ such that the quartic part of $\frac{d}{dt} \mathcal{K}(\vec{a},{\bf k})$ is zero for all solution 
if and only if $\vec{a}\in W$, i.e.,
\eqref{E:Mcond} and \eqref{E:PEcond} hold.
Further, 
$\mathfrak{K}(\Lambda,\vec{a})$
implies that $\vec{a} \in W$ holds 
and that $	\mathcal{K} (\vec{a},{\bf k})
$ takes the form \eqref{E:Kform}.
\end{theorem}
We remark that the cancellation of the quartic part takes place under the exactly same condition as the validity of the energy conservation, i.e., $\mathfrak{E}(\Lambda,\vec{a})$ (see Theorem \ref{T:PEcond}).
Further, this theorem uniquely determines the possible choice of parameter ${\bf k}$.
Then,
Section \ref{S:6} is devoted to the study of cancellation of sextic terms and complete the proof by establishing the following theorem.
\begin{theorem}\label{T:cancel6}
Let $\Lambda \in \R^{12}$ and $\vec{a}=(a_1,a_2,a_3)$.
Suppose that $\vec{a} \in W$ holds 
and that $	\mathcal{K} (\vec{a},{\bf k})
$ is given as \eqref{E:Kform}.
Under this assumption,
$\frac{d}{dt} \mathcal{K}(\vec{a},{\bf k})$ is zero for all solution 
if and only if \eqref{E:Kcond} is satisfied.
\end{theorem}

\section{Cancellation of quartic terms}\label{S:4}

In this section, we prove Theorem \ref{T:cancel4}.
Toward this goal, 
the crucial step is as follows:
\begin{proposition}\label{P:P2}
Fix $\vec{a}\in\R^3$. There exists ${\bf k}\in \R^{2^4}$ such that the quartic part of 
$\frac{d}{dt} \mathcal{K}(\vec{a},{\bf k})$ is zero for any solution ${\bf u} \in C^\infty(I; (H^\infty)^2)$ if and only if the right hand side of 
\eqref{E:L1} is 
a linear combination of
 the following six terms:
\begin{equation}\label{E:gjdef}
\begin{aligned}
	g_1&:=\mathcal{Q}_{1,1,1,1}^{(2)} 
	, &
	g_2&:=2\mathcal{Q}_{2,1,1,1}^{(2)}+\mathcal{Q}_{1,1,2,1}^{(2)}+\mathcal{Q}_{1,1,1,2}^{(2)}
	,\\
	g_3&:= 2(\mathcal{Q}_{1,2,1,2}^{(2)} + \mathcal{Q}_{1,2,2,1}^{(2)})
	,&
	g_4&:= \mathcal{Q}_{1,1,2,2}^{(2)}+ \mathcal{Q}_{2,2,1,1}^{(2)},\\
	g_5&:=2\mathcal{Q}_{1,2,2,2}^{(2)}+\mathcal{Q}_{2,2,1,2}^{(2)}+\mathcal{Q}_{2,2,2,1}^{(2)} ,&
	g_6&:=\mathcal{Q}_{2,2,2,2}^{(2)},
\end{aligned}
\end{equation}
namely, there exists $(\eta_1,\dots,\eta_6) \in \R^6$ such that
\[
	\frac{d}{dt} \mathcal{H}(\vec{a})({\bf u}(t))
	= -2 \sum_{j=1}^6 \eta_j g_j.
\]
\end{proposition}
Note that the identity
\begin{equation}\label{E:etajgj}
 	-2 \sum_{j=1}^6 \eta_j g_j
	= -2  \Re \int 
	 \begin{bmatrix} \ol{\partial_x^3u_1} & \ol{\partial_x^3u_2} \end{bmatrix} 
\begin{bmatrix}
\eta_1 & 2\eta_2 &
\eta_2 & 2\eta_3 &\eta_4 & \eta_5 \\
\eta_2 & 2\eta_3 &
\eta_4 & 2\eta_5 &\eta_5 & \eta_6 \\
\end{bmatrix}
{\bf F}
dx
\end{equation}
holds,
where
\[
	{\bf F}({\bf u})= \ltrans{\begin{bmatrix}
	|u_1|^2 u_1 & |u_1|^2 u_2 & u_1^2 \ol{u_2} & |u_2|^2 u_1 & u_2^2\ol{u_1} & |u_2|^2 u_2
	\end{bmatrix}}.
\]
The next three subsections are devoted to the proof of this proposition.

\subsection{Possible cancellation relations}

The main part of the proposition lies in the necessity part.
In order to prove this part, we need to exhaust all possible combinations
of $\mathcal{Q}_{j_1,j_2,j_3,j_4}^{(1)}$
and $\mathcal{Q}_{j_1,j_2,j_3,j_4}^{(2)}$ that result cancellation.
To this end,
we look for a pair of ${\bf p}=\{p_{j_1,j_2,j_3,j_4}\} \in \R^{2^4}$ and 
${\bf q}=\{q_{j_1,j_2,j_3,j_4} \}\in \R^{2^4}$ such that
\begin{equation}\label{E:quad}
	\sum_{j_1,j_2,j_3,j_4 \in \{1,2\}}
	(p_{j_1,j_2,j_3,j_4}\mathcal{Q}_{j_1,j_2,j_3,j_4}^{(1)}
	+ q_{j_1,j_2,j_3,j_4} \mathcal{Q}_{j_1,j_2,j_3,j_4}^{(2)})
=0
\end{equation}
holds
for any pair of functions $(u_1,u_2) \in (H^\infty)^2$.
Note that both $\mathcal{Q}_{j_1,j_2,j_3,j_4}^{(1)}$ and $\mathcal{Q}_{j_1,j_2,j_3,j_4}^{(2)}$ have the following symmetry
\[
	\mathcal{Q}_{j_2,j_1,j_3,j_4}^{(1)}=\mathcal{Q}_{j_1,j_2,j_3,j_4}^{(1)}, \quad
	\mathcal{Q}_{j_2,j_1,j_3,j_4}^{(2)}= \mathcal{Q}_{j_1,j_2,j_3,j_4}^{(2)}
\]
for any $j_1,j_2,j_3,j_4\in \{1,2\}$.
In order to exclude inessential variety of solutions to \eqref{E:quad}
due to this symmetry, we always assume the following symmetry assumption on ${\bf p}$ and ${\bf q}$ in the sequel:
\begin{equation}\label{E:quadsym}
p_{j_2,j_1,j_3,j_4}=p_{j_1,j_2,j_3,j_4} \quad\text{and}\quad q_{j_2,j_1,j_3,j_4}=q_{j_1,j_2,j_3,j_4}.
\end{equation}
This symmetry removes 8 parameters. 
We still have 24 degrees of freedom.

It then turns out that
the solution of \eqref{E:quad}
 is described as follows.
\begin{proposition}\label{P:quad}
Under the symmetry assumption \eqref{E:quadsym},
the identity \eqref{E:quad}
holds for any pair of functions ${\bf u}\in (H^\infty)^2$ if and only if
\begin{subequations}\label{E:quadcond}
\begin{equation}\label{E:quadpfN4}
	(p_{1,1,1,1},q_{1,1,1,1}) \in \Span\{(3,-1) \},
\end{equation}
\begin{equation}\label{E:quadpfN3}
	(p_{2,1,1,1},p_{1,1,2,1},p_{1,1,1,2},q_{2,1,1,1},q_{1,1,2,1},q_{1,1,1,2}) \in \Span \{ (3,3,3,-1,-1,-1),(-1,1,1,-1,1,1) \},
\end{equation}
\begin{equation}\label{E:quadpfN21}
	(p_{1,2,1,2},p_{1,2,2,1},q_{1,2,1,2},q_{1,2,2,1}) \in \Span \{ (3,3,-1,-1)\},
\end{equation}
\begin{equation}\label{E:quadpfN22}
	(p_{1,1,2,2},p_{2,2,1,1},q_{1,1,2,2},q_{2,2,1,1}) \in \Span \{ (3,3,-1,-1), (1,-1,1,-1)\},
\end{equation}
\begin{equation}\label{E:quadpfN1}
	(p_{1,2,2,2},p_{2,2,1,2},p_{2,2,2,1},q_{1,2,2,2},q_{2,2,1,2},q_{2,2,2,1}) \in \Span \{ (3,3,3,-1,-1,-1),(-1,1,1,-1,1,1) \},
\end{equation}
and
\begin{equation}\label{E:quadpfN0}
	(p_{2,2,2,2},q_{2,2,2,2}) \in \Span\{(3,-1) \}.
\end{equation}
\end{subequations}
Or equivalently, 
any solution of \eqref{E:quad} is a linear combination of the following nine special solutions:
\begin{enumerate}
\renewcommand{\labelenumi}{(\roman{enumi})}
\item $(p_{1,1,1,1},q_{1,1,1,1})=(3,-1)$ and the all other parameters are zero.
\item $(p_{2,2,2,2},q_{2,2,2,2})=(3,-1)$ and the all other parameters are zero.
\item $(p_{2,1,1,1},p_{1,2,1,1},p_{1,1,2,1},p_{1,1,1,2},q_{2,1,1,1},q_{1,2,1,1},q_{1,1,2,1},q_{1,1,1,2})=(3,3,3,3,-1,-1,-1,-1)$ and the all other parameters are zero.
\item $(p_{2,1,1,1},p_{1,2,1,1},p_{1,1,2,1},p_{1,1,1,2},q_{2,1,1,1},q_{1,2,1,1},q_{1,1,2,1},q_{1,1,1,2})=(-1,-1,1,1,-1,-1,1,1)$ and the all other parameters are zero.
\item $(p_{1,2,2,2},p_{2,1,2,2},p_{2,2,1,2},p_{2,2,2,1},q_{1,2,2,2},q_{2,1,2,2},q_{2,2,1,2},q_{2,2,2,1})=(3,3,3,3,-1,-1,-1,-1)$ and the all other parameters are zero.
\item $(p_{1,2,2,2},p_{2,1,2,2},p_{2,2,1,2},p_{2,2,2,1},q_{1,2,2,2},q_{2,1,2,2},q_{2,2,1,2},q_{2,2,2,1})=(-1,-1,1,1,-1,-1,1,1)$ and the all other parameters are zero.
\item $(p_{1,2,1,2},p_{1,2,2,1},p_{2,1,1,2},p_{2,1,2,1},q_{1,2,1,2},q_{1,2,2,1},q_{2,1,1,2},q_{2,1,2,1})=(3,3,3,3,-1,-1,-1,-1)$ and the all other parameters are zero.
\item $(p_{1,1,2,2},p_{2,2,1,1},q_{1,1,2,2},q_{2,2,1,1})=(3,3,-1,-1)$ and the all other parameters are zero.
\item $(p_{1,1,2,2},p_{2,2,1,1},q_{1,1,2,2},q_{2,2,1,1})=(1,-1,1,-1)$ and the all other parameters are zero.
\end{enumerate}
\end{proposition}

\subsection{Proof of Proposition \ref{P:quad}}
Notice that one can separate \eqref{E:quad}
into subequations according to the order in $u_1$.
This is justified, for instance, by letting $(u_1,u_2)=(\eps \psi_1,\psi_2)$ with $\eps\in 0$ and $(\psi_1,\psi_2) \in (H^\infty)^2$ and regarding the resulting identity as that for polynomials in $\eps$.
Let
\[
	N_0=N_0(j_1,j_2,j_3,j_4):= \#\{k \ |\ j_k=1\}.
\]
Then, \eqref{E:quad} reads as
\begin{equation}\label{E:subquad}
	\sum_{j_1,j_2,j_3,j_4 \in \{1,2\},\, N_0=n}
	(p_{j_1,j_2,j_3,j_4}\mathcal{Q}_{j_1,j_2,j_3,j_4}^{(1)}
	+ q_{j_1,j_2,j_3,j_4} \mathcal{Q}_{j_1,j_2,j_3,j_4}^{(2)})
=0 \quad (n=0,1,2,3,4).
\end{equation}
In what follows, we consider each subequation.

Let us begin with two extreme cases $n=4$ or $n=0$.
\begin{lemma}\label{L:quadpf1}
\eqref{E:subquad} for $n=4$
holds for any pair of functions ${\bf u}\in (H^\infty)^2$ if and only if
\eqref{E:quadpfN4}.
\eqref{E:subquad} for $n=0$
holds for any pair of functions ${\bf u}\in (H^\infty)^2$ if and only if \eqref{E:quadpfN0}.
\end{lemma}
\begin{proof}
We only consider the case $n=4$. The other case follows by swapping $u_1$ and $u_2$.
By integration by parts,
\begin{align*}
	\mathcal{Q}_{1,1,1,1}^{(1)}
	&= -\int_{\R} |u_1|^2 \partial_x |\partial_x u_1|^2 dx + \frac12 \Re \int_{\R} \ol{u_1}^2 \partial_x( \partial_x u_1)^2
	=\frac12 \int_{\R} (\partial_x |u_1|^2)  |\partial_x u_1|^2
\end{align*}
and
\begin{align*}
	\mathcal{Q}_{1,1,1,1}^{(2)}
	&= -\int_{\R} |u_1|^2 \partial_x |\partial_x u_1|^2 dx - \frac12 \Re \int_{\R} \ol{u_1}^2 \partial_x( \partial_x u_1)^2
	=\frac32 \int_{\R} (\partial_x |u_1|^2)  |\partial_x u_1|^2.
\end{align*}
This yields
\[
(p_{1,1,1,1}\mathcal{Q}_{1,1,1,1}^{(1)}
	+ q_{1,1,1,1} \mathcal{Q}_{1,1,1,1}^{(2)})
	= \frac12(p_{1,1,1,1}+3q_{1,1,1,1})\int_{\R} (\partial_x |u_1|^2)  |\partial_x u_1|^2.
\]
Since one can find ${\bf u}\in (H^\infty)^2$ such that
$\int_{\R} (\partial_x |u_1|^2)  |\partial_x u_1|^2 \neq 0$, we obtain the desired condition.
\end{proof}

Let us move on to the cases $n=3$ and $n=1$.
\begin{lemma}\label{L:quadpf2}
\eqref{E:subquad} for $n=3$
holds for any pair of functions ${\bf u}\in (H^\infty)^2$ if and only if
\eqref{E:quadpfN3}.
\eqref{E:subquad} for $n=1$
holds for any pair of functions ${\bf u}\in (H^\infty)^2$ if and only if
\eqref{E:quadpfN1}.
\end{lemma}
\begin{proof}
We only consider the case $n=3$. The other case can be handled by swapping $u_1$ and $u_2$.
By symmetry, we need consider the cases
\[
	(j_1,j_2,j_3,j_4)=(2,1,1,1),\,(1,1,2,1),\,(1,1,1,2).
\]
We will prove that, for these three cases, both $\mathcal{Q}_{j_1,j_2,j_3,j_4}^{(1)}$ and $\mathcal{Q}_{j_1,j_2,j_3,j_4}^{(2)}$
are given as a linear combination of the following six terms:
\begin{align*}
	\mathcal{I}_1:=&\Re \int \partial_x^{2} u_1 \partial_x^{0}u_1 \ol{\partial_x^{1} u_1} \ol{\partial_x^{0} u_2} dx, &
	\mathcal{I}_2:=&\Re \int \partial_x^{2} u_1 \partial_x^{0}u_1 \ol{\partial_x^{0} u_1} \ol{\partial_x^{1} u_2} dx, \\
	\mathcal{I}_3:=&\Re \int \partial_x^{1} u_1 \partial_x^{1}u_1 \ol{\partial_x^{1} u_1} \ol{\partial_x^{0} u_2} dx, &
	\mathcal{I}_4:=&\Re \int \partial_x^{1} u_1 \partial_x^{1}u_1 \ol{\partial_x^{0} u_1} \ol{\partial_x^{1} u_2} dx, \\
	\mathcal{I}_5:=&\Re \int \partial_x^{1} u_1 \partial_x^{0}u_1 \ol{\partial_x^{1} u_1} \ol{\partial_x^{1} u_2} dx, &
	\mathcal{I}_6:=&\Re \int \partial_x^{0} u_1 \partial_x^{0}u_1 \ol{\partial_x^{2} u_1} \ol{\partial_x^{1} u_2} dx .
\end{align*}
Before doing so,
let us claim that they are linearly independent. To this end, suppose that
\begin{equation}\label{E:lipf}
	\sum_{k=1}^6 \theta_k \mathcal{I}_k =0
\end{equation}
for some $\{\theta_k\}_{k=1}^6 \in \R^6$. 
We substitute $u_1= x^n$ and $u_2= e^{-x^2/2}$ (by approximation $x^n = \lim_{\eps\to0+} x^n e^{-\eps x^2}$), where $n\ge0$ is an integer.
 Then, 
\[
	\mathcal{I}_1 = n^2(n-1) \alpha_n,
	\quad
	\mathcal{I}_2 = \mathcal{I}_6 = -n(n-1) \alpha_n,
	\quad
	\mathcal{I}_3 = n^3 \alpha_n,
	\quad
	\mathcal{I}_4=\mathcal{I}_5= -n^2\alpha_n
\]
with $\alpha_n= \int_\R x^{3n-3} e^{-x^2/2}dx$. In particular, by summarizing the cases $n=1,3,5,7$, we have
\[
	\begin{bmatrix}
	0 & 0 & \alpha_1 & - \alpha_1 \\
	2^13^2 \alpha_3 & 
	- 2^13^1 \alpha_3 &
	3^3 \alpha_3 & - 3^2 \alpha_3\\
	4^15^2 \alpha_5 & - 4^15^1 \alpha_5 & 5^3 \alpha_5 & - 5^2 \alpha_5 \\
	6^17^2 \alpha_7 & -6^17^1\alpha_7 & 7^3 \alpha_7 & - 7^2 \alpha_7
	\end{bmatrix}
	\begin{bmatrix}
	\theta_1 \\
	\theta_2+\theta_6 \\
	\theta_3 \\
	\theta_4+\theta_5
	\end{bmatrix}
	=0.
\]
Since the coefficient matrix is regular, we have
\[
	\theta_1 = \theta_2+ \theta_6 = \theta_3 = \theta_4+ \theta_5 =0.
\]
Next, we substitute $\theta_1=\theta_3=0$ and $u_1=e^{ix}$ and $u_2=ie^{-x^2/2}e^{ix}$ into \eqref{E:lipf} (with approximation)
to obtain
\[
	(\theta_2+\theta_4-\theta_5+\theta_6) \int e^{-\frac{x^2}2} dx =0.
\]
Hence, together with $\theta_2+\theta_6=\theta_4+\theta_5=0$,
we obtain $\theta_4=\theta_5=0$.
Finally, we substitute $\theta_1=\theta_3=\theta_4=\theta_5=0$ and $u_1=e^{(1+i)x}$ and $u_2=ie^{-x^2/2}e^{(1+i)x}$ into \eqref{E:lipf} (with approximation) to obtain
$\theta_2-\theta_6=0$.
Since $\theta_2+\theta_6=0$,
this means $\theta_2=\theta_6=0$.
Thus, the claim is proved.

By integration by parts,
we have
\begin{align*}
	\mathcal{Q}^{(1)}_{2,1,1,1}
	&= - \Re \int_{\R}  \partial_x u_{1}  u_{1} \ol{u_{1}}  \ol{\partial_x^2 u_{2}} dx
	- \Re \int_{\R}  \partial_x u_{1} u_{1} \ol{\partial_x^2 u_{1}} \ol{u_{2}}dx +  \Re \int_{\R}  \partial_x^2 u_{1} \partial_x u_{1} \ol{u_{1}} \ol{u_{2}}dx \\
	&= (\mathcal{I}_2+ \mathcal{I}_4 + \mathcal{I}_5) + (\mathcal{I}_1+\mathcal{I}_3+\mathcal{I}_5)
	-\tfrac12(\mathcal{I}_3+\mathcal{I}_4) \\
	&= \mathcal{I}_1 + \mathcal{I}_2 +\tfrac12 \mathcal{I}_3 + \tfrac12 \mathcal{I}_4 + 2\mathcal{I}_5,
\end{align*}
\begin{align*}
	\mathcal{Q}^{(2)}_{2,1,1,1}
	&
	= - \Re \int_{\R}  \partial_x^2 u_{1} \partial_x u_{1} \ol{u_{1}}  \ol{ u_{2}} dx
	- \mathcal{I}_1 - \mathcal{I}_2
	= - \mathcal{I}_1 - \mathcal{I}_2 +\tfrac12 \mathcal{I}_3 + \tfrac12 \mathcal{I}_4.
\end{align*}
\begin{align*}
	\mathcal{Q}^{(1)}_{1,1,2,1}
	&= - 2\Re \int_{\R}  \partial_x^2 u_{1}  u_{1} \ol{\partial_x u_{1}}  \ol{ u_{2}} dx
	+  \Re \int_{\R}   u_{1}  u_{1} \ol{\partial_xu_{1}} \ol{\partial_x^2 u_{2}}dx 
	=  -2\mathcal{I}_1 - 2\mathcal{I}_5 - \mathcal{I}_6,
\end{align*}
\begin{align*}
	\mathcal{Q}^{(2)}_{1,1,2,1}
	= - 2\Re \int_{\R}  \partial_x u_{1} u_{1} \ol{\partial_x^2 u_{1}}  \ol{ u_{2}} dx
	- \mathcal{I}_6	
	=2\mathcal{I}_1+2\mathcal{I}_3+2\mathcal{I}_5-\mathcal{I}_6,
\end{align*}
\begin{align*}
	\mathcal{Q}^{(1)}_{1,1,1,2}
	&= - 2\Re \int_{\R}  \partial_x^2 u_{1} u_{1} \ol{u_{1}}  \ol{\partial_x  u_{2}} dx
	+  \Re \int_{\R}   u_{1}  u_{1} \ol{\partial_x^2 u_{1}} \ol{\partial_x u_{2}}dx 
	= -2\mathcal{I}_2 + \mathcal{I}_6,
\end{align*}
and
\begin{align*}
	\mathcal{Q}^{(2)}_{1,1,1,2}
	= - 2\Re \int_{\R}  \partial_x u_{1} u_{1} \ol{u_{1}}  \ol{\partial_x^2  u_{2}} dx
	- \Re \int_{\R}  u_{1} u_{1} \ol{\partial_x  u_{1}}  \ol{\partial_x^2  u_{2}} dx	
	=2\mathcal{I}_2+2\mathcal{I}_4+4\mathcal{I}_5+\mathcal{I}_6.
\end{align*}
Hence, \eqref{E:subquad} for $n=3$ reads as
\[
	\ltrans{\begin{bmatrix}
	2p_{2,1,1,1} \\ p_{1,1,2,1} \\
	p_{1,1,1,2} \\ 2q_{2,1,1,1} \\ q_{1,1,2,1} \\ q_{1,1,1,2}
	\end{bmatrix}}
	\begin{bmatrix}
	1 & 1 & \frac12 & \frac12 & 2 & 0 \\
	-2 & 0 & 0 & 0 & -2 & -1 \\
	0 & -2 & 0 & 0 & 0 & 1 \\
	-1&-1&\frac12&\frac12&0&0\\
	2&0&2&0&2&-1\\
	0 & 2 & 0 & 2 & 4 & 1
	\end{bmatrix}
	\begin{bmatrix}
	\mathcal{I}_1 \\
	\mathcal{I}_2 \\
	\mathcal{I}_3 \\
	\mathcal{I}_4 \\
	\mathcal{I}_5 \\
	\mathcal{I}_6
	\end{bmatrix}
	=0.
\]
Since $\{\mathcal{I}_k\}_{k=1}^6$ is linearly independent, this is further reduced to
\[
	\begin{bmatrix}
	1&-2&0&-1&2&0\\
	1&0&-2&-1&0&2\\
	\frac12&0&0&\frac12&2&0\\
	\frac12&0&0&\frac12&0&2\\
	2&-2&0&0&2&4\\
	0&-1&1&0&-1&1
	\end{bmatrix}
	\begin{bmatrix}
	2p_{2,1,1,1} \\ p_{1,1,2,1} \\
	p_{1,1,1,2} \\ 2q_{2,1,1,1} \\ q_{1,1,2,1} \\ q_{1,1,1,2}
	\end{bmatrix}
	= \begin{bmatrix}
	0\\0\\0\\0\\0\\0
	\end{bmatrix}.
\]
The coefficient matrix can be reduced as follows:
\[
	\begin{bmatrix}
	1&-2&0&-1&2&0\\
	1&0&-2&-1&0&2\\
	\frac12&0&0&\frac12&2&0\\
	\frac12&0&0&\frac12&0&2\\
	2&-2&0&0&2&4\\
	0&-1&1&0&-1&1
	\end{bmatrix}
	\to
	\begin{bmatrix}
	1&0&0&1&0&4\\
	0&1&0&1&0&1\\
	0&0&1&1&0&1\\
	0&0&0&0&1&-1\\
	0&0&0&0&0&0\\
	0&0&0&0&0&0
	\end{bmatrix}.
\]
Hence, $\ltrans{(2p_{2,1,1,1},p_{1,1,2,1},p_{1,1,1,2},2q_{2,1,1,1},q_{1,1,2,1},q_{1,1,1,2})}$ is a linear combination of
\[
	\ltrans{\begin{bmatrix}
	-1&
	-1&
	-1&
	1&
	0&
	0
	\end{bmatrix}}
	\quad \text{and} \quad
	\ltrans{\begin{bmatrix}
	-4&
	-1&
	-1&
	0&
	1&
	1
	\end{bmatrix}}.
\]
It is immediate to see that
this is equivalent to \eqref{E:quadpfN3}.
\end{proof}

Finally, we consider $n=2$.
\begin{lemma}\label{L:quadpf3}
\eqref{E:subquad} for $n=2$
holds for any pair of functions ${\bf u}\in (H^\infty)^2$ if and only if
\eqref{E:quadpfN21} and \eqref{E:quadpfN22} hold.
\end{lemma}
\begin{proof}
We first note that \eqref{E:subquad} for $n=2$ can be split into the following two:
\begin{equation}\label{E:sub1subquad2}
	p_{1,2,1,2} \mathcal{Q}^{(1)}_{1,2,1,2} +
	p_{1,2,2,1} \mathcal{Q}^{(1)}_{1,2,2,1} +
	q_{1,2,1,2} \mathcal{Q}^{(2)}_{1,2,1,2} +
	q_{1,2,2,1} \mathcal{Q}^{(2)}_{1,2,2,1}  =0
\end{equation}
and
\begin{equation}\label{E:sub2subquad2}
	p_{1,1,2,2} \mathcal{Q}^{(1)}_{1,1,2,2} +
	p_{2,2,1,1} \mathcal{Q}^{(1)}_{2,2,1,1} +
	q_{1,1,2,2} \mathcal{Q}^{(2)}_{1,1,2,2} +
	q_{2,2,1,1} \mathcal{Q}^{(2)}_{2,2,1,1} 
	=0.
\end{equation}
Indeed, pick ${\bf u}=(u_1,u_2) \in (H^{\infty})^2$. Substitute ${\bf u}_\theta :=(u_1,e^{i\theta}u_2)$
to \eqref{E:subquad} with $n=2$
and take the integral mean of the resulting identity with respect to $\theta$ over $[0,2\pi]$ to obtain
\[
	p_{1,2,1,2} \mathcal{Q}^{(1)}_{1,2,1,2}({\bf u}) +
	p_{1,2,2,1} \mathcal{Q}^{(1)}_{1,2,2,1}({\bf u}) +
	q_{1,2,1,2} \mathcal{Q}^{(2)}_{1,2,1,2}({\bf u}) +
	q_{1,2,2,1} \mathcal{Q}^{(2)}_{1,2,2,1}({\bf u})  =0.
\]
Since ${\bf u} \in (H^\infty)^2$ is arbitrary, we obtain \eqref{E:sub1subquad2}.
\eqref{E:subquad} with $n=2$ and \eqref{E:sub1subquad2} imply \eqref{E:sub2subquad2}.

Let us prove that the solution to \eqref{E:sub1subquad2} is \eqref{E:quadpfN21}.
The proof goes in the same spirit as the case $n=3$.
Let us first see that the following four are linearly independent:
\begin{align*}
	\mathcal{J}_1:=& \Re \int \partial_x^{1} u_1 \ol{\partial_x^{0} u_1} \partial_x^{2}u_2 \ol{\partial_x^{0} u_2} dx,&
	\mathcal{J}_2:=& \Re \int \partial_x^{1} u_1 \ol{\partial_x^{0} u_1} \partial_x^{1}u_2 \ol{\partial_x^{1} u_2} dx,\\
	\mathcal{J}_3:=& \Re \int \partial_x^{1} u_1 \ol{\partial_x^{0} u_1} \partial_x^{0}u_2 \ol{\partial_x^{2} u_2} dx,&
	\mathcal{J}_4:=& \Re \int \partial_x^{1} u_1 \ol{\partial_x^{1} u_1} \partial_x^{1}u_2 \ol{\partial_x^{0} u_2} dx.
\end{align*}
Indeed,
suppose that
\begin{equation*}
	\sum_{k=1}^4 \theta_k \mathcal{J}_k =0
\end{equation*}
for some $\{\theta_k\}_{k=1}^4 \in \R^4$. 
Substitute $u_1 = e^{ix}$ and $u_2=xe^{-x^2/2}$ (with approximation) to obtain $\theta_4=0$.
Next, substitute $u_1 = xe^{-x^2/2}$ and $u_2=e^{(1+i)x}$ (with approximation) to obtain $\theta_2=0$.
Finally, we substitute $(u_1,u_2) =(x+1,e^{-x^2/2}), (e^{ix}e^{-x^2/2}, e^{(1+i)x})$ (again with approximation) to obtain $\theta_1=\theta_3=0$.
Thus, we obtain the desired linear independence.

One has
\begin{align*}
	\mathcal{Q}^{(1)}_{1,2,1,2}
	&=  - \Re \int_{\R} u_1 \ol{\partial_x^2 u_{1}} \ol{u_{2}} \partial_x u_{2} dx
	- \Re \int_{\R} u_1\ol{u_{1}} \ol{\partial_x^2 u_{2}} \partial_x u_{2} dx +  \Re \int_{\R}  \partial_x^2 u_{1} \ol{u_{1}} \ol{u_{2}} \partial_x u_{2} dx\\
	&= - \mathcal{J}_1 + \mathcal{J}_2 + \mathcal{J}_3 ,
\end{align*}
\begin{align*}
	\mathcal{Q}^{(2)}_{1,2,1,2}
	= -\mathcal{J}_1-\mathcal{J}_3-\Re \int_{\R}  u_{1} \ol{u_{1}} \partial_x^2 u_{2} \partial_x\ol{u_{2}} dx 
	= - \mathcal{J}_1 + \mathcal{J}_2 - \mathcal{J}_3 ,
\end{align*}
\begin{align*}
	\mathcal{Q}^{(1)}_{1,2,2,1}
	&= - \Re \int_{\R} \partial_x u_{1}\ol{\partial_x^2 u_{1}}  u_{2} \ol{u_{2}} dx
	- \Re \int_{\R} \partial_x u_{1} \ol{u_{1}} u_2 \ol{\partial_x^2 u_{2}} dx +  \Re \int_{\R}  \partial_x u_{1} \ol{u_{1}}  \partial_x^2 u_{2} \ol{u_{2}} dx\\
	&= \mathcal{J}_1 - \mathcal{J}_3 + \mathcal{J}_4 ,
\end{align*}
and
\begin{align*}
	\mathcal{Q}^{(2)}_{1,2,2,1}
	&= - \Re \int_{\R} \partial_x^2 u_{1} \partial_x \ol{u_{1}} u_{2} \ol{u_{2}} dx - \Re \int_{\R} \partial_x^2 u_{1} \ol{u_{1}} \partial_x  u_{2}\ol{u_{2}} dx 
	- \Re \int_{\R} \partial_x^2 u_{1} \ol{u_{1}} u_2 \partial_x  \ol{u_{2}} dx
	\\
	&= \mathcal{J}_1 + 2 \mathcal{J}_2 + \mathcal{J}_3 + 3\mathcal{J}_4.
\end{align*}
Hence, \eqref{E:sub1subquad2} reads as
\[
	\begin{bmatrix}
	p_{1,2,1,2} \\ p_{1,2,2,1} \\ q_{1,2,1,2} \\ q_{1,2,2,1} 	\end{bmatrix}^t
	\begin{bmatrix}
	-1 & 1 & 1 & 0 \\
	1& 0 & -1& 1\\
	-1& 1& -1& 0\\
	1& 2& 1& 3\\
	\end{bmatrix}
	\begin{bmatrix}
	\mathcal{J}_1\\
	\mathcal{J}_2\\
	\mathcal{J}_3\\
	\mathcal{J}_4
	\end{bmatrix}
	=0.
\]
Since $\{\mathcal{J}_k\}_{k=1}^4$ is linearly independent, this gives us
\[
	\begin{bmatrix}
	-1 & 1& -1& 1\\
	1&0&1& 2\\
	1&-1&-1& 1\\
	0& 1& 0& 3
	\end{bmatrix}
	\begin{bmatrix}
	p_{1,2,1,2} \\ p_{1,2,2,1} \\ q_{1,2,1,2} \\ q_{1,2,2,1} 	\end{bmatrix} = 0.
\]
Since
\[
	\begin{bmatrix}
	-1 & 1& -1& 1\\
	1&0&1& 2\\
	1&-1&-1& 1\\
	0& 1& 0& 3
	\end{bmatrix}
	\to
	\begin{bmatrix}
	1&0&0& 3\\
	0& 1& 0& 3\\
	0&0&1& -1\\
	0 & 0 & 0 & 0
	\end{bmatrix},
\]
the solution is given as in \eqref{E:quadpfN21}.

We next observed that the solution to
 \eqref{E:sub2subquad2} is \eqref{E:quadpfN22}.
The following three are linearly independent:
\begin{align*}
	\tilde{\mathcal{J}}_1:=& \Re \int \partial_x^{1} u_1 \partial_x^{0} u_1 \ol{\partial_x^{2}u_2} \ol{\partial_x^{0} u_2} dx,&
	\tilde{\mathcal{J}}_2:=& \Re \int \partial_x^{1} u_1 \partial_x^{0} u_1 \ol{\partial_x^{1}u_2} \ol{\partial_x^{1} u_2} dx,\\
	\tilde{\mathcal{J}}_3:=& \Re \int \partial_x^{1} u_1 \partial_x^{1} u_1 \ol{\partial_x^{1}u_2} \ol{\partial_x^{0} u_2} dx.
\end{align*}
Indeed,
suppose that
\begin{equation*}
	\sum_{k=1}^3 \theta_k \tilde{\mathcal{J}}_k =0
\end{equation*}
for some $\{\theta_k\}_{k=1}^3 \in \R^3$. 
Substitute $u_1 = e^{-x^2/2}$ and $u_2=x^n(x+1)$ for $n\ge0$ with a suitable approximation.
Then,
\[
	\tilde{\mathcal{J}}_1 = - 2n^2 \beta_n, \quad
	\tilde{\mathcal{J}}_2 = - 2n(n+1) \beta_n, \quad
	\tilde{\mathcal{J}}_3 = (2n+1) \beta_{n+1},
\]
with $\beta_n= \int x^{2n} e^{-x^2}dx>0$.
From the identity with $n=0$,
we obtain $\theta_3=0$.
Further, by looking at the identity with $n=1$ and $n=2$, we see that $\theta_1=\theta_2=0$.

Now, observe that
\begin{align*}
	\mathcal{Q}^{(1)}_{1,1,2,2}
	=   - 2\Re \int_{\R} \partial_x^2 u_{1} {u_{1}}  \ol{\partial_x u_{2}} \ol{u_{2}} dx
	+  \Re \int_{\R} u_1u_1 \ol{\partial_x^2 u_{2}}\ol{ \partial_x u_{2}} dx
	= 2 \tilde{\mathcal{J}}_1 + \tilde{\mathcal{J}}_2 + 2\tilde{\mathcal{J}}_3 ,
\end{align*}
\begin{align*}
	\mathcal{Q}^{(2)}_{1,1,2,2}
	= -2\tilde{\mathcal{J}}_1-\Re \int_{\R}  u_{1} u_{1} \ol{\partial_x^2 u_{2}} \ol{\partial_x u_{2}} dx 
	= - 2\tilde{\mathcal{J}}_1 + \tilde{\mathcal{J}}_2  ,
\end{align*}
\begin{align*}
	\mathcal{Q}^{(1)}_{2,2,1,1}
	=   - 2\Re \int_{\R} \partial_x u_{1} {u_{1}}  \ol{\partial_x^2 u_{2}} \ol{u_{2}} dx
	+  \Re \int_{\R} \partial_x^2  u_1 \partial_x u_1 \ol{u_{2}}\ol{ u_{2}} dx
	= -2\tilde{\mathcal{J}}_1 - \tilde{\mathcal{J}}_3
\end{align*}
and
\begin{align*}
	\mathcal{Q}^{(2)}_{2,2,1,1}
	= -\Re \int_{\R} \partial_x^2  u_1 \partial_x u_1 \ol{u_{2}}\ol{ u_{2}} dx-2\Re \int_{\R} \partial_x^2  u_{1} u_{1} \ol{ \partial_x  u_{2}} \ol{u_{2}} dx 
	= 2\tilde{\mathcal{J}}_1 + 2\tilde{\mathcal{J}}_2 + 3\tilde{\mathcal{J}}_3 .
\end{align*}
Hence, \eqref{E:sub2subquad2} reads as
\[
	\begin{bmatrix}
	p_{1,1,2,2} \\ p_{2,2,1,1} \\ q_{1,1,2,2} \\ q_{2,2,1,1} 	\end{bmatrix}^t
	\begin{bmatrix}
	2 & 1 & 2  \\
	-2& 0 & -1\\
	-2& 1& 0\\
	 2& 2& 3\\
	\end{bmatrix}
	\begin{bmatrix}
	\tilde{\mathcal{J}}_1\\
	\tilde{\mathcal{J}}_2\\
	\tilde{\mathcal{J}}_3
	\end{bmatrix}
	=0.
\]
Since $\{\tilde{\mathcal{J}}_k\}_{k=1}^3$ is linearly independent, this gives us
\[
	\begin{bmatrix}
	2 & -2& -2& 2\\
	1&0&1& 2\\
	2& -1& 0& 3
	\end{bmatrix}
	\begin{bmatrix}
	p_{1,1,2,2} \\ p_{2,2,1,1} \\ q_{1,1,2,2} \\ q_{2,2,1,1} 	\end{bmatrix} = 0.
\]
Since the coefficient matrix is reduced as 
\[
	\begin{bmatrix}
	2 & -2& -2& 2\\
	1&0&1& 2\\
	2& -1& 0& 3
	\end{bmatrix}\to
	\begin{bmatrix}
	1&0&1& 2\\
	0 & 1& 2& 1\\
	0&0&0&0
	\end{bmatrix},
\]
the solution is a linear combination of
\[
	\ltrans{\begin{bmatrix}-1&-2&1&0\end{bmatrix}}
	\quad\text{and}\quad
\ltrans{\begin{bmatrix}-2&-1&0&1\end{bmatrix}}	.
\]
This is equivalent to \eqref{E:quadpfN22}. 
\end{proof}
Combining Lemmas \ref{L:quadpf1},
\ref{L:quadpf2},
and \ref{L:quadpf3},
we obtain Proposition \ref{P:quad}.

\subsection{Proof of Proposition \ref{P:P2}}

We are now in a position to prove Proposition \ref{P:P2}.

\begin{proof}
Let us begin with the proof of the necessity part.
Pick $\vec{a}$ and ${\bf k}$ and
suppose that the quartic part of $\frac{d}{dt}\mathcal{K} (\vec{a},{\bf k})$ is zero for any solution ${\bf u} \in C^\infty (I;(H^\infty)^2)$.
Without loss of generality, we further suppose that the symmetry assumption on ${\bf k}$:
\[
	k_{j_2,j_1,j_3,j_4} = k_{j_1,j_2,j_3,j_4}.
\]
By means of Lemma \ref{L:L1} and the relation \eqref{E:dG},
one sees that the quartic term
of  $\frac{d}{dt}\mathcal{K} (\vec{a},{\bf k})$ takes the form
\[
	\mathcal{Q}:=\sum_{j_1,j_2,j_3,j_4 \in \{1,2\}}
	(k_{j_1,j_2,j_3,j_4}\mathcal{Q}_{j_1,j_2,j_3,j_4}^{(1)}
	+ (k_{j_1,j_2,j_3,j_4}+\tilde{a}_{j_1,j_2,j_3,j_4} )\mathcal{Q}_{j_1,j_2,j_3,j_4}^{(2)}),
\]
where $\tilde{\bf a} = \{\tilde{a}_{j_1,j_2,j_3,j_4}\}$ is the contribution from $\frac{d}{dt} \mathcal{H} (\vec{a})$, i.e., $\tilde{{\bf a}}$ is defined via
\[
	\frac{d}{dt} \mathcal{H} (\vec{a})=
	\sum_{j_1,j_2,j_3,j_4 \in \{1,2\}}
	\tilde{a}_{j_1,j_2,j_3,j_4} \mathcal{Q}_{j_1,j_2,j_3,j_4}^{(2)}.
\]
Since $\mathcal{Q}$ is zero for any solution, we see that the pair
${\bf p}:={\bf k}$ and ${\bf q}:={\bf k}+ \tilde{\bf a}$ must be a solution to \eqref{E:quad}. Hence, by means of Proposition \ref{P:quad}, 
we see that $\tilde{\bf a} = {\bf q}-{\bf p}$ is given as follows:
\begin{align*}
	\tilde{a}_{1,1,1,1} =& -2 \eta_1,\\	(\tilde{a}_{2,1,1,1},\tilde{a}_{1,2,1,1},\tilde{a}_{1,1,2,1},\tilde{a}_{1,1,1,2})
	=& -2\eta_2(1,1,1,1),\\
(\tilde{a}_{1,2,1,2},\tilde{a}_{1,2,2,1},\tilde{a}_{2,1,1,2},\tilde{a}_{2,1,2,1})
	=&-2 \eta_3(1,1,1,1), \\
	(\tilde{a}_{1,1,2,2},\tilde{a}_{2,2,1,1}) =& -2\eta_4 (1,1) \\
(\tilde{a}_{1,2,2,2},\tilde{a}_{2,1,2,2},\tilde{a}_{2,2,1,2},\tilde{a}_{2,2,2,1})
	=&-2\eta_5(1,1,1,1),\\
	\tilde{a}_{2,2,2,2} =& -2\eta_6,
\end{align*}
where $\eta_1,\dots, \eta_6\in \R$.
This implies that
\begin{align*}
	\frac{d}{dt}\mathcal{H}(\vec{a})=&
	\sum_{j_1,j_2,j_3,j_4 \in \{1,2\}}
	\tilde{a}_{j_1,j_2,j_3,j_4} \mathcal{Q}_{j_1,j_2,j_3,j_4}^{(2)} \\
	=&
	-2 \Re \int 
	 \begin{bmatrix} \ol{\partial_x^3u_1} & \ol{\partial_x^3u_2} \end{bmatrix} 
\begin{bmatrix}
\eta_1 & 2\eta_2 &
\eta_2 & 2\eta_3 &\eta_4 & \eta_5 \\
\eta_2 & 2\eta_3 &
\eta_4 & 2\eta_5 &\eta_5 & \eta_6 \\
\end{bmatrix}
{\bf F}
dx
	= -2	\sum_{j=1}^6 \eta_j g_j .
\end{align*}
This completes the proof of the necessity part.

We turn to the sufficiency.
To prove it, let us
derive identities 
for $g_j$. 
\begin{subequations}\label{E:gjform}
One sees from \eqref{E:quadsym}, \eqref{E:quadcond}, and
\eqref{E:dG} that
the solution (i) given in Proposition \ref{P:P2} provides us the identity
\begin{align*}
	0=& 3(\mathcal{Q}^{(1)}_{1,1,1,1}+ \mathcal{Q}^{(2)}_{1,1,1,1})
	-4 \mathcal{Q}^{(2)}_{1,1,1,1}
	= 3\(\dot{\mathcal{G}}_{1,1,1,1} - \mathcal{S}_{1,1,1,1}\) -4 \mathcal{Q}^{(2)}_{1,1,1,1}.
\end{align*}
Thanks to \eqref{E:LGrep} and \eqref{E:gjdef},
this reads as
\begin{equation}\label{E:g1form}
	-2g_1 
	= -\dot{\mathcal{L}_1} +\frac32 \mathcal{S}_{1,1,1,1}.
\end{equation}
By symmetry, the solution (ii) gives us the relation
\begin{equation}\label{E:g6form}
	-2g_6 
	= -\dot{\mathcal{L}_6} 
	+\frac32 \mathcal{S}_{2,2,2,2}.
\end{equation}

By \eqref{E:dG}, the solution (iii) corresponds to the identity
\begin{align*}
	0 =& 6(\mathcal{Q}^{(1)}_{2,1,1,1}+\mathcal{Q}^{(2)}_{2,1,1,1})+3(\mathcal{Q}^{(1)}_{1,1,2,1}+\mathcal{Q}^{(2)}_{1,1,2,1})+3(\mathcal{Q}^{(1)}_{1,1,1,2}+\mathcal{Q}^{(2)}_{1,1,1,2})\\
	&- 4(2\mathcal{Q}^{(2)}_{2,1,1,1}+ \mathcal{Q}^{(2)}_{1,1,2,1}+\mathcal{Q}^{(2)}_{1,1,1,2}) \\
	=& 3(2\dot{\mathcal{G}}_{2,1,1,1} + \dot{\mathcal{G}}_{1,1,2,1} + \dot{\mathcal{G}}_{1,1,1,2}) - 3(2\mathcal{S}_{2,1,1,1}+\mathcal{S}_{1,1,2,1}+\mathcal{S}_{1,1,1,2})
- 4g_2,
\end{align*}
by means of \eqref{E:gjdef}.
Here, an integration by parts shows
$2\mathcal{G}_{2,1,1,1} = \mathcal{G}_{1,1,2,1} + \mathcal{G}_{1,1,1,2}$
for all $t$ and so
\[
	2\dot{\mathcal{G}}_{2,1,1,1} = \dot{\mathcal{G}}_{1,1,2,1} + \dot{\mathcal{G}}_{1,1,1,2}
\]
holds.
Hence, 
we see from \eqref{E:LGrep} that
\begin{equation}\label{E:g2form}
	-2g_2 = - \dot{\mathcal{L}_2}+
	\frac32(2\mathcal{S}_{2,1,1,1}+\mathcal{S}_{1,1,2,1}+\mathcal{S}_{1,1,1,2}).
\end{equation}
By symmetry, the solution (v) implies that
\begin{equation}\label{E:g5form}
	-2g_5 = - \dot{\mathcal{L}_5}-
	\frac34(2\mathcal{S}_{1,2,2,2}+\mathcal{S}_{2,2,1,2}+\mathcal{S}_{2,2,2,1}).
\end{equation}

We next consider the solution (vii).
The solution gives us
\begin{align*}
	0=& 6( \mathcal{Q}^{(1)}_{1,2,1,2}+\mathcal{Q}^{(2)}_{1,2,1,2})+6(\mathcal{Q}^{(1)}_{1,2,2,1}+\mathcal{Q}^{(2)}_{1,2,2,1} ) - 8(\mathcal{Q}^{(2)}_{1,2,1,2}+\mathcal{Q}^{(2)}_{1,2,2,1}) \\
	=& 6(\dot{\mathcal{G}}_{1,2,1,2} - \mathcal{S}_{1,2,1,2}) +6( \dot{\mathcal{G}}_{1,2,2,1} - \mathcal{S}_{1,2,2,1}) - 4g_3
\end{align*}
together with \eqref{E:gjdef}.
This reads as
\begin{equation}\label{E:g3form}
	-2g_3 = -\dot{\mathcal{L}_3} + 3 (\mathcal{S}_{1,2,1,2}+\mathcal{S}_{1,2,2,1}).
\end{equation}
The solution (viii) implies that
\begin{align*}
	0 = &3( \mathcal{Q}^{(1)}_{1,1,2,2}+\mathcal{Q}^{(2)}_{1,1,2,2})+3(\mathcal{Q}^{(1)}_{2,2,1,1}+\mathcal{Q}^{(2)}_{2,2,1,1} ) - 4(\mathcal{Q}^{(2)}_{1,1,2,2}+\mathcal{Q}^{(2)}_{2,2,1,1}) \\
	=& 3(\dot{\mathcal{G}}_{1,1,2,2} - \mathcal{S}_{1,1,2,2}) +3( \dot{\mathcal{G}}_{2,2,1,1} - \mathcal{S}_{2,2,1,1}) - 4g_4.
\end{align*}
This reads as
\begin{equation}\label{E:g4form}
	-2g_4 = -\dot{\mathcal{L}_4} + \frac32 (\mathcal{S}_{1,1,2,2}+\mathcal{S}_{2,2,1,1}).
\end{equation}
\end{subequations}
To prove the sufficiency part, we suppose that there exists $(\eta_1,\dots,\eta_6) \in \R^6$ such that
\[
	\frac{d}{dt}\mathcal{H}(\vec{a})
	= \sum_{j=1}^6 \eta_j (-2g_j)
\]
holds. Then, we see from \eqref{E:gjform} that
\[
	\frac{d}{dt} \mathcal{H}(\vec{a})
	= -\frac{d}{dt} \( \sum_{j=1}^6
	\eta_j \mathcal{L}_j \) + (\text{sextic term}).
\]	
Hence, by letting ${\bf k}$ so that
\[
	\sum_{j_1,j_2,j_3,j_4 \in \{1,2\}}
	k_{j_1,j_2,j_3,j_4} \mathcal{G}_{j_1,j_2,j_3,j_4} = \sum_{j=1}^6 \eta_j \mathcal{L}_j,
\]
we see that
\[
	\frac{d}{dt} \mathcal{K}(\vec{a},{\bf k}) = (\text{sextic term}).
\]
This implies that $\frac{d}{dt} \mathcal{K}(\vec{a},{\bf k})$ does not have quartic part for this choice of ${\bf k}$.
The sufficiency part is proved.
\end{proof}

\subsection{Proof of Theorem \ref{T:cancel4}}

We are now ready to complete the first step of the proof of Theorem \ref{T:Kcond}.
\begin{proof}[Proof of Theorem \ref{T:cancel4}]
Fix $\vec{a} =\ltrans{(a_1,a_2,a_3)}\in \R^3$.
By Proposition \ref{P:P2} and \eqref{E:etajgj},
the quartic part of $\frac{d}{dt} \mathcal{K}(\vec{a},{\bf k})$ is zero for all solution if and only if there exists $(\eta_1,\dots,\eta_6)\in \R^6$ such that
\begin{equation}\label{E:cancel4pf1}
	\frac{d}{dt} \mathcal{H}(\vec{a})({\bf u}(t))
	= -2  \Re \int 
	 \begin{bmatrix} \ol{\partial_x^3u_1} & \ol{\partial_x^3u_2} \end{bmatrix} 
\begin{bmatrix}
\eta_1 & 2\eta_2 &
\eta_2 & 2\eta_3 &\eta_4 & \eta_5 \\
\eta_2 & 2\eta_3 &
\eta_4 & 2\eta_5 &\eta_5 & \eta_6 \\
\end{bmatrix}
{\bf F}
dx.
\end{equation}
On the other hand, a direct computation shows that  \eqref{E:L1} implies
\[
	\frac{d}{dt} \mathcal{H}(\vec{a})({\bf u}(t))
	= -2  \Re \int 
	 \begin{bmatrix} \ol{\partial_x^3u_1} & \ol{\partial_x^3u_2} \end{bmatrix} 
\begin{bmatrix}a_1 & a_2 \\ a_2 & a_3 \end{bmatrix} \begin{bmatrix}
\lambda_1 & \lambda_2 &
\lambda_3 & \lambda_4 &\lambda_5 & \lambda_6 \\
\lambda_7 & \lambda_8 &
\lambda_9 & \lambda_{10} &\lambda_{11} & \lambda_{12} \\
\end{bmatrix}{\bf F}
dx.
\]
Hence, the above necessary and sufficient condition is nothing but
the solvability of \eqref{E:etaeq}.
Thanks to Lemma \ref{L:PE}, this is equivalent to $\vec{a}\in W$.

Further, if $\vec{a} \in W$
then \eqref{E:cancel4pf1} is satisfied
with the solution $(\eta_1,\dots,\eta_6)\in \R^6$ to the equation \eqref{E:etaeq}.
Then, by mimicking the proof of the sufficiency part of Proposition \ref{P:P2}, one sees that
$\mathcal{K}(\vec{a},{\bf k})$ is of the form \eqref{E:Kform}.
\end{proof}

\section{Cancellation of sextic terms}\label{S:6}

In this section, we complete the proof of Theorem \ref{T:Kcond} by proving Theorem \ref{T:cancel6}.

\subsection{Sextic part corresponds to $\frac{d}{dt} \mathcal{K}(\vec{a},{\bf k})$ given in \eqref{E:Kform}}

The first step of the proof of Theorem \ref{T:cancel6} is to obtain the precise description of the sextic part of contained in $\frac{d}{dt} \mathcal{K}(\vec{a},{\bf k})$ given in \eqref{E:Kform}.
This is already obtained in the proof of Theorem \ref{T:cancel4}.
Let us recall it.
\begin{lemma}
Suppose $\Lambda\in \R^{12}$ and
$\vec{a} \in \R^3$ satisfy $\vec{a} \in W$.
Let $\{ \eta_k\}_{k=1}^6 \in \R^6$ be a solution to \eqref{E:etaeq}.
Then,
\begin{equation}\label{E:Kdot}
	\frac{d}{dt} \mathcal{K} (\vec{a},{\bf k})  = 2\sum_{j=1}^6 \eta_j h_j
\end{equation}
holds
for any solution ${\bf u} \in C(I;(H^\infty)^2)$ to \eqref{E:sys},
where $h_j$ is given as follows:
\begin{equation}\label{E:hjdef}
\begin{aligned}
	h_1&=  3\Re \int_\R \ol{|u_1|^2 \partial_x u_1} F_1 dx,\\
	h_2&=3\Re \int_{\R} (u_2\ol{u_1} \ol{\partial_x u_1} +{u_1}\ol{u_2}\ol{\partial_x u_1}+|u_1|^2 \ol{\partial_x u_2})F_1 dx+ 3\Re \int_{\R} |u_1|^2\ol{\partial_x u_1}F_2,\\
	h_3&=3 \Re \int_{\R} (|u_2|^2\ol{ \partial_x u_1} + \ol{u_1} u_2 \ol{\partial_x u_2}) F_1 dx
	+ 3\Re \int_{\R} (|u_1|^2\ol{ \partial_x u_2} + \ol{u_2} u_1 \ol{\partial_x u_1}) F_2 dx,\\
	h_4&=3 \Re \int_{\R}  u_1\ol{u_2} \ol{\partial_x u_2} F_1 dx
	+  3 \Re \int_{\R} u_2\ol{u_1} \ol{\partial_x u_1} F_2 dx,\\
	h_5&=3 \Re \int_{\R} |u_2|^2\ol{\partial_x u_2}F_1dx+ 3\Re \int_{\R} (u_1\ol{u_2} \ol{\partial_x u_2} +{u_2}\ol{u_1}\ol{\partial_x u_2}+|u_2|^2\ol{\partial_x u_1})F_2 dx,\\
	h_6&= 3\Re \int_\R |u_2|^2 \ol{ \partial_x u_2} F_2 dx.
\end{aligned}
\end{equation}
\end{lemma}
\begin{proof}
As seen in the proof of Theorem \ref{T:cancel4}, under the assumption $\vec{a} \in W$,
we have
\[
	\frac{d}{dt} \mathcal{H} (\vec{a})
	= \sum_{j=1}^6 \eta_j(-2 g_j),
\]
where $\{ g_j \}_{j=1}^6$ is quartic terms given in Proposition \ref{P:P2} and $\{\eta_j\}_{j=1}^6$ is a solution to \eqref{E:etaeq}.

We see from \eqref{E:gjform} that the right hand side is written as
\[
	\sum_{j=1}^6 \eta_j(-2 g_j)
	= - \frac{d}{dt} \sum_{j=1}^6 \eta_j \mathcal{L}_j + \sum_{j=1}^6 \eta_j (2h_j)
\]
by introducing suitable sextic terms $h_j$.
Let us observe that 
$h_j$ takes the form in the statement.
We see from \eqref{E:g1form} and integration by parts that
\begin{align*}
	h_1=\frac34 \mathcal{S}_{1,1,1,1}
	=&  3\Re \int_\R |u_1|^2 \ol{ \partial_x u_1} F_1 dx.
\end{align*}
By the symmetry, it follows from  \eqref{E:g6form} that
\[
	h_6=\frac34 \mathcal{S}_{2,2,2,2}= 3\Re \int_\R |u_2|^2 \ol{ \partial_x u_2} F_2 dx.
\]

Similarly, we see from \eqref{E:g2form} that
\begin{align*}
	h_2=&\frac34(2\mathcal{S}_{2,1,1,1}+\mathcal{S}_{1,1,2,1}+ \mathcal{S}_{1,1,1,2})\\
	=& 3 \Re \int_{\R} (u_2\ol{u_1} \ol{\partial_x u_1} +{u_1}\ol{u_2}\ol{\partial_x u_1}+|u_1|^2 \ol{\partial_x u_2})F_1 dx+ 3 \Re \int_{\R} |u_1|^2\ol{\partial_x u_1}F_2dx.
\end{align*}
By the symmetry, \eqref{E:g5form} implies that
\begin{align*}
	h_5=&\frac34(2\mathcal{S}_{1,2,2,2}+\mathcal{S}_{2,2,1,2}+ \mathcal{S}_{2,2,2,1})\\
	=&3 \Re \int_{\R} |u_2|^2\ol{\partial_x u_2}F_1dx + 3\Re \int_{\R} (u_1\ol{u_2} \ol{\partial_x u_2} +{u_2}\ol{u_1}\ol{\partial_x u_2}+|u_2|^2 \ol{\partial_x u_1})F_2 dx.
\end{align*}

It follows from \eqref{E:g3form} that
\begin{align*}
	h_3=& \frac32(\mathcal{S}_{1,2,1,2}+ \mathcal{S}_{1,2,2,1}) \\
	=& 3 \Re \int_{\R} (|u_2|^2\ol{ \partial_x u_1} + \ol{u_1} u_2 \ol{\partial_x u_2}) F_1 dx
	+ 3 \Re \int_{\R} (|u_1|^2\ol{ \partial_x u_2} + \ol{u_2} u_1 \ol{\partial_x u_1}) F_2 dx.
\end{align*}
Finally, we see \eqref{E:g4form} that
\begin{align*}
	h_4=& \frac34(\mathcal{S}_{1,1,2,2}+ \mathcal{S}_{2,2,1,1}) 
	= 3 \Re \int_{\R}  u_1\ol{u_2} \ol{\partial_x u_2} F_1 dx
	+  3 \Re \int_{\R} u_2\ol{u_1} \ol{\partial_x u_1} F_2 dx.
\end{align*}
This completes the proof.
\end{proof}

The right hand siede of \eqref{E:Kdot} is written as the following form:
\begin{equation}\label{E:Nform}
	\sum_{j=1}^3 \gamma^{(5)}_j
	\mathcal{N}^{(5)}_j +
	\sum_{j=1}^5 \gamma^{(4)}_j
	\mathcal{N}^{(4)}_j +
	\sum_{j=1}^6 \gamma^{(3)}_j
	\mathcal{N}^{(3)}_j 
	+
	\sum_{j=1}^5 \gamma^{(2)}_j
	\mathcal{N}^{(2)}_j +
	\sum_{j=1}^3 \gamma^{(1)}_j
	\mathcal{N}^{(1)}_j ,
\end{equation}
where coefficients denoted by $\gamma^{(k)}_j$ are real and hexalinear functionals denoted by $\mathcal{N}^{(k)}_j$
are given as follows:
The functionals which have five entries of $u_1$ are 
\[
	\mathcal{N}^{(5)}_1 = \frac13 \Re \int (\partial_x \ol{u_1}^3) u_1^2 u_2 dx, \quad
	\mathcal{N}^{(5)}_2 = \frac12 \Re \int  \ol{u_1}^3 (\partial_x u_1^2) u_2 dx, \quad
	\mathcal{N}^{(5)}_3= \Re \int  \ol{u_1}^3  u_1^2 \partial_x u_2 dx.
\]
The following are quartic in $u_1$:
\[
	\mathcal{N}^{(4)}_1 = \frac13 \Re \int (\partial_x \ol{u_1}^3)  u_2^2 u_1dx, \quad
	\mathcal{N}^{(4)}_2 =  \frac12 \Re \int  \ol{u_1}^3 (\partial_x u_2^2) u_1 dx,  \quad
\mathcal{N}^{(4)}_3 = \Re \int  \ol{u_1}^3 u_2^2\partial_xu_1 dx,
\]
\[
	\mathcal{N}^{(4)}_4 = \frac14 \Re \int (\partial_x |u_1|^4) |u_2|^2 dx, \quad
	\mathcal{N}^{(4)}_5 =  \frac12 \Re \int  |u_1|^4 \partial_x |u_2|^2 dx.
\]
The functionals cubic in $u_1$ are
\[
	\mathcal{N}^{(3)}_1 = \frac12 \Re \int (\partial_x u_1^2) \ol{u_1} u_2^2 \ol{u_2} dx, \quad
	\mathcal{N}^{(3)}_2 =  \Re \int  u_1^2 (\partial_x  \ol{u_1}) u_2^2 \ol{u_2} dx,
\]
\[
	\mathcal{N}^{(3)}_3 = \frac12 \Re \int u_1^2 \ol{u_1} (\partial_x  u_2^2) \ol{u_2} dx, 	\quad
	\mathcal{N}^{(3)}_4 = \Re \int u_1^2 \ol{u_1} u_2^2 \partial_x  \ol{u_2} dx, 	
\]
\[
	\mathcal{N}^{(3)}_5 = \frac13 \Re \int (\partial_x u_1^3) \ol{u_2}^3 dx, \quad
	\mathcal{N}^{(3)}_6 =  \frac13 \Re \int  u_1^3 \partial_x \ol{u_2}^3 dx.
\]
The functinals quadratic in $u_1$ are
\[
	\mathcal{N}^{(2)}_1 = \frac13 \Re \int (\partial_x \ol{u_2}^3) u_1^2 u_2 dx, \quad
	\mathcal{N}^{(2)}_2 = \frac12 \Re \int  \ol{u_2}^3 (\partial_xu_1^2) u_2 dx, \quad
\mathcal{N}^{(2)}_3 = \Re \int  \ol{u_2}^3 u_1^2 \partial_x u_2 dx, 	
\]
\[
	\mathcal{N}^{(2)}_4 = \frac14 \Re \int (\partial_x |u_2|^4) |u_1|^2 dx, \quad
	\mathcal{N}^{(2)}_5 =  \frac12 \Re \int  |u_2|^4 \partial_x |u_1|^2 dx .
\]
Finally, the rest is the functionals which are linear in $u_1$:
\[
	\mathcal{N}^{(1)}_1 = \frac13 \Re \int (\partial_x \ol{u_2}^3) u_2^2 u_1 dx, \quad
	\mathcal{N}^{(1)}_2 = \frac12 \Re \int  \ol{u_2}^3 (\partial_x u_2^2) u_1 dx, \quad
	\mathcal{N}^{(1)}_3= \Re \int  \ol{u_2}^3  u_2^2 \partial_x u_1 dx.
\]
We have the following.
\begin{lemma}
Let $\mathcal{N}$ be a hexalinear functional of the form \eqref{E:Nform}.
$\mathcal{N}=0$ holds for any $(u_1,u_2) \in (H^\infty)^2$ if and only if 
\begin{subequations}\label{E:gammajcond}
\begin{equation}\label{E:gammagcond1}
	(\gamma^{(5)}_1,\gamma^{(5)}_2,\gamma^{(5)}_3) ,(\gamma^{(4)}_1,\gamma^{(4)}_2,\gamma^{(4)}_3) ,(\gamma^{(2)}_1,\gamma^{(2)}_2,\gamma^{(2)}_3) ,(\gamma^{(1)}_1,\gamma^{(1)}_2,\gamma^{(1)}_3) \in \Span
		\left\{ 
		(3,2,1)\right\},
\end{equation}
\begin{equation}\label{E:gammagcond2}
	(\gamma^{(4)}_4,\gamma^{(4)}_5) ,(\gamma^{(2)}_4,\gamma^{(2)}_5) \in \Span
		\left\{ 
		(2,1)\right\},
\end{equation}
\begin{equation}\label{E:gammagcond3}
	(\gamma^{(3)}_1,\gamma^{(3)}_2 ,\gamma^{(3)}_3,\gamma^{(3)}_4) \in \Span
		\left\{ 
		(2,1,2,1)\right\},
\end{equation}
and
\begin{equation}\label{E:gammagcond4}
	\gamma^{(3)}_5=\gamma^{(3)}_6
\end{equation}
\end{subequations}
hold.
\end{lemma}
\begin{proof}
The if-part is obvious by definition of functionals. Hence, we shall focus on the only-if-part.
Suppose that $\mathcal{N}=0$ holds for all $(u_1,u_2) \in (H^\infty)^2$.
By substituting ${\bf u}_\eps = (\eps\phi_1,\phi_2) \in (H^\infty)^2$ to $\mathcal{N}$ and comparing coefficients of resulting polynomial in $\eps$, we see that
\begin{equation}\label{E:gammajpf1}
	\sum_{j=1}^{J_k} \gamma^{(k)}_j
	\mathcal{N}^{(k)}_j(\psi_1,\psi_2) =0
\end{equation}
for any $(\psi_1,\psi_2)\in (H^\infty)^2$, where $J_1=J_5=3$,
$J_2=J_4=5$, and $J_3=6$.
Further, since
\[
	\sum_{j=1}^{J_k} \gamma^{(k)}_j
	\mathcal{N}^{(k)}_j(\psi_1,e^{i\theta}\psi_2) 
	=0	
\]
for any $(\psi_1,\psi_2)\in (H^\infty)^2$ and $\theta\in \R$, we see from its Fourier cosine series with respect to $\theta$
that
\begin{equation}\label{E:gammajpf2}
	\sum_{j=1}^{3} \gamma^{(4)}_j
	\mathcal{N}^{(4)}_j(\psi_1,\psi_2) =
	\sum_{j=4}^{5} \gamma^{(4)}_j
	\mathcal{N}^{(4)}_j(\psi_1,\psi_2) =0,
\end{equation}
\begin{equation}\label{E:gammajpf3}
	\sum_{j=1}^{4} \gamma^{(3)}_j
	\mathcal{N}^{(3)}_j(\psi_1,\psi_2) =
	\sum_{j=5}^{6} \gamma^{(3)}_j
	\mathcal{N}^{(3)}_j(\psi_1,\psi_2) =0,
\end{equation}
and
\begin{equation}\label{E:gammajpf4}
	\sum_{j=1}^{3} \gamma^{(2)}_j
	\mathcal{N}^{(2)}_j(\psi_1,\psi_2) =
	\sum_{j=4}^{5} \gamma^{(2)}_j
	\mathcal{N}^{(2)}_j(\psi_1,\psi_2) =0
\end{equation}
for any $(\psi_1,\psi_2)\in (H^\infty)^2$.

Note that $\{\mathcal{N}^{(5)}_1, \mathcal{N}^{(5)}_3\}$ is linear independent.
Indeed, suppose that
$\gamma_1 \mathcal{N}^{(5)}_1+ \gamma_3\mathcal{N}^{(5)}_3 =0$.
Then, substituting $(\psi_1,\psi_2)
=(1,e^{-x^2}),(e^{-x^2},1)$ with approximation, we have $\gamma_1=\gamma_3=0$.
By means of integration by parts,
we see from \eqref{E:gammajpf1} for $k=5$ that
\[
	(\gamma_1^{(5)}-\tfrac32 \gamma_2^{(5)}) \mathcal{N}^{(5)}_1
	+ (\gamma_3^{(5)}-\tfrac12 \gamma_2^{(5)})
	\mathcal{N}^{(5)}_3 =0.
\]
Hence, $\gamma_1^{(5)}-\tfrac32 \gamma_2^{(5)}=\gamma_3^{(5)}-\tfrac12 \gamma_2^{(5)}=0$, which implies $(\gamma_1^{(5)}, \gamma_2^{(5)},\gamma_3^{(5)})\in \Span \{(3,2,1)\}$.
A similar argument shows that
the rest of \eqref{E:gammagcond1}
follows from \eqref{E:gammajpf1} for $k=1$, \eqref{E:gammajpf2}, and \eqref{E:gammajpf4}. 

By the fact that $\mathcal{N}^{(4)}_4$, $\mathcal{N}^{(2)}_4$, and $\mathcal{N}^{(3)}_5$ are nontrivial functionals,
 \eqref{E:gammagcond2} and
\eqref{E:gammagcond4} follow from 
\eqref{E:gammajpf2}, \eqref{E:gammajpf3},
 and \eqref{E:gammajpf4} by integration by parts. 
 
Finally, to prove \eqref{E:gammagcond3}, we show the linear independence of $\{\mathcal{N}^{(3)}_1,\mathcal{N}^{(3)}_2,\mathcal{N}^{(3)}_3\}$.
Suppose that
$\gamma_1\mathcal{N}^{(3)}_1+\gamma_2 \mathcal{N}^{(3)}_2+\gamma_3\mathcal{N}^{(3)}_3=0$.
We substitute $(\psi_1,\psi_2)=(1,ie^{-x^2+ix})$ by approximation to obtain $\gamma_3=0$.
We next substitute $(\psi_1,\psi_2)=(e^{-(1+i) x}, e^{-x^2+i x}),(e^{-(1+i) x}, ie^{-x^2+i x})$ by approximation to obtain $\gamma_1= \gamma_2=0$.
Hence, the linear dependence holds.
By integration by parts, we see from \eqref{E:gammajpf3} that
\[
	(\gamma^{(3)}_1-2\gamma^{(3)}_4)\mathcal{N}^{(3)}_1+(\gamma^{(3)}_2-\gamma^{(3)}_4) \mathcal{N}^{(3)}_2+(\gamma^{(3)}_3-2\gamma^{(3)}_4)\mathcal{N}^{(3)}_3=0
\]
and hence we have
$\gamma^{(3)}_1-2\gamma^{(3)}_4=
\gamma^{(3)}_2-\gamma^{(3)}_4=
\gamma^{(3)}_3-2\gamma^{(3)}_4=0$
by the linear independence.
Thus, we have \eqref{E:gammagcond3}.
\end{proof}

\subsection{Proof of Theorem \ref{T:cancel6}}
We prove Theorem \ref{T:cancel6}.
\begin{proof}
Thanks to \eqref{E:Kdot}, under the assumption $\vec{a} \in W$, 
$\mathcal{K}(\vec{a},{\bf k})$ of the form \eqref{E:Kform} becomes a conserved quantity if and only if $\sum_{j=1}^6\eta_j h_j = 0$ holds for all pairs of functions ${\bf u} = (u_1,u_2) \in (H^\infty)^2$.
We first note that
\begin{align*}
	\frac43 \sum_{j=1}^6
	\eta_j h_j =&
	\begin{bmatrix}
	\eta_1&
	\eta_2 &
	\eta_2 &
	\eta_2 &
	\eta_3 &
	\eta_3 &
	\eta_4 &
	\eta_5
	\end{bmatrix}
	\Re \int_\R
	\vec{T}
	F_1dx\\
	&+
	\begin{bmatrix}
	\eta_2&
	\eta_3 &
	\eta_3 &
	\eta_4 &
	\eta_5 &
	\eta_5 &
	\eta_5 &
	\eta_6
	\end{bmatrix}
	\Re \int_\R
	\vec{T}
	F_2dx
\end{align*}
holds, where
\[
	\vec{T}
	= 	\begin{bmatrix}
	|u_1|^2 \ol{ \partial_x u_1} \\
	{u_1}\ol{u_2}\ol{\partial_x u_1}\\
	|u_1|^2 \ol{ \partial_x u_2} \\
	u_2\ol{u_1} \ol{\partial_x u_1}\\
	\ol{u_1} u_2 \ol{\partial_x u_2}\\
	|u_2|^2\ol{ \partial_x u_1}\\
	u_1\ol{u_2} \ol{\partial_x u_2} \\
	|u_2|^2\ol{\partial_x u_2}\\
	\end{bmatrix}.
\]
A direct computation shows
\begin{align*}
	\Re \int_\R \vec{T} |u_1|^2 u_1 dx
	&= \ltrans{\begin{bmatrix}
	0&\mathcal{N}^{(5)}_2&\mathcal{N}^{(5)}_3&\mathcal{N}^{(5)}_1&
	\mathcal{N}^{(4)}_5&\mathcal{N}^{(4)}_4&\mathcal{N}^{(4)}_2 & \mathcal{N}^{(3)}_3
	\end{bmatrix}} , \\
	\Re \int_\R \vec{T} |u_1|^2 u_2 dx
	&=
	\ltrans{\begin{bmatrix}
	\mathcal{N}^{(5)}_1&\mathcal{N}^{(4)}_4&\mathcal{N}^{(4)}_5&\mathcal{N}^{(4)}_1&
	\mathcal{N}^{(3)}_4&\mathcal{N}^{(3)}_1&\mathcal{N}^{(3)}_3 & \mathcal{N}^{(2)}_4
	\end{bmatrix}}, \\
	\Re \int_\R \vec{T} u_1^2 \ol{u_2} dx
	&=
	\ltrans{\begin{bmatrix}
	\mathcal{N}^{(5)}_2&\mathcal{N}^{(4)}_3&\mathcal{N}^{(4)}_2&\mathcal{N}^{(4)}_4&
	\mathcal{N}^{(3)}_3&\mathcal{N}^{(3)}_2&\mathcal{N}^{(3)}_6 & \mathcal{N}^{(2)}_1
	\end{bmatrix}}, \\
	\Re \int_\R \vec{T} |u_2|^2 u_1 dx
	&=
	\ltrans{\begin{bmatrix}
	\mathcal{N}^{(4)}_4&\mathcal{N}^{(3)}_2&\mathcal{N}^{(3)}_3&\mathcal{N}^{(3)}_1&
	\mathcal{N}^{(2)}_4&\mathcal{N}^{(2)}_5&\mathcal{N}^{(2)}_1 & \mathcal{N}^{(1)}_1
	\end{bmatrix}}, \\
	\Re \int_\R \vec{T} u_2^2 \ol{u_1}  dx
	&=
	\ltrans{\begin{bmatrix}
	\mathcal{N}^{(4)}_1&\mathcal{N}^{(3)}_1&\mathcal{N}^{(3)}_4&\mathcal{N}^{(3)}_5&
	\mathcal{N}^{(2)}_3&\mathcal{N}^{(2)}_2&\mathcal{N}^{(2)}_4 & \mathcal{N}^{(1)}_2
	\end{bmatrix}}, \\
	\Re \int_\R \vec{T}|u_2|^2 u_2 dx
	&=
	\ltrans{\begin{bmatrix}
	\mathcal{N}^{(3)}_1&\mathcal{N}^{(2)}_5&\mathcal{N}^{(2)}_4&\mathcal{N}^{(2)}_2&
	\mathcal{N}^{(1)}_2&\mathcal{N}^{(1)}_3&\mathcal{N}^{(1)}_1 & 0
	\end{bmatrix}}.
\end{align*}

\begin{subequations}\label{E:cancel6cond}
We look for the condition for the cancellation of each order of $u_1$ of the terms in
$\sum_{j=1}^6 \eta_j h_j$.
The terms which is quintic with respect $u_1$ are
\begin{align*}
		&\(
		\lambda_1 \ltrans{\begin{bmatrix}
		\eta_2 \\ \eta_2 \\ \eta_2 
		\end{bmatrix}}
		+ \lambda_7 \ltrans{\begin{bmatrix}
		\eta_3 \\  \eta_3 \\  \eta_4
		\end{bmatrix}}
		\)
		\begin{bmatrix}
		\mathcal{N}^{(5)}_2\\ \mathcal{N}^{(5)}_3\\ \mathcal{N}^{(5)}_1
		\end{bmatrix} 
		+\(
		\lambda_2 \eta_1 
		+ \lambda_8 \eta_2
		\) \mathcal{N}^{(5)}_1
		+\(
		\lambda_3\eta_1 +
	 \lambda_9\eta_2
		\) \mathcal{N}^{(5)}_2 \\
	&=
	\ltrans{\begin{bmatrix}
		\lambda_1 \eta_2 +\lambda_7 \eta_4
		+\lambda_2 \eta_1+\lambda_8\eta_2 \\
		\lambda_1  \eta_2 +\lambda_7 \eta_3+\lambda_3 \eta_1 + \lambda_9 \eta_2\\
		\lambda_1\eta_2+\lambda_7 \eta_3 
		\end{bmatrix}}
	\begin{bmatrix}
		\mathcal{N}^{(5)}_1 \\ \mathcal{N}^{(5)}_2\\ \mathcal{N}^{(5)}_3
		\end{bmatrix} .
\end{align*}
In view of \eqref{E:gammagcond1},
this term vanishes if and only if
\[
	\begin{bmatrix}
		\lambda_1 \eta_2 +\lambda_7 \eta_4
		+\lambda_2 \eta_1+\lambda_8\eta_2 \\
		\lambda_1  \eta_2 +\lambda_7 \eta_3+\lambda_3 \eta_1 + \lambda_9 \eta_2\\
		\lambda_1\eta_2+\lambda_7 \eta_3 
	\end{bmatrix} \in \Span
		\left\{ 
		\begin{bmatrix}
		3 \\ 2 \\ 1 
		\end{bmatrix}
		\right\}.
\]
This is reformulated in a matrix form as follows:
\begin{equation}
	\begin{bmatrix}
	\lambda_2&-2\lambda_1+\lambda_8&-3\lambda_7&\lambda_7&0&0\\
	\lambda_3& -\lambda_1 + \lambda_9&-\lambda_7&0&0&0
	\end{bmatrix}
	\begin{bmatrix}
	\eta_1 \\ \eta_2 \\ \eta_ 3 \\
	\eta_ 4 \\ \eta_5 \\ \eta_6
	\end{bmatrix}
	= \begin{bmatrix} 0\\0 \end{bmatrix}.
\end{equation}

Let us next consider the terms which are quartic in $u_1$:
\begin{align*}
		&\(
		\lambda_1 \ltrans{\begin{bmatrix}
		\eta_3 \\ \eta_3 \\ \eta_4 
		\end{bmatrix}}
		+ \lambda_7 \ltrans{\begin{bmatrix}
		\eta_5 \\ \eta_5 \\ \eta_5
		\end{bmatrix}}
		\)
		\begin{bmatrix}
		\mathcal{N}^{(4)}_5\\ \mathcal{N}^{(4)}_4\\ \mathcal{N}^{(4)}_2
	\end{bmatrix} 
		+\(
		\lambda_2 \ltrans{\begin{bmatrix}
		\eta_2 \\ \eta_2 \\ \eta_2 
		\end{bmatrix}}
		+ \lambda_8 \ltrans{\begin{bmatrix}
		\eta_3 \\  \eta_3 \\  \eta_4
		\end{bmatrix}}
		\)
		\begin{bmatrix}
		\mathcal{N}^{(4)}_4 \\ \mathcal{N}^{(4)}_5 \\ \mathcal{N}^{(4)}_1
		\end{bmatrix} \\
		&+\(
		\lambda_3 \ltrans{\begin{bmatrix}
		\eta_2 \\ \eta_2 \\ \eta_2 
		\end{bmatrix}}
		+ \lambda_9 \ltrans{\begin{bmatrix}
		\eta_3 \\  \eta_3 \\ \eta_4
		\end{bmatrix}}
		\)
		\begin{bmatrix}
		\mathcal{N}^{(4)}_3\\ \mathcal{N}^{(4)}_2\\ \mathcal{N}^{(4)}_4\end{bmatrix} 
		+\(
		\lambda_4 \eta_1 
		+ \lambda_{10} \eta_2
		\)
	\mathcal{N}^{(4)}_4 
		+\(
		\lambda_5\eta_1 +
	\lambda_{11}\eta_2
		\)
		\mathcal{N}^{(4)}_1 \\
	=&	\ltrans{\begin{bmatrix}
		\lambda_2\eta_2+\lambda_8 \eta_4 +\lambda_5\eta_1 +
	\lambda_{11}\eta_2\\
		\lambda_1  \eta_4 +\lambda_7 \eta_5+\lambda_3 \eta_2 + \lambda_9 \eta_3\\
		\lambda_3\eta_2 + \lambda_9 \eta_3
		\end{bmatrix}}
	\begin{bmatrix}
	\mathcal{N}^{(4)}_1 \\ \mathcal{N}^{(4)}_2 \\ \mathcal{N}^{(4)}_3
	\end{bmatrix} \\
	&+
	\ltrans{\begin{bmatrix}
		\lambda_1\eta_3+\lambda_7 \eta_5+ \lambda_2\eta_2 + \lambda_8\eta_3+  \lambda_3 \eta_2 + \lambda_9 \eta_4+\lambda_4 \eta_1 
		+ \lambda_{10} \eta_2\\
			\lambda_1  \eta_3 +\lambda_7 \eta_5+\lambda_2\eta_2 + \lambda_8\eta_3
		\end{bmatrix}}
	\begin{bmatrix}
	\mathcal{N}^{(4)}_4\\
	\mathcal{N}^{(4)}_5
	\end{bmatrix}.
\end{align*}
One sees from \eqref{E:gammajcond} that this quantity is identically zero if and only if
\[
	\begin{bmatrix}
		\lambda_2\eta_2+\lambda_8 \eta_4 +\lambda_5\eta_1 +
	\lambda_{11}\eta_2\\
		\lambda_1  \eta_4 +\lambda_7 \eta_5+\lambda_3 \eta_2 + \lambda_9 \eta_3\\
		\lambda_3\eta_2 + \lambda_9 \eta_3
		\end{bmatrix}
		\in \Span \left\{
		\begin{bmatrix} 3 \\ 2 \\1 \end{bmatrix}
		\right\}
\]
and
\[
	\begin{bmatrix}
		\lambda_1\eta_3+\lambda_7 \eta_5+ \lambda_2\eta_2 + \lambda_8\eta_3+  \lambda_3 \eta_2 + \lambda_9 \eta_4+\lambda_4 \eta_1 
		+ \lambda_{10} \eta_2\\
			\lambda_1  \eta_3 +\lambda_7 \eta_5+\lambda_2\eta_2 + \lambda_8\eta_3
		\end{bmatrix}	\in \Span \left\{
		\begin{bmatrix} 2 \\ 1 \end{bmatrix}
		\right\}.
\]
They are summarized as
\begin{equation}
	\begin{bmatrix}
	\lambda_5&\lambda_2-3\lambda_3+\lambda_{11}&-3\lambda_9&\lambda_8&0&0\\
	0&-\lambda_3&-\lambda_9&\lambda_1&\lambda_7&0\\
	\lambda_4&-\lambda_2+\lambda_3+\lambda_{10}&-\lambda_1-\lambda_8&\lambda_9&-\lambda_7&0
	\end{bmatrix}
	\begin{bmatrix}
	\eta_1 \\ \eta_2 \\ \eta_ 3 \\
	\eta_ 4 \\ \eta_5 \\ \eta_6
	\end{bmatrix}
	= \begin{bmatrix} 0\\0\\0 \end{bmatrix}.
\end{equation}

We move on to the terms which are  cubic in $u_1$ and $u_2$.
One has
\begin{align*}
		&\(
		\lambda_1 \eta_5 
		+\lambda_{7} \eta_6
		\)
	\mathcal{N}^{(3,a)}_3
	+\(
		\lambda_2 \ltrans{\begin{bmatrix}
		\eta_3 \\ \eta_3 \\ \eta_4 
		\end{bmatrix}}
		+ \lambda_8 \ltrans{\begin{bmatrix}
		\eta_5 \\ \eta_5 \\ \eta_5
		\end{bmatrix}}
		\)
		\begin{bmatrix}
	\mathcal{N}^{(3)}_4\\ \mathcal{N}^{(3)}_1\\ \mathcal{N}^{(3)}_3
	\end{bmatrix} \\
		&+\(
		\lambda_3 \ltrans{\begin{bmatrix}
		\eta_3 \\ \eta_3 \\ \eta_4 
		\end{bmatrix}}
		+ \lambda_9 \ltrans{\begin{bmatrix}
		\eta_5 \\  \eta_5 \\  \eta_5
		\end{bmatrix}}
		\)
		\begin{bmatrix}
	\mathcal{N}^{(3)}_3\\ \mathcal{N}^{(3)}_2\\ \mathcal{N}^{(3)}_6	\end{bmatrix} 
		+\(
		\lambda_4 \ltrans{\begin{bmatrix}
		\eta_2 \\ \eta_2 \\ \eta_2 
		\end{bmatrix}}
		+ \lambda_{10} \ltrans{\begin{bmatrix}
		\eta_3 \\  \eta_3 \\ \eta_4
		\end{bmatrix}}
		\)
		\begin{bmatrix}
	\mathcal{N}^{(3)}_2\\ \mathcal{N}^{(3)}_3\\ \mathcal{N}^{(3)}_1
\end{bmatrix} \\
		&+\(
		\lambda_5 \ltrans{\begin{bmatrix}
		\eta_2 \\ \eta_2 \\ \eta_2 
		\end{bmatrix}}
		+ \lambda_{11} \ltrans{\begin{bmatrix}
		\eta_3 \\  \eta_3 \\ \eta_4
		\end{bmatrix}}
		\)
		\begin{bmatrix}
		\mathcal{N}^{(3)}_1 \\ \mathcal{N}^{(3)}_4\\ \mathcal{N}^{(3)}_5
	\end{bmatrix} 
		+\(
		\lambda_6\eta_1 +
	\lambda_{12}\eta_2
		\)
		\mathcal{N}^{(3)}_1\\
	=&\ltrans{\begin{bmatrix}
	\lambda_2\eta_3 + \lambda_8\eta_5 +\lambda_4 \eta_2 + \lambda_{10}\eta_4 + \lambda_5 \eta_2 + \lambda_{11} \eta_3+\lambda_6\eta_1 +
	\lambda_{12}\eta_2\\
	\lambda_3 \eta_3 + \lambda_9 \eta_5+\lambda_4 \eta_2 + \lambda_{10}\eta_3\\
	\lambda_1 \eta_5 
		+ \lambda_{7} \eta_6
		+\lambda_2\eta_4 + \lambda_8\eta_5 +\lambda_3 \eta_3 + \lambda_9 \eta_5+\lambda_4 \eta_2 + \lambda_{10}\eta_3\\
			\lambda_2\eta_3 + \lambda_8\eta_5
	+ \lambda_5 \eta_2 + \lambda_{11} \eta_3 
		\end{bmatrix}}
	\begin{bmatrix}
	\mathcal{N}^{(3)}_1\\ \mathcal{N}^{(3)}_2 \\ \mathcal{N}^{(3)}_3 \\ \mathcal{N}^{(3)}_4
	\end{bmatrix} \\
	&+
	\ltrans{\begin{bmatrix}
	\lambda_5 \eta_2 + \lambda_{11} \eta_4\\
	\lambda_3 \eta_4 +\lambda_9 \eta_5
		\end{bmatrix}}
	\begin{bmatrix}
	\mathcal{N}^{(3)}_5
\\
	\mathcal{N}^{(3)}_6
	\end{bmatrix} .
\end{align*}
One sees from \eqref{E:gammajcond} that this term vanishes if and only if
\[
	\begin{bmatrix}
	\lambda_2\eta_3 + \lambda_8\eta_5 +\lambda_4 \eta_2 + \lambda_{10}\eta_4 + \lambda_5 \eta_2 + \lambda_{11} \eta_3+\lambda_6\eta_1 +
	\lambda_{12}\eta_2\\
	\lambda_3 \eta_3 + \lambda_9 \eta_5+\lambda_4 \eta_2 + \lambda_{10}\eta_3\\
	\lambda_1 \eta_5 
		+ \lambda_{7} \eta_6
		+\lambda_2\eta_4 + \lambda_8\eta_5 +\lambda_3 \eta_3 + \lambda_9 \eta_5+\lambda_4 \eta_2 + \lambda_{10}\eta_3\\
			\lambda_2\eta_3 + \lambda_8\eta_5
	+ \lambda_5 \eta_2 + \lambda_{11} \eta_3 
		\end{bmatrix}
		\in \Span \left\{
		\begin{bmatrix}2\\1\\2\\1
		\end{bmatrix}
		\right\}
\]
and
\[
		\lambda_5 \eta_2 + \lambda_{11} \eta_4=
	\lambda_3 \eta_4 +\lambda_9 \eta_5
\]
hold.
They are summarized as
\begin{equation}
	\begin{bmatrix}
	\lambda_6&
	\lambda_{12}&
	-\lambda_3-\lambda_{10}&
	\lambda_{10}&
	-\lambda_9&
	0\\
	0&
	-\lambda_5&
	-\lambda_2-\lambda_{11}&
	\lambda_2&
	\lambda_1&
	\lambda_7\\
	0&\lambda_4-\lambda_5&
	-\lambda_2+\lambda_3+\lambda_{10}-\lambda_{11}&0&-\lambda_8+\lambda_9&0\\
	0&\lambda_5&0&-\lambda_3+\lambda_{11}&-\lambda_9&0\\
	\end{bmatrix}
	\begin{bmatrix}
	\eta_1 \\ \eta_2 \\ \eta_ 3 \\
	\eta_ 4 \\ \eta_5 \\ \eta_6
	\end{bmatrix}
	= \begin{bmatrix} 0\\0\\0\\0 \end{bmatrix}.
\end{equation}

Let us next consider the terms which are quardratic in $u_1$:
\begin{align*}
	&\(
		\lambda_2 \eta_5 
		+ \lambda_{8} \eta_6
		\)\mathcal{N}^{(2)}_4+\(
		\lambda_3\eta_5 + \lambda_{9}\eta_6
		\)\mathcal{N}^{(2)}_1+\(
		\lambda_4 \ltrans{\begin{bmatrix}
		\eta_3 \\ \eta_3 \\ \eta_4 
		\end{bmatrix}}
		+ \lambda_{10} \ltrans{\begin{bmatrix}
		\eta_5 \\ \eta_5 \\ \eta_5
		\end{bmatrix}}
		\)
		\begin{bmatrix}
		\mathcal{N}^{(2)}_4\\ \mathcal{N}^{(2)}_5\\ \mathcal{N}^{(2)}_1\end{bmatrix} \\
		&+\(
		\lambda_5 \ltrans{\begin{bmatrix}
		\eta_3 \\ \eta_3 \\ \eta_4 
		\end{bmatrix}}
		+ \lambda_{11} \ltrans{\begin{bmatrix}
		\eta_5 \\  \eta_5 \\ \eta_5
		\end{bmatrix}}
		\)
		\begin{bmatrix}
		\mathcal{N}^{(2)}_3\\ \mathcal{N}^{(2)}_2\\ \mathcal{N}^{(2)}_4
\end{bmatrix} 
		+\(
		\lambda_6 \ltrans{\begin{bmatrix}
		\eta_2 \\ \eta_2 \\ \eta_2 
		\end{bmatrix}}
		+ \lambda_{12} \ltrans{\begin{bmatrix}
		\eta_3 \\  \eta_3 \\ \eta_4
		\end{bmatrix}}
		\)
		\begin{bmatrix}
		\mathcal{N}^{(2)}_5\\ \mathcal{N}^{(2)}_4\\ \mathcal{N}^{(2)}_2 
\end{bmatrix} \\
	=	&\ltrans{\begin{bmatrix}
	\lambda_{3}\eta_5+\lambda_9\eta_6
	+\lambda_4 \eta_4+\lambda_{10}\eta_5  \\
	\lambda_5 \eta_3+\lambda_{11} \eta_5+\lambda_6 \eta_2 + \lambda_{12}  \eta_4 \\
	\lambda_5 \eta_3 + \lambda_{11}\eta_5
	\end{bmatrix}}
	\begin{bmatrix}
	\mathcal{N}^{(2)}_1\\
	\mathcal{N}^{(2)}_2\\
	\mathcal{N}^{(2)}_3
	\end{bmatrix} \\
	&+
	\ltrans{\begin{bmatrix}
		\lambda_{2} \eta_5+\lambda_8 \eta_6 
		+ \lambda_4\eta_3+\lambda_{10}\eta_5 
		+ \lambda_5 \eta_4
		+\lambda_{11} \eta_5 
		+\lambda_6 \eta_2
		+\lambda_{12}\eta_3\\
		\lambda_4  \eta_3 +\lambda_{10} \eta_5+\lambda_6\eta_2 + \lambda_{12}\eta_3
		\end{bmatrix}}
	\begin{bmatrix}
	\mathcal{N}^{(2)}_4\\
	\mathcal{N}^{(2)}_5
	\end{bmatrix} .
\end{align*}
One verifies that this quantity is identically zero if and only if
\[
	\begin{bmatrix}
	\lambda_{3}\eta_5+\lambda_9\eta_6
	+\lambda_4 \eta_4+\lambda_{10}\eta_5  \\
	\lambda_5 \eta_3+\lambda_{11} \eta_5+\lambda_6 \eta_2 + \lambda_{12}  \eta_4 \\
		\lambda_5 \eta_3 + \lambda_{11}\eta_5
		\end{bmatrix}
		\in \Span \left\{
		\begin{bmatrix} 3 \\ 2 \\1 \end{bmatrix}
		\right\}
\]
and
\[
	\begin{bmatrix}
		\lambda_{2} \eta_5+\lambda_8 \eta_6 
		+ \lambda_4\eta_3+\lambda_{10}\eta_5 
		+ \lambda_5 \eta_4
		+\lambda_{11} \eta_5 
		+\lambda_6 \eta_2
		+\lambda_{12}\eta_3\\
		\lambda_4  \eta_3 +\lambda_{10} \eta_5+\lambda_6\eta_2 + \lambda_{12}\eta_3
		\end{bmatrix}
		\in \Span \left\{
		\begin{bmatrix} 2 \\ 1 \end{bmatrix}
		\right\}.
\]
They are summarized as
\begin{equation}
	\begin{bmatrix}
	0&
	0&
	-3\lambda_5&
	\lambda_4&
	\lambda_3+\lambda_{10}-3\lambda_{11}&
	\lambda_9\\
	0&
	\lambda_6&
	-\lambda_5&
	\lambda_{12}&
	-\lambda_{11}&
	0\\
	0&
	-\lambda_6&
	-\lambda_4-\lambda_{12}&
	\lambda_5&
	\lambda_2-\lambda_{10}+\lambda_{11}&
	\lambda_8
	\end{bmatrix}
	\begin{bmatrix}
	\eta_1 \\ \eta_2 \\ \eta_ 3 \\
	\eta_ 4 \\ \eta_5 \\ \eta_6
	\end{bmatrix}
	= \begin{bmatrix} 0\\0\\0 \end{bmatrix}.
\end{equation}

We finally consider terms which are linear in $u_1$:
\begin{align*}
		&\(
		\lambda_4 \eta_5 
		+ \lambda_{10} \eta_6
		\)
	\mathcal{N}^{(1)}_1
		+\(
	\lambda_5\eta_5 +
	\lambda_{11}\eta_6
		\)
		\mathcal{N}^{(1)}_2
		+\(
		\lambda_6 \ltrans{\begin{bmatrix}
		\eta_3 \\ \eta_3 \\ \eta_4 
		\end{bmatrix}}
		+ \lambda_{12} \ltrans{\begin{bmatrix}
		\eta_5 \\  \eta_5 \\ \eta_5
		\end{bmatrix}}
		\)
		\begin{bmatrix}
	\mathcal{N}^{(1)}_2\\\mathcal{N}^{(1)}_3\\\mathcal{N}^{(1)}_1
	\end{bmatrix} \\
	&=
	\ltrans{\begin{bmatrix}
	\lambda_4 \eta_5 + \lambda_{10}\eta_6+\lambda_6 \eta_4 + \lambda_{12} \eta_5\\
	\lambda_5\eta_5 +
	\lambda_{11}\eta_6+\lambda_6 \eta_3 + \lambda_{12} \eta_5\\
	\lambda_6 \eta_3 + \lambda_{12} \eta_5
	\end{bmatrix}}
	\begin{bmatrix}
	\mathcal{N}^{(1)}_1 \\ \mathcal{N}^{(1)}_2 \\ \mathcal{N}^{(1)}_3
	\end{bmatrix} .
\end{align*}
It is obvious that this term vanishes if and only if
\[
	\begin{bmatrix}
	\lambda_4 \eta_5 + \lambda_{10}\eta_6+\lambda_6 \eta_4 + \lambda_{12} \eta_5\\
	\lambda_5\eta_5 +
	\lambda_{11}\eta_6+\lambda_6 \eta_3 + \lambda_{12} \eta_5\\
	\lambda_6 \eta_3 + \lambda_{12} \eta_5
	\end{bmatrix} \in \Span
		\left\{ 
		\begin{bmatrix}
		3\\ 2 \\ 1
		\end{bmatrix}
		\right\}.
\]
This is summarized in a matrix form as follows:
\begin{equation}
	\begin{bmatrix}
	0&
	0&
	-3\lambda_6&
	\lambda_6&
	\lambda_4-2\lambda_{12}&
	\lambda_{10}\\
	0&
	0&
	-\lambda_6&
	0&
	\lambda_5-\lambda_{12}&
	\lambda_{11}
	\end{bmatrix}
	\begin{bmatrix}
	\eta_1 \\ \eta_2 \\ \eta_ 3 \\
	\eta_ 4 \\ \eta_5 \\ \eta_6
	\end{bmatrix}
	= \begin{bmatrix} 0\\0 \end{bmatrix}.
\end{equation}
\end{subequations}

Summarizing above conditions \eqref{E:cancel6cond}, we reach to
\begin{equation*}
{\footnotesize
	\begin{bmatrix}
	\lambda_2&
	-2\lambda_1+\lambda_8&
	-3\lambda_7&
	\lambda_7&
	0&
	0\\
	\lambda_3&
	-\lambda_1 + \lambda_9&
	-\lambda_7&
	0&
	0&
	0\\
	\lambda_5&
	\lambda_2-3\lambda_3+\lambda_{11}&
	-3\lambda_9&
	\lambda_8&
	0&
	0\\
	0&
	-\lambda_3&
	-\lambda_9&
	\lambda_1&
	\lambda_7&
	0\\
	\lambda_4&
	-\lambda_2+\lambda_3+\lambda_{10}&
	-\lambda_1-\lambda_8&
	\lambda_9&
	-\lambda_7&
	0\\
	\lambda_6&
	\lambda_4-\lambda_5+\lambda_{12}&
	-\lambda_2-\lambda_{11}&
	\lambda_{10}&
	-\lambda_8&
	0\\
	0&
	-\lambda_4&
	-\lambda_3-\lambda_{10}&
	\lambda_2&
	\lambda_1+\lambda_8-\lambda_9&
	\lambda_7\\
	0&
	\lambda_4-\lambda_5&
	-\lambda_2+\lambda_3+\lambda_{10}-\lambda_{11}&
	0&
	-\lambda_8+\lambda_9&
	0\\
	0&
	\lambda_5&
	0&
	-\lambda_3+\lambda_{11}&
	-\lambda_9&
	0\\
	0&
	0&
	-3\lambda_5&
	\lambda_4&
	\lambda_3+\lambda_{10}-3\lambda_{11}&
	\lambda_9\\
	0&
	\lambda_6&
	-\lambda_5&
	\lambda_{12}&
	-\lambda_{11}&
	0\\
	0&
	-\lambda_6&
	-\lambda_4-\lambda_{12}&
	\lambda_5&
	\lambda_2-\lambda_{10}+\lambda_{11}&
	\lambda_8\\
	0&
	0&
	-3\lambda_6&
	\lambda_6&
	\lambda_4-2\lambda_{12}&
	\lambda_{10}\\
	0&
	0&
	-\lambda_6&
	0&
	\lambda_5-\lambda_{12}&
	\lambda_{11}
	\end{bmatrix}
	\begin{bmatrix}
	\eta_1 \\ \eta_2 \\ \eta_ 3 \\
	\eta_ 4 \\ \eta_5 \\ \eta_6
	\end{bmatrix}
	= \begin{bmatrix} 0\\0\\0\\0\\0\\0\\0\\0\\0\\0\\0\\0\\0\\0 \end{bmatrix}.	}
\end{equation*}
By reducing the coefficient matrix, we see that this is nothing but \eqref{E:Kcond}.
\end{proof}

\section{Reduction to the standard form}\label{S:fin}

In this section, we prove Theorems \ref{T:main1}, \ref{T:inequivalence}, and \ref{T:main2}.

\begin{proof}[Proof of Theorems \ref{T:main1} and \ref{T:main2}]
Pick $\Lambda \in \R^{12}$ such that $\Lambda \neq0$.
Let $(A,V)$ is the matrix-vector representation of the system given in \eqref{E:defA} and \eqref{E:defV}.
Suppose that
$\mathfrak{K}(\Lambda,\vec{a}_0)$ holds for some nonzero $\vec{a}_0 \in \R^3 $.
It follows from Theorem \ref{T:Kcond} that $\vec{a}_0 \in W(\Lambda)$ and so that $W(\Lambda) \neq \{0\}$.

We divide the proof into three cases according to the structure of the subspace $W=W(\Lambda)$:
\begin{itemize}
\item Case 1: $W \cap \mathcal{P}_+ \neq \emptyset$.
\item Case 2: $W \cap \mathcal{P}_+= \emptyset$ and $W \cap \mathcal{P}_- \neq \emptyset$.
\item Case 3: $W \subset \mathcal{P}_0$.
\end{itemize}
The first two cases correspond to Theorem \ref{T:main1} and the last case to Theorem \ref{T:main2}, respectively.
\smallskip

{\bf Case 1}. We consider the case $W \cap \mathcal{P}_+ \neq \emptyset$.
The list of the standard forms is given in \cite{M2}.
By using \cite[Theorem A.1]{M2}, one sees that
there exists $M\in GL_2 (\R)$ such that the system for
\[
	\begin{bmatrix} v_1 \\ v_2 \end{bmatrix} =
	{M} 
	\begin{bmatrix} u_1 \\ u_2 \end{bmatrix}
\]
becomes one of the following.
Here, for simplicity we denote the transformed unknown again by $(u_1,u_2)$.
Let $\Lambda'\in \R^{12}$ be the coefficient of the transformed system.
\begin{enumerate}
\item Type 1, decoupled systems \eqref{E:D}. In this case, 
\[
	A= \begin{bmatrix}
	0 &  -2\sigma_1 & 0 \\
	0 & 0 & 0 \\
	0 & 2\sigma_2 & 0 
	\end{bmatrix}, \quad
	B= 0.
\]
\item Type 2, systems with componentwise mass-conservation:
\begin{equation}\tag{NLS2}\label{E:nls2}
	\left\{
	\begin{aligned}
	(	i \partial_t +\partial_x^2) u_1 
		&= \alpha |u_1|^2 u_1 +  2\sigma (|u_1|^2+|u_2|^2) u_1 ,
		\\
	(	i \partial_t +\partial_x^2) u_2
		&= \beta |u_2|^2 u_2 + 2\sigma (|u_1|^2+|u_2|^2) u_2 ,
	\end{aligned}
	\right.
\end{equation}
where $\alpha \ge \beta$ and $\sigma \in \{-1,1\}$.
In this case, 
\[
	A= \begin{bmatrix}
	0 &  -\alpha & 0 \\
	0 & 0 & 0 \\
	0 & \beta & 0 
	\end{bmatrix}, \quad
	B= \begin{bmatrix}
	0 &  4\sigma & 0 \\
	-2\sigma & 0 & 2\sigma \\
	0 & -4\sigma & 0 
	\end{bmatrix}.
\]
\item Type 3:
\begin{equation}\tag{NLS3}\label{E:nls3}
	\left\{
	\begin{aligned}
	(	i \partial_t +\partial_x^2) u_1 
		&= (3 \alpha_1+\alpha_2) |u_1|^2 u_1 +(\alpha_1-\alpha_2)(2|u_2|^2 u_1+ u_2^2 \overline{u_1}) + 2r (|u_1|^2+|u_2|^2) u_1 ,
		\\
	(	i \partial_t +\partial_x^2) u_2
		&= (3 \alpha_1+\alpha_2 )|u_2|^2 u_2  +(\alpha_1-\alpha_2) (2|u_1|^2 u_2+ u_1^2 \overline{u_2})+ 2r (|u_1|^2+|u_2|^2) u_2 ,
	\end{aligned}
	\right.
\end{equation}
where $\alpha_2\ge0$, $\alpha_1^2\neq \alpha_2^2$, $\alpha_1^2+\alpha_2^2=4$,  and $r\in\R$.
In this case, 
\[
	A= \begin{bmatrix}
	0 &  -2(\alpha_1+\alpha_2) & 0 \\
	\alpha_1-\alpha_2 & 0 & -(\alpha_1-\alpha_2) \\
	0 & 2(\alpha_1+\alpha_2) & 0 
	\end{bmatrix}, \quad
	B= \begin{bmatrix}
	0 &  4r & 0 \\
	-2r & 0 & 2r \\
	0 & -4r & 0 
	\end{bmatrix}.
\]
\item Type 4:
\begin{equation}\tag{NLS4}\label{E:nls4}
	\left\{
	\begin{aligned}
	(	i \partial_t + \partial_x^2) u_1 
		&= (3 \alpha_1+\alpha_2 + 2\alpha_3) |u_1|^2 u_1 +(\alpha_1-\alpha_2) (2|u_2|^2 u_1+ u_2^2 \overline{u_1})
		\\& \quad  + 2r (|u_1|^2+|u_2|^2) u_1 ,
		\\
	(	i \partial_t + \partial_x^2) u_2
		&= (3 \alpha_1+\alpha_2 - 2\alpha_3) |u_2|^2 u_2  +(\alpha_1-\alpha_2) (2|u_1|^2 u_2+ u_1^2 \overline{u_2})\\
		&\quad  + 2r (|u_1|^2+|u_2|^2) u_2 ,
	\end{aligned}
	\right.
\end{equation}
where
$ \alpha_2\ge 0$, $\alpha_3>0 $, $\alpha_1\neq \alpha_2$,
 $\alpha_1^2+\alpha_2^2+\alpha_3^2=4$, and $r\in\R$.
In this case, 
\[
	A= \begin{bmatrix}
	0 &  -2(\alpha_1+\alpha_2+\alpha_3) & 0 \\
	\alpha_1-\alpha_2 & 0 & -(\alpha_1-\alpha_2) \\
	0 & 2(\alpha_1+\alpha_2-\alpha_3) & 0 
	\end{bmatrix}, \quad
	B= \begin{bmatrix}
	0 &  4r & 0 \\
	-2r & 0 & 2r \\
	0 & -4r & 0 
	\end{bmatrix}.
\]
\item Type 5:
\begin{equation}\tag{NLS5}\label{E:nls5}
	\left\{
	\begin{aligned}
	(	i \partial_t + \partial_x^2) u_1 
		&= (3 \alpha_1+\alpha_2 + 2\alpha_3 ) |u_1|^2 u_1 +(\alpha_1-\alpha_2) (2|u_2|^2 u_1+ u_2^2 \overline{u_1})
		\\& \quad +\alpha_4 (2|u_1|^2 u_2 + u_1^2\ol{u_2}+|u_2|^2u_2) + 2r (|u_1|^2+|u_2|^2) u_1 ,
		\\
	(	i \partial_t + \partial_x^2) u_2
		&= (3 \alpha_1+\alpha_2 - 2\alpha_3) |u_2|^2 u_2  +(\alpha_1-\alpha_2) (2|u_1|^2 u_2+ u_1^2 \overline{u_2})\\
		&\quad +\alpha_4 (2|u_2|^2 u_1 + u_2^2\ol{u_1}+|u_1|^2u_1) + 2r (|u_1|^2+|u_2|^2) u_2 ,
	\end{aligned}
	\right.
\end{equation}
where
$ \alpha_2>0$, $\alpha_4>0$, $\alpha_1^2+\alpha_2^2+\alpha_3^2+\alpha_4^2=4$, and $r\in\R$.
We assume $\alpha_1>0$ if $ \alpha_3<0$. Further, $\alpha_1+ \alpha_2 \neq 0$ or $(\alpha_1-\alpha_2)(\alpha_1+\alpha_2+\alpha_3)\neq0$.
In this case,
\[
	A= \begin{bmatrix}
	\alpha_4 &  -2(\alpha_1+\alpha_2+\alpha_3) & -\alpha_4 \\
	\alpha_1-\alpha_2 & 0 & -(\alpha_1-\alpha_2) \\
	\alpha_4 & 2(\alpha_1+\alpha_2-\alpha_3) & -\alpha_4 
	\end{bmatrix}, \quad
	B= \begin{bmatrix}
	0 &  4r & 0 \\
	-2r & 0 & 2r \\
	0 & -4r & 0 
	\end{bmatrix}.
\]
The condition ``$\alpha_1+ \alpha_2 \neq 0$ or $(\alpha_1-\alpha_2)(\alpha_1+\alpha_2+\alpha_3)\neq0$'' reads as $\rank A = 2$.
\end{enumerate}
Notice that 
 $W(\Lambda')= \Span \{ \ltrans{(1,0,0)} ,\ltrans{(0,0,1)} \}$ in the first case
  and
$W(\Lambda')= \Span \{ \ltrans{(1,0,1)} \}$ in the other five cases.


Since $\mathfrak{K}(\Lambda,\vec{a}_0)$ holds by assumption, there exists a nonzero vector $\vec{a}_0' \in \R^3$ such that $\mathfrak{K}(\Lambda', \vec{a}_0')$ also holds.
Thanks to Theorem~\ref{T:Kcond}, we have $\vec{a}_0' \in W(\Lambda')$.
Moreover, the condition $\vec{a}_0 \in \mathcal{P}_\sigma$ is equivalent to $\vec{a}_0' \in \mathcal{P}_\sigma$ for $\sigma = \pm, 0$.
Hence, if $\vec{a}_0 \in \mathcal{P}_0 \cup \mathcal{P}_-$, then $W(\Lambda') \cap (\mathcal{P}_0 \cup \mathcal{P}_-)\neq \{0\}$, and therefore the transformed system is of Type~1.
If $\vec{a}_0 \in \mathcal{P}_+$, then the transformed system is of Type~1, or it satisfies $\vec{a}_0' \in \Span \{ \ltrans{(1,0,1)}\}$, that is, $\mathfrak{K}(\Lambda', \ltrans{(1,0,1)})$ holds (possibly both).

The goal of this step is to prove that if the transformed system is not of Type~1 then it is either \eqref{E:M} and \eqref{E:E}.
To this end, it suffices to check that $\mathfrak{K}(\Lambda', \ltrans{(1,0,1)})$ holds only for these two systems among \eqref{E:nls2}--\eqref{E:nls5}.
We fix $\vec{a}=\ltrans{(1,0,1)}$ in the rest of the study of this case.



Let us consider \eqref{E:nls2}.
One verifies that the solution of
\eqref{E:etaeq} (with the choice $\vec{a}=\ltrans{(1,0,1)}$) is
\[
	(\eta_1,\eta_2,\eta_3,\eta_4,\eta_5,\eta_6)= (\alpha+2\sigma,0,\sigma,0,0,\beta+2\sigma),
\]
where $\alpha,\beta,\sigma$ is the same as in \eqref{E:nls2}.
The condition \eqref{E:Kcond} reads as
$\alpha \sigma = \beta \sigma = 0$.
Since $\sigma\neq0$, the condition \eqref{E:Kcond} implies $\alpha=\beta=0$. Thus, we obtain the Manakov system \eqref{E:M}.

Let us move on to \eqref{E:nls3}.
The solution of \eqref{E:etaeq} is
\[
	(\eta_1,\eta_2,\eta_3,\eta_4,\eta_5,\eta_6)= (3\alpha_1+\alpha_2+2r,0,\alpha_1-\alpha_2+r,\alpha_1-\alpha_2,0,3\alpha_1+\alpha_2+2r).
\]
The left hand side of \eqref{E:Kcond} becomes
\[
\begin{bmatrix}
0\\0\\
2(\alpha_1+\alpha_2)(2(\alpha_1-\alpha_2)+r)\\
(\alpha_1-\alpha_2)(2(\alpha_1+\alpha_2)+r)\\
0\\
-(\alpha_1-\alpha_2)(2(\alpha_1+\alpha_2)+r)\\
0\\0\\
(\alpha_1-\alpha_2)(2(\alpha_1+\alpha_2)+r)\\
0\\
2(\alpha_1+\alpha_2)(2(\alpha_1-\alpha_2)+r)\\
(\alpha_1-\alpha_2)(2(\alpha_1+\alpha_2)+r)\\
0\\0
\end{bmatrix}.
\]
As $\alpha_1^2 -\alpha_2^2 \neq0$ by assumption, \eqref{E:Kcond} is equivalent to
$2(\alpha_1-\alpha_2)+r=2(\alpha_1+\alpha_2)+r=0$ and hence to
$4\alpha_1 + 2r = -2 \alpha_2 = 0$.
There exists  $\sigma\in\{\pm1\}$ such that
\[
	\alpha_1 = -2\sigma , \quad \alpha_2=0, \quad
	r= 4\sigma.
\]
The choice corresponds to the system
\begin{equation*}
	\left\{
	\begin{aligned}
	(	i \partial_t +\partial_x^2) u_1 
		&= 2\sigma(|u_1|^2 u_1 +2|u_2|^2 u_1- u_2^2 \overline{u_1}),
		\\
	(	i \partial_t +\partial_x^2) u_2
		&= 2 \sigma(|u_2|^2 u_2  +2|u_1|^2 u_2-  u_1^2 \overline{u_2}),
	\end{aligned}
	\right.
\end{equation*}
which is \eqref{E:E}.

Let us next consider \eqref{E:nls4}.
The solution \eqref{E:etaeq} is given by
\[
	(\eta_1,\eta_2,\eta_3,\eta_4,\eta_5,\eta_6)= (3\alpha_1+\alpha_2+2\alpha_3+2r,0,\alpha_1-\alpha_2+r,\alpha_1-\alpha_2,0,3\alpha_1+\alpha_2-2\alpha_3+2r).
\]
The fourth and the ninth rows of the
left hand side of \eqref{E:Kcond} 
are
\[
	(\alpha_1-\alpha_2)(2(\alpha_1+\alpha_2+\alpha_3)+r)\quad\text{and}
\quad
	(\alpha_1-\alpha_2)(2(\alpha_1+\alpha_2-\alpha_3)+r),
\]
respectively.
Since $\alpha_1\neq\alpha_2$ by assumption, \eqref{E:Kcond} implies
\[
	2(\alpha_1+\alpha_2+\alpha_3)+r
	=2(\alpha_1+\alpha_2-\alpha_3)+r=0.
\]
However, this requires $\alpha_3=0$, which is precluded.
Hence, there is no system for which $\mathfrak{K}(\Lambda', \ltrans{(1,0,1)})$ holds.

We consider \eqref{E:nls5}.
The solution of \eqref{E:etaeq} is given as
\begin{align*}
	&(\eta_1,\eta_2,\eta_3,\eta_4,\eta_5,\eta_6) \\
	&= (3\alpha_1+\alpha_2+2\alpha_3 +2r,\alpha_4,\alpha_1-\alpha_2+r,\alpha_1-\alpha_2,\alpha_4,3\alpha_1+\alpha_2-2\alpha_3+2r).
\end{align*}
Then \eqref{E:Kcond} reads as
\[
\begin{bmatrix}
-\alpha_4 r  \\
-\alpha_4 r  \\
2(2(\alpha_1 - \alpha_2) + r)(\alpha_1 + \alpha_2 + \alpha_3 ) \\
(\alpha_1 - \alpha_2)(2(\alpha_1 + \alpha_2 + \alpha_3)+r) \\
\alpha_4 (4(\alpha_1 + \alpha_2) + r)  \\
-(\alpha_1 - \alpha_2)(2(\alpha_1 + \alpha_2 + \alpha_3 ) + r) \\
0 \\
0 \\
(\alpha_1 - \alpha_2)(2(\alpha_1 + \alpha_2 - \alpha_3) + r) \\
\alpha_4 (4(\alpha_1 + \alpha_2) + r) \\
2(2(\alpha_1 - \alpha_2) + r)(\alpha_1 + \alpha_2 - \alpha_3 ) \\
(\alpha_1 - \alpha_2)(2(\alpha_1 + \alpha_2 - \alpha_3)+ r) \\
-\alpha_4 r \\
-\alpha_4 r 
\end{bmatrix}=
\begin{bmatrix}
0\\0\\0\\0\\0\\
0\\
0\\
0\\
0\\
0\\
0\\
0\\
0\\
0
\end{bmatrix}.
\]
Since $\alpha_4>0$, we see from the first row that $r=0$.
Then, the fourth and fifth rows give us $(\alpha_1-\alpha_2)(\alpha_1+\alpha_2+\alpha_3)=0$ and 
$\alpha_1 + \alpha_2=0$, respectively.
However, this case is excluded (since $\rank A=1$ in this case).
Thus, $\mathfrak{K}(\Lambda', \ltrans{(1,0,1)})$ fails in this case.

Thus, the picked system is transformed into
\eqref{E:M},
\eqref{E:D}, or
\eqref{E:E}
in this case.
\medskip

{\bf Case 2}. 
We next consider the case $W\cap \mathcal{P}_+ = \emptyset$ and $W \cap \mathcal{P}_-\neq \emptyset$.
Pick $\vec{a}=\ltrans{(a_1,a_2,a_3)}\in W \cap \mathcal{P}_-$.
By the theory of quadratic form, there exists a change of variable such that
the transformed $\vec{a}$ is in $\Span\{\ltrans{(0,1,0)}\}$. For instance, if $a_1>0$ then we let
$\mu_\pm$ be two roots of $a_1 \mu^2 - 2 a_2 \mu + a_3=0$ and define
\[
	\begin{bmatrix}
	v_1 \\ v_2
	\end{bmatrix}
	= (\tfrac{a_1}2)^{\frac12} \begin{bmatrix}
	1 & \mu_+ \\
	1& \mu_-
	\end{bmatrix}
	\begin{bmatrix}
	u_1 \\ u_2
	\end{bmatrix}.
\]
Then, the quadratic form is normalized:
\[
	\begin{bmatrix}
	\ol{v_1} & \ol{v_2}
	\end{bmatrix}
	\begin{bmatrix}
	0 & 1 \\1 & 0
	\end{bmatrix}
	\begin{bmatrix}
	\partial_x^k v_1 \\ \partial_x^k v_2
	\end{bmatrix}
	= \begin{bmatrix}
	\ol{u_1} & \ol{u_2}
	\end{bmatrix}
	\begin{bmatrix}
	a_1 & a_2 \\a_2 & a_3
	\end{bmatrix}
	\begin{bmatrix}
	\partial_x^k u_1 \\ \partial_x^k u_2
	\end{bmatrix}.
\]
Let $\Lambda' =(\lambda_j')_{1\le j \le 12}\in \R^{12}$ be the coefficient of the transformed system. 
Since $ \ltrans{(0,1,0)} \in W(\Lambda')$, the matrix-vector representation of the transformed system takes the form
\[
	A(\Lambda')= \begin{bmatrix}
	h_1 & 0 & -h_4 \\
	h_2 & 0 & -h_5 \\
	h_3 & 0 & -h_1
	\end{bmatrix}, \quad
	V(\Lambda')= \begin{bmatrix}
	0 \\ 2q \\ 0
	\end{bmatrix}.
\]
Note that the property $\tr A(\Lambda')=0$ and the specific form of $V(\Lambda')$ is necessary for $\ltrans{(0,1,0)} \in \ker B$. Indeed, under these two conditions, we have
\[
	B(\Lambda')= \begin{bmatrix}
	-4q & 0 & 0 \\
	0 & 0 & 0 \\
	0 & 0 & 4q
	\end{bmatrix}.
\]
Hence,
\begin{align*}
	\lambda_1'={}&h_5, &
	\lambda_2'={}&2q+2h_1, &
	\lambda_3'={}&2q+h_1, &
	\lambda_4'={}&2h_2, \\
	\lambda_5'={}&h_2, &
	\lambda_6'={}&h_3, &
	\lambda_7'={}&h_4, &
	\lambda_8'={}&2h_5, \\
	\lambda_9'={}&h_5, &
	\lambda_{10}'={}&2q+2h_1, &
	\lambda_{11}'={}&2q+h_1, &
	\lambda_{12}'={}&h_2&
\end{align*}
follows by the inverse formula.
It also holds that $W(\Lambda')\cap \mathcal{P}_+=\emptyset$.

If $\vec{a}_0 \in \mathcal{P}_-$ then we can apply the above standardization with the choice $\vec{a} = \vec{a_0}$, resulting $\mathfrak{K}(\Lambda',\ltrans{(0,1,0)})$ holds.
If $\vec{a}_0 \in \mathcal{P}_0$ then
there exists a nonzero vector $\vec{a}_0'=\ltrans{(a_1',a_2',a_3')} \in W(\Lambda') \cap \mathcal{P}_0$ such that $\mathfrak{K}(\Lambda',\vec{a}_0')$ holds. 
We have $a_1'a_3'=a_2'=0$.
Indeed, if $a_1'a_3' < 0$ then
$\vec{a}_0' \in W_-$, a contradiction.
If $a_1'a_3' > 0$ then we see from $\ltrans{(0,1,0)} \in W(\Lambda')$ that
$\ltrans{(a_1',0,a_3')} \in W(\Lambda') \cap \mathcal{P}_+$. This implies $W(\Lambda) \cap \mathcal{P}_+ \neq \empty$, a contradiction.
Thus, $a_1'a_3'=0$. Since $\vec{a}_0' \in \mathcal{P}_0$, this implies $a_2'=0$.
By swapping $u_1$ and $u_2$ if necessary, we may suppose that 
$\vec{a}_0' \in \ltrans{(1,0,0)}$.
This shows that $h_1=h_2=h_3=q=0$.
In summary, we may suppose that (a) $\mathfrak{K}(\Lambda',\ltrans{(0,1,0)})$ holds
or (b) $h_1=h_2=h_3=q=0$ and $\mathfrak{K}(\Lambda',\ltrans{(1,0,0)})$ hold.

We consider the case where $\mathfrak{K}(\Lambda',\ltrans{(0,1,0)})$ holds.
Then, the solution of \eqref{E:etaeq} (with the choice
$\vec{a}=\ltrans{(0,1,0)}$)
is given by
\begin{align*}
	\eta_1 = &h_4, &
	\eta_2 =&h_5, &
	\eta_3 =&q+h_1,&
	\eta_4=&2q+h_1, &
	\eta_5= &h_2,&
	 \eta_6=&h_3.&
\end{align*}
The condition \eqref{E:Kcond} reads as
\begin{equation}\label{E:case2pf1}
	\begin{bmatrix}
	h_4q\\
	h_4q\\
	2(h_2h_4-h_1h_5)\\
	h_2h_4 -h_5(q+h_1)\\
	h_3h_4- h_1(q+h_1)\\
	-h_2h_4+h_5(q+h_1)\\
	0\\
	0\\
	h_3h_5-h_2(q+h_1)\\
	h_3h_4-h_1(q+h_1)\\
	2(h_3h_5-h_1h_2)\\
	h_3h_5-h_2(q+h_1)\\
	h_3q\\
	h_3q
	\end{bmatrix}
	=
	\begin{bmatrix}
	0\\
	0\\
	0\\
	0\\
	0\\
	0\\
	0\\
	0\\
	0\\
	0\\
	0\\
	0\\
	0\\
	0
	\end{bmatrix}
	.
\end{equation}

We consider the subcase $h_3\neq0$ and $h_4\neq0$.
In this subcase, by adjusting the magnitude of the unknown, we may suppose that $h_3,h_4\in \{\pm 2\}$.
By the first row of \eqref{E:case2pf1}, one sees that $q=0$.
Then, the fifth row gives us $h_3h_4=h_1^2\ge0$.
Hence, $h_3=h_4=2\sigma_2$ and $h_1=2\sigma_1$ with $\sigma_1,\sigma_2 \in \{\pm1\}$.
One sees that \eqref{E:case2pf1} is satisfied if and only if $h_2= \sigma_1 \sigma_2 h_5$.
We obtain
\[
	h_1=2\sigma_1, \quad 
	h_2 = \sigma_1 \sigma_2 h_5, \quad 
	h_3=h_4= 2\sigma_2, \quad
	h_5 \in \R, \quad q=0.
\]
This gives us
\[
	A= \begin{bmatrix}
	2\sigma_1 & 0 & -2\sigma_2 \\
	\sigma_1\sigma_2 h_5 & 0 & -h_5 \\
	2\sigma_2 & 0 & -2\sigma_1
	\end{bmatrix}, \quad
	B= O.
\]
$W \cap \mathcal{P}_+= \emptyset$ implies that $\sigma_2=-\sigma_1$ since $\ltrans{(1,0,1)} \in W \cap \mathcal{P}_+$ if $\sigma_1=\sigma_2$.
Hence,
\[
	A= \begin{bmatrix}
	2\sigma_1 & 0 & 2\sigma_1 \\
	- h_5 & 0 & -h_5 \\
	-2\sigma_1 & 0 & -2\sigma_1
	\end{bmatrix}, \quad
	V= O.
\]
By \cite[Proposition A.17]{MSU2}, there exists $\mathcal{M} \in GL_2(\R)$ such that the matrix-vector respresentation of the system for
\[
	\begin{bmatrix}
	v_1\\v_2
	\end{bmatrix}
	=\mathcal{M}
	\begin{bmatrix}
	u_1\\u_2
	\end{bmatrix}
\]
becomes
\[
	A= \begin{bmatrix}
	0 & 0 & 0 \\
	2 & 0 & 2 \\
	0 & 0 & 0
	\end{bmatrix}, \quad
	V= O.
\]
This corresponds to the system
\begin{equation*}
	\left\{
	\begin{aligned}
	(	i \partial_t +\partial_x^2) v_1 
		&= - 2|v_1|^2v_1
		+ 2(2|v_2|^2v_1+v_2^2\ol{v_1})
		\\
	(	i \partial_t +\partial_x^2) v_2
		&= -2(2|v_1|^2v_2+v_1^2\ol{v_2})
		  +2|v_2|^2v_2.
	\end{aligned}
	\right.
\end{equation*}
By letting $(w_1,w_2)=(v_2,v_1)$, we see that $(w_1,w_2)$ solves \eqref{E:DH}.

Next consider the subcase $h_3=0$ and
$h_4\neq 0$.
Then, by the first and the fifth row of \eqref{E:case2pf1}, one sees that $h_1=q=0$.
Then, $h_2=0$ follows from the third row.
Hence, we obtain a solution
\[
	h_1=h_2=h_3=q=0, \quad h_4 \neq0, \quad h_5 \in \R.
\]
Hence,
\[
	A= \begin{bmatrix}
	0 & 0 & -h_4 \\
	0 & 0 & -h_5 \\
	0 & 0 & 0
	\end{bmatrix}, \quad
	V= O.
\]
We obtain the following system
\begin{equation*}
	\left\{
	\begin{aligned}
	(	i \partial_t +\partial_x^2) u_1 
		&= h_5 |u_1|^2u_1,
		\\
	(	i \partial_t +\partial_x^2) u_2
		&= h_4 |u_1|^2u_1 + h_5(2|u_1|^2u_2+u_1^2\ol{u_2}) .
	\end{aligned}
	\right.
\end{equation*}
By adjusting magnitude of $(u_1,u_2)$, one may further suppose that $h_4 \in \{\pm2\}$ and $h_5\in \{-2,0,2\}$.
When $h_5\neq0$, we further introduce a new variable
\[
	(v_1,v_2) = (u_1,  u_2 + \tfrac{h_4}{2h_5} u_1).
\]
Then, we obtain the two cases $(\sigma_1,\sigma_2)=(1,0),(-1,0)$ of
\eqref{E:SD} as the equation for $(v_1,v_2)$.
In the other case $h_5=0$, one has $h_4=2$ by replacing $u_2$ by $-u_2$ if necessary.
We obtain the remaining case $(\sigma_1,\sigma_2)=(0,1)$ of \eqref{E:SD}.
The case $h_3\neq0$ and $h_4=0$ is reduced to this case by swapping $u_1$ and $u_2$.

We consider the last subcase $h_3=h_4=0$.
If $h_1\neq0$ then
by the third, fifth, and eleventh rows of \eqref{E:case2pf1}, we obtain
\[
	 h_1h_5=h_1(q+h_1)=h_1h_2=0.
\]
Hence,
if $h_1\neq0$ then $h_2=h_5=0$ and $q=-h_1$. We obtain 
one solution
\[
	h_1 \neq 0, \quad
	h_2=h_3=h_4=h_5=0, \quad 
	q=-h_1.
\]
This corresponds to the system
\begin{equation*}
	\left\{
	\begin{aligned}
	(	i \partial_t +\partial_x^2) u_1 
		&=-h_1u_1^2\ol{u_2} ,
		\\
	(	i \partial_t +\partial_x^2) u_2
		&= -h_1 u_2^2\ol{u_1} .
	\end{aligned}
	\right.
\end{equation*}
By adjusting the magnitude of the unknowns and by replacing $u_1$ with $-u_1$ if necessary, we obtain $h_1 = -2$.
This is \eqref{E:SH}.

On the other hand,
if $h_3=h_4=0$ and $h_1=0$ then we have $qh_5=qh_2=0$ from the fourth and the twelfth row of \eqref{E:case2pf1}. 
If $q\neq0$ then $h_2=h_5=0$ and 
we have
\[
	A= \begin{bmatrix}
	0 & 0 & 0 \\
	0 & 0 & 0 \\
	0 & 0 & 0
	\end{bmatrix}, \quad
	V= \begin{bmatrix}
	0 \\ 2q \\ 0
	\end{bmatrix}.
\]
We obtain the system
\begin{equation*}
	\left\{
	\begin{aligned}
	(	i \partial_t +\partial_x^2) u_1 
		&=4q\Re (\ol{u_1} u_2) u_1,
		\\
	(	i \partial_t +\partial_x^2) u_2
		&= 4q\Re (\ol{u_1} u_2) u_2.
	\end{aligned}
	\right.
\end{equation*}
If we introduce
\[
	\begin{bmatrix}v_1\\v_2
	\end{bmatrix}
	= \frac1{\sqrt2} \begin{bmatrix}
	1 & 1 \\ -1 & 1 \end{bmatrix}
	\begin{bmatrix} u_1 \\ u_2 \end{bmatrix}
\]
then it solves
\begin{equation*}
	\left\{
	\begin{aligned}
	(	i \partial_t +\partial_x^2) v_1 
		&=2q(|v_1|^2-|v_2|^2) v_1,
		\\
	(	i \partial_t +\partial_x^2) v_2
		&= 2q(|v_1|^2-|v_2|^2) v_2.
	\end{aligned}
	\right.
\end{equation*}
By adjusting the magnitude of the unknowns and swapping variables if necessary, we may suppose that $q=1$.
We obtain \eqref{E:HM}.

Now, let us suppose that $h_1=h_3=h_4=0$ and $q=0$.
We have
\[
	A= \begin{bmatrix}
	0 & 0 & 0 \\
	h_2 & 0 & -h_5 \\
	0 & 0 & 0
	\end{bmatrix}, \quad
	V= \begin{bmatrix}
	0 \\ 0 \\ 0
	\end{bmatrix}
\]
Note that $W \cap \mathcal{P}_+ = \emptyset$ implies $h_2h_5 \le 0$ since $\ltrans{(h_5,0,h_2)}\in W$.
If $h_2=h_5=0$, then we have $\Lambda=0$, which is precluded by assumption.
If $h_2=0$ and $h_5\neq0$, we obtain the system
\begin{equation*}
	\left\{
	\begin{aligned}
	(	i \partial_t +\partial_x^2) u_1 
		&=h_5|u_1|^2u_1 ,
		\\
	(	i \partial_t +\partial_x^2) u_2
		&= h_5 (2|u_1|^2u_2+u_1^2\ol{u_2}).
	\end{aligned}
	\right.
\end{equation*}
By adjusting the magnitude of the unknown, we have $h_5 \in \{\pm2\}$. This is \eqref{E:SD}.
The case $h_5=0$ and $h_2\neq0$ is reduced to this case by swapping variables.
Finally, if $h_2h_5<0$ then we obtain the system
\begin{equation*}
	\left\{
	\begin{aligned}
	(	i \partial_t +\partial_x^2) u_1 
		&=h_5|u_1|^2u_1 +h_2 (2|u_2|^2u_1+u_2^2\ol{u_1})  ,
		\\
	(	i \partial_t +\partial_x^2) u_2
		&= h_5 (|u_1|^2u_2+u_1^2\ol{u_2}) + h_2 |u_2|^2u_2 .
	\end{aligned}
	\right.
\end{equation*}
By adjusting the magnitude of the unknowns and swapping variable if necessary, we may suppose that $h_5=2$ and $h_2=-2$.
We obtain \eqref{E:DH}.

Thus, in the case where $\mathfrak{K}(\Lambda',\ltrans{(0,1,0)})$ holds, the picked system is transformed into \eqref{E:HM}, \eqref{E:SD}, \eqref{E:SH}, or \eqref{E:DH}.

Let us consider the other case, i,e., the case where $h_1=h_2=h_3=q=0$ and $\mathfrak{K}(\Lambda',\ltrans{(1,0,0)})$ hold.
In this case, the system takes the form
\begin{equation*}
	\left\{
	\begin{aligned}
	(	i \partial_t +\partial_x^2) u_1 
		&= h_5 |u_1|^2u_1,
		\\
	(	i \partial_t +\partial_x^2) u_2
		&= h_4 |u_1|^2u_1 + h_5(2|u_1|^2u_2+u_1^2\ol{u_2}) .
	\end{aligned}
	\right.
\end{equation*}
As discussed above the system is reduced to
\eqref{E:SD} 
by the same real linear change of variables as above.
\medskip

{\bf Case 3}.
Let us move on to the case $W(\Lambda) \subset \mathcal{P}_0$.
We claim that $\dim W(\Lambda)=1$ follows from $W(\Lambda) \neq \{0\}$ and $W(\Lambda) \subset \mathcal{P}_0$.
Suppose not.
Since $W(\Lambda) \neq \{0\}$, we have 
$\dim W(\Lambda) \ge 2$.
Applying suitable change of variables, one can suppose that $\ltrans{(1,0,0)} \in W(\Lambda)$, where we denote the coefficient of the transformed system again by $\Lambda$.
One then sees that
there exist two linearly independent elements $\vec{a}=(1,0,0)$ and $\vec{b}=(b_1,b_2,b_3)\neq0$ in $W(\Lambda) \subset \mathcal{P}_0$.
Note that the linear independence reads as $b_3\neq0$.
Indeed, otherwise, we see from $\vec{b}\in \mathcal{P}_0$ that $b_3=b_2=0$. Hence, $\vec{b}$ is a multiplication of $\vec{a}$, a contradiction.
Since $W$ is linear space, $\vec{a}_\theta=\vec{a} + \theta(\vec{b}-\vec{a}) \in W\subset \mathcal{P}_0$ for any $\theta\in \R$.
However, it is not possible
since
\[
	\frac{d}{d\theta}(a_{\theta,1}a_{\theta,3}-a_{\theta,2}^2)|_{\theta=0}
	= b_3 \neq0.
\]
Hence, $\dim W(\Lambda)=1$.

By a suitable change of variable, we have $W(\Lambda)=\Span \{\ltrans{(1,0,0)}\}$.
Thus, the matrix-vector representation of the system satisfies
\[
	A= \begin{bmatrix}
	 0 & g_6 & g_3 \\
	 0 & g_5 & g_2 \\
	 0 & g_4 & g_1
	\end{bmatrix}, \quad
	V= \begin{bmatrix}
	V_1 \\ \frac12(g_1+g_5) \\ 0
	\end{bmatrix}.
\]
Note that $2V_2=\tr A=g_1+g_5$ and $V_3=0$ follows from $\ker B \supset \Span\{\ltrans{(1,0,0)}\}$. 
Under these conditions, we have
\[
	B= \begin{bmatrix}
	0 & 2V_1 & 0 \\
	0 & g_1+g_5 & V_1 \\
	0 & 0 & 2(g_1+g_5)
	\end{bmatrix}.
\]
Notice that
\begin{align*}
	\lambda_1=&V_1-g_6-g_2, &
	\lambda_2=&0, &
	\lambda_3=&0, &
	\lambda_4=&0, \\
	\lambda_5=&0, &
	\lambda_6=&0, &
	\lambda_7=&-g_3, &
	\lambda_8=&V_1-2g_2, \\
	\lambda_9=&-g_2, &
	\lambda_{10}=&g_5-g_1, &
	\lambda_{11}=&g_5, &
	\lambda_{12}=&g_4,&
\end{align*}
In particular, $V_1=(V_1-g_6-g_2)|u_1|^2u_1$
and hence the first equation of the system is a single cubic NLS equation.
Fix $\vec{a}=(1,0,0)$.
The solution of \eqref{E:etaeq} is
\[
	\eta_1=V_1-g_6-g_2 ,\quad
	\eta_2= \eta_3= \eta_4=
	\eta_5= \eta_6= 0.
\]
For any choice of $g_1,g_2,g_3,g_4,g_5,g_6$, and $V_1$, \eqref{E:Kcond} is also satisfied.

Note that $W \subset \Span\{\ltrans{(1,0,0)}\}$ requires
\[
	V_1 \neq0, \quad g_1+g_5 \neq0, \quad \text{ or }\quad
	\begin{bmatrix}
	g_6 \\ g_5 \\ g_4
	\end{bmatrix}
	\times
	\begin{bmatrix}
	g_3 \\ g_2 \\ g_1
	\end{bmatrix}
	\neq
	0.
\]
This is equivalent to
\begin{equation}\label{E:case3pf1}
	\lambda_8-2\lambda_9 \neq0, \quad 
	-\lambda_{10}+2\lambda_{11}
	\neq0,
	 \quad \text{ or }\quad
	\begin{bmatrix}
	-\lambda_1+\lambda_8-\lambda_9 \\ 
	\lambda_{11} \\
	\lambda_{12}
	\end{bmatrix}
	\times
	\begin{bmatrix}
	- \lambda_7 \\ -\lambda_9 \\ -\lambda_{10}+\lambda_{11}
	\end{bmatrix}
	\neq
	0.
\end{equation}

We can adjust the magnitude of the first unknown so that $\lambda_1 \in \{-2,0,2\}$.
By a change of variable of the form $u_2 \mapsto c_1u_2 + c_2 u_1$ with $c_1,c_2\in\R$ ($c_1\neq0$), we have either one of the following:
\begin{itemize}
\item
	$\lambda_{12} \in \{\pm 2\}$ and $\lambda_{10} =0$;
\item $\lambda_{12} =0$, $\lambda_{10} \in \{\pm 2\}$, and
$\lambda_{8}=0$;
\item $\lambda_{12} =\lambda_{10}=0$,
$\lambda_{11} \in \{\pm 2\}$, and
$\lambda_{8}=0$. The condition \eqref{E:case3pf1} is always true.
\item $\lambda_{12} =\lambda_{10}=\lambda_{11}=0$,
$\lambda_{8} \neq 0$, and
$\lambda_{7}=0$.
The condition \eqref{E:case3pf1} requires $\lambda_9 \neq \lambda_8/2$
or $(-\lambda_1+\lambda_8-\lambda_9)\lambda_9\neq0$.
Since $\lambda_8 \neq 0$, the exceptional case is $\lambda_9=\lambda_8/2=-\lambda_1+\lambda_8$.
\item $\lambda_{12} =\lambda_{10}=\lambda_{11}=\lambda_{8}=0$,
$\lambda_{9} \neq 0$, and
$\lambda_{7}=0$.
The condition \eqref{E:case3pf1} is satisfied.
\item $\lambda_{12} =\lambda_{10}=\lambda_{11}=\lambda_{8}=\lambda_{9}=0$, and
$\lambda_{7} \in \{\pm 2\}$.
The condition \eqref{E:case3pf1} is not satisfied.
\end{itemize}
These are summarized as in the statement of Theorem \ref{T:main2}.
We complete the proof.
\end{proof}

We remark that the conclusion in Case 3, including the validity of \eqref{E:Kcond} of the transformed system with the choice $\vec{a}=\ltrans{(1,0,0)}$, is obtained merely from the assumptions $W(\Lambda)\neq\{0\}$ and
$W(\Lambda) \subset\mathcal{P}_0$, and we do not use the assumption the existence of a specific nonzero vector $\vec{a}_0 \in W(\Lambda)$ such that $\mathfrak{K}(\Lambda,\vec{a}_0)$ holds.

We turn to the proof of Theorem \ref{T:inequivalence}.
\begin{proof}[Proof of Theorem \ref{T:inequivalence}]
We first set the notation in the proof.
Let $(u_1,u_2)$ be the variable for an original system of the form
\[
	i\partial_t u_j + \partial_x^2 u_j = F_j(u_1,u_2) \qquad j=1,2.
\]
We introduce new variable $(v_1,v_2)$ by
\begin{equation}\label{E:ie_pf1}
	\begin{bmatrix} v_1 \\ v_2 \end{bmatrix} =
	M
	\begin{bmatrix} u_1 \\ u_2 \end{bmatrix},
	\qquad M \in GL_2(\C),
\end{equation}
we denote the transformed system as
\[
	i\partial_t v_j + \partial_x^2 v_j = F_j'(v_1,v_2) \qquad j=1,2.
\]

Pick a nontrivial solution $u_{\mathrm{d}}$ to the defocusing cubic NLS equation
\[
	i\partial_t u_{\mathrm{d}}+ \partial_x^2 u_{\mathrm{d}} = 2 |u_{\mathrm{d}}|^2 u_{\mathrm{d}}
\]
and a nontrivial solution 
$u_{\mathrm{f}}$ to the focusing cubic NLS equation
\[
	i\partial_t u_{\mathrm{f}}+ \partial_x^2 u_{\mathrm{f}} =- 2 |u_{\mathrm{f}}|^2 u_{\mathrm{f}}
\]
and, for each system, we define the two sets
\[
	\mathcal{Z}_{\mathrm{d}} := \{(p,q) \in \C^2 ;\ 
	(u_1,u_2)=(p u_{\mathrm{d}}, q u_{\mathrm{d}})\text{ is an exact solution}\}\setminus\{(0,0)\}
\]
and
\[
	\mathcal{Z}_{\mathrm{f}} := \{(p,q) \in \C^2 ;\ 
	(u_1,u_2)=(p u_{\mathrm{f}}, q u_{\mathrm{f}})\text{ is an exact solution}\}\setminus\{(0,0)\}.
\]
These sets show how the single defocusing and focusing NLS are embedded into the system.
We remark that if $\mathcal{Z}_{\mathrm{d}}'$ and $\mathcal{Z}_{\mathrm{f}}'$ are the corresponding set of the transformed system via \eqref{E:ie_pf1}, then we have
\[
	\mathcal{Z}_{\mathrm{d}}' = M \mathcal{Z}_{\mathrm{d}}, \quad 
	\mathcal{Z}_{\mathrm{f}}' = M \mathcal{Z}_{\mathrm{f}}.
\]

\noindent
{\bf Step 1}.
We calculate $\mathcal{Z}_{\mathrm{d}}$ and $\mathcal{Z}_{\mathrm{f}}$ for each standard form.
Note that $(p,q)\in \mathcal{Z}_{\mathrm{d}}$ is equivalent to 
the validity of
\[
	F_1 (p u_{\mathrm{d}}, q u_{\mathrm{d}})
	= i\partial_t (p u_{\mathrm{d}})+ \partial_x^2 (p u_{\mathrm{d}}) 
	= p (i\partial_t u_{\mathrm{d}}+ \partial_x^2 u_{\mathrm{d}}) = 2p |u_{\mathrm{d}}|^2 u_{\mathrm{d}}
\]
and
\[
	F_2 (p u_{\mathrm{d}}, q u_{\mathrm{d}})
	= 2q |u_{\mathrm{d}}|^2 u_{\mathrm{d}}
\]
and $(p,q)\neq(0,0)$.
Similarly, $(p,q)\in \mathcal{Z}_{\mathrm{f}}$ is characterized as 
\[
	F_1 (p u_{\mathrm{f}}, q u_{\mathrm{f}})
	 = - 2p |u_{\mathrm{f}}|^2 u_{\mathrm{f}}, \quad
	F_2 (p u_{\mathrm{f}}, q u_{\mathrm{f}})
	= -2q |u_{\mathrm{f}}|^2 u_{\mathrm{f}},
\]
and $(p,q)\neq(0,0)$.

Hence, if the picked system is the Manakov system \eqref{E:M} with $\alpha\in \{ 1,-1 \}$, $(p,q)\in \mathcal{Z}_{\mathrm{d}}$ reads as
\[
	2\alpha p(|p|^2+|q|^2) = 2p, \quad 2\alpha q (|p|^2+|q|^2)=2q, \quad (p,q)\neq(0,0)
\]
since $u_{\mathrm{d}}$ is a nontrivial solution. Similarly, $(p,q)\in \mathcal{Z}_{\mathrm{f}}$ holds if and only if
\[
	2\alpha p(|p|^2+|q|^2) =- 2p, \quad 2\alpha q (|p|^2+|q|^2)=-2q, \quad (p,q)\neq(0,0).
\]
Hence.
\[
	(\mathcal{Z}_{\mathrm{d}},\mathcal{Z}_{\mathrm{f}}) = 
	\begin{cases}
	(
		S^3 ,
		\emptyset ) &\alpha=1 \\
	(\emptyset ,
		S^3  )
	& \alpha =-1,
	\end{cases}
\]
where $S^3=\{(p,q)\in\C^2 ;\ |p|^2+|q|^2 = 1 \}$.

By a similar argument, one sees that
\[
	(\mathcal{Z}_{\mathrm{d}},\mathcal{Z}_{\mathrm{f}}) = 
	(
		\{(p,q)\in\C^2 ;\  |p|^2-|q|^2 = 1 \} ,
		\{(p,q)\in\C^2 ;\  |p|^2-|q|^2 = -1 \} )
\]
for \eqref{E:HM}. As for \eqref{E:D}, one has
\[
	(\mathcal{Z}_{\mathrm{d}},\mathcal{Z}_{\mathrm{f}}) = 
	\begin{cases}
	((S^1\times S^1)\cup (S^1 \times \{0\}) \cup 
	(\{0\}\times S_1) ,
	\emptyset ) & (\sigma_1,\sigma_2) = (1,1), \\
	(\emptyset, (S^1\times S^1)\cup (S^1 \times \{0\}) \cup 
	(\{0\}\times S_1) )
	& (\sigma_1,\sigma_2) = (-1,-1), \\
	(S^1 \times \{0\}, \emptyset )  & (\sigma_1,\sigma_2) = (1,0), \\
	(\emptyset, \{0\} \times S^1) & (\sigma_1,\sigma_2) = (-1,0), \\
	(S^1\times \{0\} , \{0\} \times S^1 ) & (\sigma_1,\sigma_2) = (1,-1), 
	\end{cases}
\]
where $S^1 := \{z\in \C ; |z|=1\}$.
As for \eqref{E:SD}, 
\[
	(\mathcal{Z}_{\mathrm{d}},\mathcal{Z}_{\mathrm{f}}) = 
	\begin{cases}
	(\{(p,q)\in \C^2 ;\ |p|^2=1,\, \Re(\overline{p}q)=0 \} ,
	\emptyset ) & (\sigma_1,\sigma_2) = (1,0), \\
	(\emptyset , \{(p,q)\in \C^2 ;\ |p|^2=1,\, \Re(\overline{p}q)=0 \}  ) 
	& (\sigma_1,\sigma_2) = (-1,0), \\
	(\emptyset, \emptyset )  & (\sigma_1,\sigma_2) = (0,1).
	\end{cases}
\]
Finally, as for \eqref{E:SH},
\[
	(\mathcal{Z}_{\mathrm{d}},\mathcal{Z}_{\mathrm{f}}) = 
	(\{(p,q)\in \C^2 ;\ p\overline{q}=1\} ,\{(p,q)\in \C^2 ;\ p\overline{q}=-1\} ).
\]

\noindent
{\bf Step 2}.
We prove the inequivalence.

We first see that \eqref{E:SD} with $(\sigma_1,\sigma_2)=(0,1)$ is not transformed into other forms because $M\mathcal{Z}_{\mathrm{d}}=\emptyset$ and $M\mathcal{Z}_{\mathrm{f}}=\emptyset$ do not agree with other forms.

We next see that the other eleven standard forms are divided into two groups
so that any form in one group is not equivalent to those in the other group:
\begin{itemize}
\item Group 1.
\eqref{E:M} and \eqref{E:D};
\item Group 2. \eqref{E:HM}, \eqref{E:SD} with $(\sigma_1,\sigma_2)=(1,0),(-1,0)$, and
\eqref{E:SH}.
\end{itemize}
This is because  $\mathcal{Z}_{\mathrm{d}}$ and $\mathcal{Z}_{\mathrm{f}}$ for the systems in the former group are bounded, while one of them for those in the latter group is unbounded. 

Let us turn to the inequivalence inside Group 1.
We first see that \eqref{E:D} with $(\sigma_1,\sigma_2)=(1,-1)$ is not equivalent to the others because it is the only system for which both $\mathcal{Z}_{\mathrm{d}}$ and $\mathcal{Z}_{\mathrm{f}}$ are not equal to $\emptyset$.
Similarly, we see from the dimensions of their maximal manifold components that the others are mutually inequivalent.

Finally, we consider the inequivalence inside Group 2.
We first see that \eqref{E:SD} with $(\sigma_1,\sigma_2)=(1,0)$
is not equivalent to the other forms because $\mathcal{Z}_{\mathrm{f}}=\emptyset$ holds only for this form.
Similarly, \eqref{E:SD} with $(\sigma_1,\sigma_2)=(-1,0)$
is not equivalent to the other forms.
Finally, we prove that \eqref{E:HM} is not equivalent to \eqref{E:SH}.
$\mathcal{Z}_{\mathrm{d}}$ for \eqref{E:HM} is parametrized by $(q,\theta)\in\mathbb C\times S^1$, whereas $\mathcal{Z}_{\mathrm{d}}$ for \eqref{E:SH} is parametrized by $p\in\mathbb C\setminus\{0\}$. Thus, they have real dimensions three and two, respectively.
These two systems are not equivalent.
\end{proof}

\section{Proof of Theorem \ref{T:main4}}\label{S:inverse}

We turn to the proof of Theorem  \ref{T:main4}.
\begin{proof}
By the property (1) and (2) of the assumption, we see
that 
\[
	\tr \int_\R Q\partial_x^k R dx
	= \int_\R \begin{bmatrix} {u_1} & {u_2} \end{bmatrix}
	\begin{bmatrix} a_1 & a_2 \\ a_2  & a_3 \end{bmatrix}
	\begin{bmatrix} \partial_x^k \ol{u_1} \\ \partial_x^k \ol{u_2} \end{bmatrix}
	+ \int_\R \begin{bmatrix} {u_1} & {u_2} \end{bmatrix}
	\begin{bmatrix} 0 & a_4 \\ -a_4  & 0 \end{bmatrix}
	\begin{bmatrix} \partial_x^k \ol{u_1} \\ \partial_x^k \ol{u_2} \end{bmatrix}
\]
for $k=0,3$, where $a_1,a_2,a_3,a_4 \in \R$ are independent of $k$. 
By the property (3) of the assumption, we see that $\vec{a} := \ltrans{(a_1,a_2,a_3)} \neq {\bf 0}$.
By integration by parts, one sees that, when $k=3$, the first term of the right hand side is pure imaginary and the second term is real. In particular,
\begin{equation}\label{E:main4pf1}
	-\Im \tr \int_\R Q\partial_x^3 R dx
	= \int_\R \begin{bmatrix} \ol{u_1} & \ol{u_2} \end{bmatrix}
	\begin{bmatrix} a_1 & a_2 \\ a_2  & a_3 \end{bmatrix}
	\begin{bmatrix} \partial_x^3 {u_1} \\ \partial_x^3 {u_2} \end{bmatrix}.
\end{equation}
By (1) and (2) of the assumption, there exists ${\bf k} \in \R^{2^4}$ such that
\begin{equation}\label{E:main4pf2}
	\Im \tr \int_\R 3(\partial_x Q) RQR dx
	= \sum_{j_1,j_2,j_3,j_4} k_{j_1,j_2,j_3,j_4} \Im \int_{\R} \ol{u_{j_1}} \ol{u_{j_2}} u_{j_3} \partial_x u_{j_4} dx.
\end{equation}
Since \eqref{E:matrix4} is conserved, its imaginary part is also conserved, i.e., the sum of \eqref{E:main4pf1} and \eqref{E:main4pf2} is conserved,
which shows that $\mathfrak{K}(\Lambda, \vec{a})$ holds.

Furthermore, if $\Re \tr QR$ is a non-degenerate quadratic form then we have $\vec{a} \in \mathcal{P}_+ \cup \mathcal{P}_-$. Hence, $\mathfrak{K}(\Lambda, \vec{a})$ holds for $\vec{a} \in \mathcal{P}_+ \cup \mathcal{P}_-$, which implies that
the assumption of Theorem \ref{T:main1} is fulfilled (see Remark \ref{R:main1scond}).
\end{proof}

\subsection*{Acknowledgements} 
The author thanks Professor Kota Uriya for bringing integrable nonlocal NLS equations to the author's attention.
The author was supported by JSPS KAKENHI Grant Numbers JP23K20803, JP23K20805, and JP24K00529.
After completing a preliminary version of this paper, in which fifteen standard forms were listed, the author discovered with the help of ChatGPT (OpenAI) that three of them can be reduced to other standard forms.

\end{document}